\UseRawInputEncoding
\documentclass[aps,prx,twocolumn, showpacs,longbibliography,superscriptaddress]{revtex4-2}
\usepackage{amsmath}
\usepackage{amssymb}
\usepackage{mathrsfs} 
\usepackage{xcolor}
\usepackage{graphicx}
\usepackage{dcolumn}
\usepackage{gensymb}
\usepackage{float}
\usepackage{bm}
\usepackage{hyperref}
\usepackage[caption=false, font=normalsize, labelfont=sf, textfont=sf,position=top,justification=raggedright,singlelinecheck=false]{subfig}
\usepackage{ragged2e}

\usepackage{blkarray} 
\usepackage{mathdots}
\usepackage{gensymb} 

\usepackage{tabularx}
\usepackage{array}
\usepackage{booktabs} 
\usepackage{multirow} 

\usepackage{siunitx}
\newcolumntype{P}{>{$}r<{$}@{${}\pm{}$}>{$}l<{$}}   

\begin{document}

\title{Room Temperature Multiphoton Optically Detected Magnetic Resonance and Double Quantum Enhanced Sensing with ${\rm V}_{\rm 2}$ Silicon Vacancies in Isotopically Purified 4H-SiC} 
\author{David A. Fehr}
\email{david-fehr@uiowa.edu}
\affiliation{Department of Physics and Astronomy,  University of Iowa, Iowa City, Iowa 52242, USA}
\author{Samuel G. Carter}
\email{sgcarte@lps.umd.edu}
\affiliation{Laboratory for Physical Sciences, College Park, MD, USA}
\author{Rachael L. Myers-Ward}
\email{rachael.l.myers-ward.civ@us.navy.mil}
\affiliation{United States Naval Research Laboratory, Washington D.C., USA}
\author{Andrew P. Purdy}
\email{andrew.p.purdy4.civ@us.navy.mil}
\affiliation{United States Naval Research Laboratory, Washington D.C., USA}
\author{Michael E. Flatt\'{e}}
\email{michaelflatte@quantumsci.net}
\affiliation{Department of Physics and Astronomy,  University of Iowa, Iowa City, Iowa 52242, USA}
\affiliation{Department of Applied Physics and Science Education, Eindhoven University of Technology, Eindhoven 5612 AZ, The Netherlands}

\date{\today}

\begin{abstract}
Silicon vacancy color centers in silicon carbide (SiC) are a promising quantum sensing platform due to their long coherence times and room-temperature optically detected magnetic resonance (ODMR) contrast. Recent studies of silicon vacancies in isotopically-purified SiC have reported significantly prolonged coherence times and the emergence of new spectral lines, but the implications for enhanced magnetic field sensitivity remain incompletely explored. In this work, we present room-temperature ODMR measurements and simulations of ${\rm V}_{\rm 2}$ silicon vacancies in isotopically-pure 4H-SiC which identify and explain the frequencies, intensities, power-dependence, lineshapes, and RF polarization selection rules of a rich spectrum of multi-photon and multi-quantum spin transitions, radio-frequency (RF) drive frequency-independent spectral lines, and anticrossings of spectral lines. We fully characterize these novel features beyond the rotating wave approximation with a Floquet-Schrieffer-Wolff transformation, allowing for the analytical derivation of multi-photon effective Hamiltonians, Rabi frequencies, AC Stark shifts, and RF-drive-modified magnetic and electric field susceptibilities. Finally, we explored the interplay between inhomogeneous noise, RF power, and double quantum (DQ) sensitivity enhancement; measuring $\geq32\%$ DQ sensitivity enhancement at room temperature. 

\end{abstract}

\maketitle

\section{Introduction}
Spin defects \cite{Awschalom2018,doi:10.1126/science.abb9352,Wolfowicz2021,Feder2025,10.1021/acs.jctc.6c00670,Roggors2026} in semiconducting and molecular hosts have been extensively studied for quantum sensing \cite{PhysRevX.5.041001,RevModPhys.92.015004,Fang2024,10.1021/acsnano.5c00802}, computation \cite{doi:10.1126/science.1157233,doi:10.1073/pnas.1003052107,PhysRevLett.132.263602}, and networking \cite{Togan2010,Islam2026,Majumder:26}. In particular, optically-active spin defects (color centers) interrogated by continuous-wave (cw) optically detected magnetic resonance (ODMR) for quantum sensing applications have seen rapid development due to their long coherence times \cite{BalasubramanianGopalakrishnan2009Usct,Bar-GillN.2013Sesc,WidmannMatthias2015Ccos,ChristleDavidJ.2015Iesi,RamsayAndrewJ.2023Cpos}, susceptibility to magnetic \cite{BalasubramanianGopalakrishnan2009Usct,HerbschlebE.D.2019Ucta,TaylorJ.M.2008Hdmw,PhysRevApplied.19.044086,KrausH.2014Mfat,CochraneCoreyJ.2016Vmfs,GottschollAndreas2021Sdih} and electric fields \cite{DoldeF.2011Esus,UdvarhelyiPeter2023Apds,PhysRevLett.112.087601,PhysRevLett.112.187601}, sensitivity to temperature \cite{KrausH.2014Mfat,Anisimov2016,PhysRevLett.104.070801,PhysRevApplied.20.L031001,GottschollAndreas2021Sdih,NikhilMathur2022Esso} and pressure changes \cite{PhysRevLett.112.047601,GottschollAndreas2021Sdih,UdvarhelyiPeter2023Apds,LyuXiaodan2022SQSw}, and sustained coherence up to and above room temperature \cite{PhysRevApplied.10.044042,10.1021/acs.nanolett.4c04359}. ODMR combines steady-state spin resonance with optical pumping, allowing for changes in equilibrium spin populations to be read out in the defect's photoluminescence (PL), and has become a standard method to read out the steady-state response of color centers to external fields. 

Historically, color centers in spin--1 ($S=1$) charge states such as the negatively-charged nitrogen-vacancy ($\text{NV}^{-}$) center in diamond \cite{BalasubramanianGopalakrishnan2009Usct,TaylorJ.M.2008Hdmw,HerbschlebE.D.2019Ucta,Bar-GillN.2013Sesc,DoldeF.2011Esus,PhysRevLett.104.070801,PhysRevLett.112.047601}, negatively-charged boron vacancy ($\text{V}_{\text{B}}^{-}$) in hexagonal boron nitride \cite{GottschollAndreas2021Sdih,RamsayAndrewJ.2023Cpos,NikhilMathur2022Esso,UdvarhelyiPeter2023Apds,LyuXiaodan2022SQSw}, and the charge-neutral divacancy ($\text{VV}^{0}$) in silicon carbide (SiC) \cite{10.1021/acs.nanolett.2c03378,Quan:23,Li2025} have garnered significant interest for quantum sensing, perhaps more so than color centers in spin--3/2 ($S=3/2$) charge states. Furthermore, high-throughput searches to discover new color centers also select for $S=1$ color centers because of their ability to achieve high-fidelity optical spin polarization \cite{PhysRevLett.92.076401,doi:10.1126/science.1139831,PhysRevB.98.085207,PhysRevX.7.021046,PhysRevResearch.7.013320,GottschollAndreas2021Sdih,PhysRevLett.134.096202}, although this has also been achieved for $S=3/2$ silicon vacancy centers in SiC \cite{NagyRoland2019Hsao,PhysRevApplied.21.054005}. 

Nonetheless, $S=3/2$ systems such as the silicon vacancy in SiC ($\text{V}_{\text{Si}}^{-}$) \cite{KrausH.2014Mfat,CochraneCoreyJ.2016Vmfs,WidmannMatthias2015Ccos,ChristleDavidJ.2015Iesi,PhysRevApplied.19.044086,PhysRevApplied.20.L031001} offer a crucial sensing advantage over $S=1$ systems in that double-quantum (DQ) ($\Delta m_{s}=2$) transitions can be optically read out in the continuous wave regime \cite{PhysRevResearch.4.023022} without transverse spin-mixing fields \cite{Patel2024} or pulsed protocols \cite{PhysRevLett.110.130802,doi:10.1073/pnas.1306825110,PhysRevLett.113.030803,PhysRevX.8.031025,hmk5-d2dj}. Consequently, as sensitivity to magnetic fields scales with the change in spin quantum number ($\eta\propto1/\Delta m_{s}$) \cite{RevModPhys.92.015004,PhysRevB.84.195204}, DQ transitions of silicon vacancies might offer a two-fold sensitivity enhancement over single-quantum (SQ) transitions under otherwise comparable conditions.

This enhanced magnetic field sensitivity, however, also increases susceptibility to magnetic noise. Even in nuclear-spin-dilute materials such as silicon carbide ($4.7\%$ $^{29}$Si and $1.1\%$ $^{13}$C, both $I=1/2$), nuclear spins are still a significant source of bulk magnetic noise which can degrade the $T_{2}$ coherence time \cite{doi:10.1073/pnas.2121808119} and, therefore, sensitivity. Moreover, isotopically enriching 4H-SiC for the nuclear spin-less isotopes ($^{28}$Si and $^{12}$C) has been shown to extend the $T_{2}$ and $T_{2}^{\star}$ coherence times by an order of magnitude \cite{PRXQuantum.3.010343}. Thus, by significantly reducing the nuclear spin bath in the semiconducting host through isotope engineering, DQ-enhanced sensing might become experimentally accessible.

In this work, we investigated the room-temperature ODMR spectrum of ${\rm V}_{\rm 2}$ silicon vacancies and demonstrated DQ-enhanced magnetic field sensitivity in isotopically-purified 4H-SiC. We first compared ODMR simulations and measurements in natural abundance and isotopically-pure samples. As a result of the isotope engineering, a rich spectrum of multi-photon, multi-quantum, and RF drive frequency-independent ODMR spectral lines were revealed in the isotopically-purified sample. Notably, anticrossings of spectral lines were also observed in the isotopically pure sample, indicating spectral proximity to optically-dark spin transitions, which had not been previously reported to our knowledge. We then identified and explained the frequencies, intensities, power-dependence, lineshapes, and RF polarization selection rules of these novel features. We also introduced a Floquet-Schrieffer-Wolff transformation to derive effective Hamiltonians, including analytical expressions for the AC Stark shifts, effective Rabi frequencies, and RF drive-modified magnetic and electric field susceptibilities. Finally, the interplay between magnetic field sensitivity, inhomogeneous noise, and RF power was explored in the isotopically-purified sample, culminating in the first (to our knowledge) experimental cw-ODMR demonstration of DQ-enhanced sensing.

\section{Experimental Method and Theoretical Formalism for ODMR}

Over the past few decades, optically detected magnetic resonance (ODMR) has become a standard spectroscopic tool to read out the spin dynamics of color centers and sense external fields. In ODMR, a color center is optically pumped, resulting in photoluminescence (PL) when the excited state relaxes to the ground state through spontaneous emission. Simultaneously, non-radiative relaxation channels through an intersystem crossing (ISC) provide an alternative path to the ground state, which often produces a spin polarization mechanism. When RF and Zeeman fields are applied and the spin resonance condition is met, the equilibrium spin populations change, which results in a PL contrast. External field perturbations modify the spin resonance condition, and thus, can be sensed by shifts in the PL contrast extrema. 

\subsection{4H-SiC Samples}\label{sec:ODMR_samples}
The natural abundance sample is a piece of Silicon Valley Microelectronics HPSI 4H-SiC substrate that was irradiated with $1\times10^{19} /\text{cm}^{2}$ 1 MeV electrons and annealed at 600$\degree$ C for 1 hour under vacuum. The c-axis is normal to the surface. The isotopically purified sample is a 20-$\mu$m epilayer of SiC grown on an n+ 4H-SiC substrate (II-VI Inc.), with growth information provided in Ref.~\cite{PRXQuantum.3.010343}. The c-axis is 4$\degree$ from normal. Secondary ion mass spectrometry data shows isotopic concentration of 0.15\% for $^{13}$C and 0.01\% for $^{29}$Si. The sample is irradiated with $3\times10^{18} /\text{cm}^{2}$ 1 MeV electrons to produce $\text{V}_{\text{Si}}^{-}$, and no annealing is performed. The heavily doped substrate inhibits $\text{V}_{\text{Si}}^{-}$ emission, so only the isotopically purified epilayer should give ODMR.

\subsection{ODMR Experimental Method}\label{sec:ODMR_measurements_methods}
ODMR is performed at room temperature in a manner very similar to that described in Ref.~\cite{ld1v-b696} with the SiC sample placed at the center of a pair of home-built Helmholtz coils. For the isotopically pure sample, in which the c-axis is 4$\degree$ from normal, the coils are tilted by 4$\degree$ to align the field with the c-axis. For the natural abundance sample, laser excitation is performed with an 80 MHz femtosecond laser at 770 nm (Coherent Chameleon Discovery), while a cw 785 nm laser (Cobolt 06-MLD) is used for the isotopically pure sample. No significant difference in PL or ODMR has been measured between these laser sources. The laser power is set to 120-130 mW, and the excitation spot is about 20 $\mu$m in diameter. Photoluminescence (PL) is collected with an aspheric objective lens (NA 0.68) and sent to an amplified InGaAs detector.

For the natural abundance sample, the RF drive is provided through a printed-circuit-board coplanar waveguide with a 1-mm central conductor. For the isotopically purified sample, the RF drive is applied though a five-loop coil roughly 3 mm in diameter, positioned near the edge of the SiC. An SRS SG396 vector signal generator, often in combination with an amplifier, supplies the RF drive. The RF signal is modulated on/off at about 5 kHz, and the PL signal is demodulated at this frequency with a lock-in amplifier. For the magnetic field scans in Section~\ref{sec:DQ_sensitivity} at 15 MHz and 17.2 MHz, a 15 MHz long pass filter (Minicircuits SLP-15+) was inserted after the RF amplifier to attenuate harmonics of the drive frequency. These harmonics can result in weak ODMR signals when the harmonic is resonant with strong ODMR transitions. 

\subsection{ODMR Simulation Formalism}\label{sec:ODMR_sims_methods}
\subsubsection{Isotopically-Purified 4H-SiC}
The ground state spin Hamiltonian of silicon vacancy ${\rm V}_{\rm 2}$ centers in isotopically-purified 4H-SiC under ODMR can be described as:
\begin{align}
    &\hat{H}_{g}(t)=D\left(\hat{S}_{z}^{2}-\frac{5}{4}\hat{1}\right)+g\mu_{B}B_{0}\hat{S}_{z}\notag\\
    &+g\mu_{B}B_{1}\cos(\omega t)\left[\hat{S}_{x}+\left(g_{3\perp}/g \right)\left\{\left\{\hat{S}_{x},\hat{S}_{y}\right\},\hat{S}_{z}\right\}\right]\label{eq:Hg_t}
\end{align}
where $D/h\simeq35$ MHz is the axial zero-field splitting parameter \cite{PhysRevB.61.2613,PhysRevB.62.10126,PhysRevB.66.235202,PhysRevB.92.161202,PhysRevB.93.081207}, $g\simeq2.003$ is the g-factor \cite{PhysRevB.61.2613,PhysRevB.62.10126,PhysRevB.66.235202}, $\mu_{B}$ is the Bohr magneton, $B_{0}$ is the quasi-static Zeeman magnetic field taken along the c-axis $\hat{e}_{z}\parallel\hat{c}$, $\hat{S}_{j}$ are the $S=3/2$ spin operators corresponding to $\{x,y,z\}$, $B_{1}$ is the magnitude of the RF magnetic field along $\hat{e}_{x}$ with frequency $\omega$, and $g_{3\perp}$ is the effective g-factor which allows for direct control of double-quantum spin transitions with AC magnetic fields \cite{PhysRevX.6.031014}. In this work, we take a conservative value of $g_{3\perp}=0.1$ due to the large uncertainty in the literature value of 0.2 \cite{PhysRevX.6.031014}. We also neglect the third-order fine structure term $\propto g_{3\parallel}\mu_{B}B_{0}\left(\hat{S}_{+}^{3}-\hat{S}_{-}^{3}\right)$ \cite{PhysRevX.6.031014}, which is non-secular in the presence of the RF field.

We model the ODMR of silicon vacancy ${\rm V}_{\rm 2}$ centers with a 9-level model \cite{PhysRevB.103.014403}, and simulate its open quantum system dynamics using a Lindblad master equation \cite{GoriniVittorio1976Cpds,LindbladG.1976Otgo,10.1093/acprof:oso/9780199213900.001.0001}:
\begin{align}\label{eq:Master Equation}
    \partial_{t}\hat{\rho}(t)&=-\frac{i}{\hbar}\left[\hat{\mathscr{H}}(t),\hat{\rho}(t)\right]+\sum_{i}\hat{\mathcal{L}}_{i,opt.}+\sum_{i}\hat{\mathcal{L}}_{i,dec.}\\ \hat{\mathcal{L}_{i}}&\equiv \hat{L}_{i}\hat{\rho}(t)\hat{L}_{i}^{\dagger}-\frac{1}{2}\left\{\hat{L}_{i}^{\dagger}\hat{L}_{i},\hat{\rho}(t)\right\}\notag
\end{align}
where $\hat{\rho}(t)$ and $\hat{\mathscr{H}}(t)$ are block-diagonal in the basis of ground, excited, and metastable spin states; explicitly $\hat{\rho}(t)\equiv\text{diag}\big[\hat{\rho}_{g}(t),\hat{\rho}_{e}(t),\hat{\rho}_{m}(t)\big]$ and $\hat{\mathscr{H}}(t)\equiv\text{diag}\big[\hat{H}_{g}(t)),\hat{H}_{e}(t),\hat{H}_{m}(t)\big]$. Due to the short lifetime of the excited state at room temperature \cite{10.1063/1.4870456,Fuchs2015}, we neglect the coherent dynamics of $\hat{H}_{e}(t)$. In addition, since the metastable states are off-resonant with the optical excitation \cite{PhysRevB.93.081207,PhysRevB.99.184102}, the metastable manifold \cite{LiuDi2024Tsvc} was approximated as a single state, which is the minimum number necessary to provide a ground state spin polarization mechanism in this model. 

The dissipative terms $\sum_{i}\hat{\mathcal{L}}_{i,opt.}$ and $\sum_{i}\hat{\mathcal{L}}_{i,dec.}$ in Eq.~\eqref{eq:Master Equation} simulate the optical cycle of absorption, spontaneous emission, and non-radiative ISC crossings as well as spin decoherence, respectively. The absorption and spontaneous emission jump operators are spin conserving and can be written as:
\begin{align}
    \big\{\hat{L}_{a}\big\}&=\sqrt{k_{a}}\left\{|e,m_{s}\rangle\langle g,m_{s}|\right\}\\
    \big\{\hat{L}_{e}\big\}&=\sqrt{k_{e}}\left\{|g,m_{s}\rangle\langle e,m_{s}|\right\}\label{eq:Le_ops}
\end{align}
where $k_{a}$ and $k_{e}$ are the associated absorption and spontaneous emission rates. The ISC jump operators can be written as:
\begin{align}
    \big\{\hat{L}_{1}\big\}&=\sqrt{k_{1}}|m\rangle\langle e,\pm3/2|\\
    \big\{\hat{L}_{2}\big\}&=\sqrt{k_{2}}|m\rangle\langle e,\pm1/2|\\
    \big\{\hat{L}_{3}\big\}&=\sqrt{k_{3}}|g,\pm3/2\rangle\langle m|\\
    \big\{\hat{L}_{4}\big\}&=\sqrt{k_{4}}|g,\pm1/2\rangle\langle m|
\end{align}
where $k_{1-4}$ are the associated ISC
rates. Similar optical cycle operators have been used in Refs.~\cite{PhysRevApplied.11.024013,PhysRevB.103.014403,PhysRevResearch.4.023022,PhysRevB.107.134117,10.1021/acs.nanolett.4c01333,10.1021/acs.nanolett.5c03056}. The spin decoherence operators consist of both transverse and longitudinal channels which can be written as:
\begin{align}
    \big\{\hat{L}_{T}\big\}&=\sqrt{k_{T}}\left\{\hat{\sigma}_{\pm,\left(m_{s}^{\prime},m_{s}\right)}\right\}\label{eq:LT_op}\\
    \big\{\hat{L}_{L}\big\}&=\sqrt{k_{L}}\left\{\hat{\sigma}_{z,\left(m_{s}^{\prime},m_{s}\right)}\right\}\label{eq:LL_op}
\end{align}
where $\hat{\sigma}_{\pm,\left(m_{s}^{\prime},m_{s}\right)}$ and $\hat{\sigma}_{z,\left(m_{s}^{\prime},m_{s}\right)}$ are $\hat{\sigma}_{\pm}$ and $\hat{\sigma}_{z}$ of the manifold spanned by $\left\{|m_{s}^{\prime}\rangle,|m_{s}\rangle\right\}$, and $k_{T}$ and $k_{L}$ are the associated transverse and longitudinal decoherence rates. Similar decoherence operators have been used in Refs.~\cite{PhysRevApplied.11.024013,PhysRevResearch.4.023022,PhysRevB.107.134117,10.1021/acs.nanolett.4c01333,10.1021/acs.nanolett.5c03056}. These rates are mapped to the spin relaxation ($T_{1}$) and dephasing ($T_{2}$) coherence times as follows:
\begin{align}
    &\begin{matrix}
        1/T_{1}=4k_{T} && 1/T_{2}=3k_{T}+4k_{L}\\
    \end{matrix}
\end{align}
with the constraint $T_{2}\leq(4/3)T_{1}$ following directly from the requirement that $k_{T}$, $k_{L}$, $T_{1}$, and $T_{2}$ be non-negative, real quantities.

The PL is calculated from the steady-state solution of Eq.~\eqref{eq:Master Equation} using:
\begin{align}
    \label{eq:PL_op}\widehat{PL}&=\sum_{m_{s}}\hat{L}^{\dagger}_{e}\hat{L}_{e}\\
    \label{eq:PL_ob}PL(B_{1},B_{0},\omega)&=Tr\left[\widehat{PL}\hat{\rho}(\tau_{ss})\right]\\\label{eq:PL_Con}
    \frac{\Delta PL}{PL}(B_{0},\omega)&=\frac{PL(B_{1},B_{0},\omega)-PL(0,B_{0},\omega)}{PL(0,B_{0},\omega)}
\end{align}
where $\widehat{PL}$ is the PL operator, $PL(B_{1},B_{0},\omega)$ is the observed PL, $\Delta PL/PL(B_{0},\omega)$ is the PL or ODMR Contrast, $\hat{L}_{e}$ in Eq.~\eqref{eq:PL_op} are the spontaneous emission jump operators from Eq.~\eqref{eq:Le_ops}, and $\hat{\rho}(\tau_{ss})$ is the steady-state solution of Eq.~\eqref{eq:Master Equation}. All ODMR simulations solved Eq.~\eqref{eq:Master Equation} using \texttt{qutip.mesolve} in Python, numerically evolving $\hat{\rho}(t)$ in time to the steady state.
\subsubsection{Natural Abundance 4H-SiC}
We simulate ODMR in 4H-SiC with natural abundance of $^{29}$Si ($I=1/2$ in 4.7$\%$ natural abundance) and $^{13}$C ($I=1/2$ in 1.1$\%$ natural abundance) isotopes by explicitly including the hyperfine interactions in Eq.~\eqref{eq:Hg_t}: 
\begin{align}
    \hat{H}_{g}(t)\rightarrow\hat{H}_{g}(t)+\sum_i\vec{I}_{i}\cdot\stackrel{\leftrightarrow}{A}_{i}\cdot\vec{S}\label{eq:Hgt_hyperfine}    
\end{align}
where $\vec{I}_{i}$ is the vector of nuclear spin operators for the i$^{th}$ magnetic nuclei with hyperfine coupling $\stackrel{\leftrightarrow}{A}_{i}$ to $\vec{S}$.

Due to the statistical distribution of nuclear spins throughout the sample, we calculate the most likely nuclear environments of the silicon vacancies with a binomial distribution \cite{PhysRevB.66.235202,CochraneC.J.2012Ioas}:
\begin{align}\label{eq:ensemble_probs}
    P_{ijk}&=p_{^{13}C_{b}}(i)\times p_{^{13}C_{a}}(j)\times p_{^{29}Si}(k)\\
    p_{^{13}C_{b}}(i)&\equiv \begin{pmatrix}3\notag\\i\end{pmatrix}\left(\eta_{^{13}C}\right)^{i}\left(1-\eta_{^{13}C}\right)^{3-i}\\
    p_{^{13}C_{a}}(j)&\equiv \begin{pmatrix}1\notag\\j\end{pmatrix}\left(\eta_{^{13}C}\right)^{j}\left(1-\eta_{^{13}C}\right)^{1-j}\\
    p_{^{29}Si}(k)&\equiv \begin{pmatrix}12\notag\\k\end{pmatrix}\left(\eta_{^{29}Si}\right)^{k}\left(1-\eta_{^{29}Si}\right)^{12-k}
\end{align}
where $P_{ijk}$ is the probability of $i$ nearest-neighbor basal $^{13}$C, $j$ nearest-neighbor axial $^{13}$C, and $k$ next-nearest neighbor $^{29}$Si interacting with the silicon vacancy spin through the hyperfine interaction, and $\eta_{^{13}C}=1.1\times10^{-2}$ and $\eta_{^{29}Si}=4.7\times10^{-2}$ are the natural abundance fractions. Axial and basal carbon sites are treated distinctly in Eq.~\eqref{eq:ensemble_probs} due to the $C_{3v}$ symmetry, resulting in distinct hyperfine interactions between the two sites. The dominant probabilities, and therefore nuclear ensembles, are $P_{000}\simeq54\%$, $P_{001}\simeq32\%$, $P_{002}\simeq9\%$, and $P_{100}\simeq2\%$.

Using Eq.~\eqref{eq:ensemble_probs}, the simulated ODMR of an ensemble of silicon vacancies in natural abundance SiC can be written in terms of the weighted sum:
\begin{align}
    PL_{N.A.}&=\sum_{k}P_{k}PL_{k}\\
    &=P_{000}\times PL_{000}+P_{001}\times PL_{001}+...\label{eq:PL_nat_ab_sum}
\end{align}
where $PL_{000}$ and $PL_{001}$ are the calculated PL with zero magnetic nuclei and one $^{29}$Si in the vicinity of the silicon vacancy, respectively. For computational tractability, we only calculate ODMR of the $PL_{000}$ and $PL_{001}$ ensembles in the natural abundance simulations. 

\subsection{Floquet-Schrieffer-Wolff Transformation for few-level Hamiltonians}\label{sec:FSW}
In this section, we introduce a Floquet-Schrieffer-Wolff (FSW) transformation used to derive effective time-independent two-level and three-level Hamiltonians of multi-photon ODMR transitions of silicon vacancies in isotopically-pure 4H-SiC. 
\subsubsection{Floquet-Sambe Extended Basis}
As the Hamiltonian is periodic in time, i.e. $\hat{H}_{g}(t)=\hat{H}_{g}(t+2\pi/\omega)$, Floquet theory \cite{PhysRev.138.B979} is a natural representation to analyze the dynamics and obtain a time-independent Hamiltonian of the driven system. Within Floquet theory, the time-dependent Schr\"odinger equation becomes:
\begin{align}\label{eq:Floquet_eigenvalue}
    \left[\hat{H}_{g}(t)-i\hbar\partial_{t}\right]|\Phi(t)\rangle=\epsilon|\Phi(t)\rangle
\end{align}
where $|\Phi(t)\rangle$ is a Floquet state with quasi-energy $\epsilon$. Equation~\eqref{eq:Floquet_eigenvalue} can then represented in Sambe space \cite{PhysRevA.7.2203} with an expansion of the basis in the Fourier modes of the drive with:
\begin{align}
    \hat{H}_{g}(t)&=\sum_{m} e^{-im\omega t}\hat{H}_{m}=\hat{H}_{0}+\hat{V}\left(e^{-i\omega t}+e^{+i\omega t}\right)\\
    |\Phi(t)\rangle&=\sum_{m}e^{-im\omega t}|\phi_{m}\rangle
\end{align}
to obtain:
\begin{align}
    \left[\widehat{H}_{0}-m\hbar\omega\stackrel{\leftrightarrow}{1}\right]|\phi_{m}\rangle+\hat{V}\bigg[|\phi_{m-1}\rangle+|\phi_{m+1}\rangle\bigg]=\epsilon|\phi_{m}\rangle\label{eq:Floquet_Sambe_Eigenvalue_Equation}
\end{align}
where:
\begin{align}
    \widehat{H}_{0}&=D\left(\hat{S}_{z}^{2}-\frac{5}{4}\hat{1}\right)+\tilde{B}_{0}\hat{S}_{z}\label{eq:Floquet_H0}\\
    \hat{V}&=\frac{1}{2}\Omega_{\Large g}\hat{S}_{x}+\frac{1}{2}\Omega_{\Large g_{3\perp}}\left\{\left\{\hat{S}_{x},\hat{S}_{y}\right\},\hat{S}_{z}\right\}\label{eq:Floquet_V}
\end{align}
where $\tilde{B}_{0}\equiv g\mu_{B}B_{0}$, $\Omega_{\Large g}\equiv g\mu_{B}B_{1}$ and $\Omega_{\Large g_{3\perp}}\equiv g_{3\perp}\mu_{B}B_{1}$ are defined in energy units for convenience. The result in Equation~\eqref{eq:Floquet_Sambe_Eigenvalue_Equation} is a time-independent Hamiltonian which can be represented in the infinite-dimensional tri-diagonal Floquet Hamiltonian matrix:
\begin{align}
    \widehat{H}_{F}&=\langle\phi_{n}|\left[\widehat{H}_{0}-m\hbar\omega\stackrel{\leftrightarrow}{1}\right]|\phi_{m}\rangle+\langle\phi_{n}|\hat{V}|\phi_{m-1}\rangle\notag\\&+\langle\phi_{n}|\hat{V}|\phi_{m+1}\rangle\notag\\
    &\doteq
    \begin{pmatrix}
        \ddots & \ddots & 0 & 0 & 0\\[6pt]
        \ddots & \hat{H}_{0}-\hbar\omega & \hat{V} & 0 & 0\\[6pt]
        0 & \hat{V} & \hat{H}_{0} & \hat{V} & 0\\
        0 & 0 & \hat{V} & \hat{H}_{0}+\hbar\omega & \ddots\\
        0 & 0 & 0 & \ddots & \ddots    
    \end{pmatrix}
    \label{eq:Floquet_matrix}
\end{align}
where the major rows and columns label the Fourier modes, and the minor rows and columns label the spin quantum numbers.

\subsubsection{First Order Schrieffer-Wolff Transformation}\label{sec:SW_transformation}
Although the Floquet Hamiltonian in Equation~\eqref{eq:Floquet_matrix} is of infinite dimension, the Fourier expansion is typically truncated at a cutoff harmonic $M$, as the low-$M$ harmonics dominate the dynamics while high-$M$ harmonics provide corrections beyond the rotating wave approximation. Regardless of the cutoff harmonic taken, the key insight is that near a spin transition, $\widehat{H}_{F}$ consists of a small, near-detuned manifold of states $\{|\mathcal{N}\rangle\}$ and a large manifold of far-detuned states $\{|\mathscr{F}\rangle\}$, with couplings $\hat{V}_{\mathcal{N}\mathscr{F}}$ and $\hat{V}_{\mathscr{F}\mathcal{N}}$ between them. Therefore, $\widehat{H}_{F}$ can be represented as follows near a given spin transition to reflect this:
\begin{align}
    \widehat{H}_{F} &\doteq
    \begin{pmatrix}
        \hat{H}_{\mathcal{N}}& \hat{V}_{\mathcal{N}\mathscr{F}}\\[6pt]
    \hat{V}_{\mathscr{F}\mathcal{N}} & \hat{H}_{\mathscr{F}}
    \end{pmatrix}\label{eq:Floquet_NF}
\end{align}
where $\hat{H}_{\mathcal{N}}$ and $\hat{H}_{\mathscr{F}}$ are the Hamiltonians of the $\{|\mathcal{N}\rangle\}$ and $\{|\mathscr{F}\rangle\}$ subspaces, respectively.

$\widehat{H}_{F}$ can then be first-order block diagonalized with a Schrieffer-Wolff transformation \cite{PhysRev.149.491}:
\begin{align}
    \widehat{H}_{F}^{\prime}&=e^{S}\widehat{H}_{F}e^{-S}\notag\\
    &=\widehat{H}_{F}+\left[\hat{S},\widehat{H}_{F}\right]+\frac{1}{2}\left[\hat{S},\left[\hat{S},\widehat{H}_{F}\right]\right]+...
\end{align}
to obtain:
\begin{align}
    \widehat{H}_{F}^{\prime}&\simeq\hat{H}_{\mathcal{N}}+\hat{H}_{\mathscr{F}}+\frac{1}{2}\left[\hat{S},\hat{V}_{\mathcal{N}\mathscr{F}}+\hat{V}_{\mathscr{F}\mathcal{N}}\right]
\end{align}
where $\hat{S}$ is the anti-Hermitian matrix satisfying:
\begin{align}
    \hat{V}_{\mathcal{N}\mathscr{F}}+\hat{V}_{\mathscr{F}\mathcal{N}}+\left[\hat{S},\hat{H}_{\mathcal{N}}+\hat{H}_{\mathscr{F}}\right]=0
\end{align}
Finally, the effective few-level Hamiltonian near a multi-photon ODMR transition is the projection of $\widehat{H}_{F}^{\prime}$ onto the $\{|\mathcal{N}\rangle\}$ subspace:
\begin{align}
    \widehat{H}_{eff}=\hat{H}_{\mathcal{N}}+\frac{1}{2}\left[\hat{S},\hat{V}_{\mathcal{N}\mathscr{F}}+\hat{V}_{\mathscr{F}\mathcal{N}}\right]_{\{|\mathcal{N}\rangle\}}\label{eq:Heff_sym}
\end{align}

\subsubsection{Second Order Schrieffer-Wolff Transformation}\label{sec:SW_transformation_2}

The effective Hamiltonian Eq.~\eqref{eq:Heff_sym} arising from the first order Schrieffer-Wolff transformation in Sec.~\ref{sec:SW_transformation} is a sufficient description to $\mathcal{O}\left[(B_{1})^{3}\right]$, such as for two-photon transitions. However, it fails to describe the dynamics of the multiphoton spin transitions to $\mathcal{O}\left[(B_{1})^{4}\right]$, which is the minimum necessary to describe three photon transitions. 

To obtain an effective few-level Hamiltonian to $\mathcal{O}\left[(B_{1})^{4}\right]$, the FSW transformation described in Section~\ref{sec:SW_transformation} is extended to second order. We first introduce the order tracking parameter $\lambda$ using $B_{1}\rightarrow\lambda B_{1}$. The Floquet Hamiltonian then becomes:
\begin{align}
    \widehat{H}_{F}=\hat{H}_{\mathcal{N}}^{(0)}+\lambda\hat{H}_{\mathcal{N}}^{(1)}+\hat{H}_{\mathscr{F}}^{(0)}+\lambda\hat{H}_{\mathscr{F}}^{(1)}+\lambda\left(\hat{V}_{\mathcal{N}\mathscr{F}}+\hat{V}_{\mathscr{F}\mathcal{N}}\right)\label{eq:Floquet_2nd_order}
\end{align}
where $\hat{H}_{\mathcal{N}}^{(0)}$ and $\hat{H}_{\mathscr{F}}^{(0)}$ are the bare Floquet energies $\widehat{H}_{0}-m\hbar\omega\stackrel{\leftrightarrow}{1}$, $\hat{H}_{\mathcal{N}}^{(1)}$ and $\hat{H}_{\mathscr{F}}^{(1)}$ are the matrix elements of $\hat{V}$ (Eq.~\eqref{eq:Floquet_V}) {\it within} $\{|\mathcal{N}\rangle\}$ and $\{|\mathscr{F}\rangle\}$, and $\hat{V}_{\mathcal{N}\mathscr{F}}$ and $\hat{V}_{\mathscr{F}\mathcal{N}}$ are the matrix elements {\it between} $\{|\mathcal{N}\rangle\}$ and $\{|\mathscr{F}\rangle\}$. A second-order Schrieffer-Wolff transformation is then implemented:
\begin{align}
    \widehat{H}_{F}^{\prime}=e^{S}\widehat{H}_{F}e^{-S}
\end{align}
with $\hat{S}=\lambda\hat{S}^{(1)}+\lambda^{2}\hat{S}^{(2)}$, where $\hat{S}^{(1)}$ and $\hat{S}^{(2)}$ satisfy:
\begin{align}
    \hat{V}_{\mathcal{N}\mathscr{F}}+\hat{V}_{\mathscr{F}\mathcal{N}}+\left[\hat{S}^{(1)},\hat{H}_{\mathcal{N}}^{(0)}+\hat{H}_{\mathscr{F}}^{(0)}\right]&=0\\
    \left[\hat{S}^{(2)},\hat{H}_{\mathcal{N}}^{(0)}+\hat{H}_{\mathscr{F}}^{(0)}\right]+\left[\hat{S}^{(1)},\hat{H}_{\mathcal{N}}^{(1)}+\hat{H}_{\mathscr{F}}^{(1)}\right]&=0
\end{align}
Keeping terms $\mathcal{O}\left[\lambda^{4}\right]$, one obtains the {\it second-order} block diagonalized Floquet Hamiltonian and effective few-level Hamiltonian:
\begin{align}
    \widehat{H}_{F}^{\prime}&=\hat{H}_{\mathcal{N}}^{(0)}+\hat{H}_{\mathscr{F}}^{(0)}+\frac{1}{2}\left[\hat{S}^{(1)}+\hat{S}^{(2)},\hat{V}_{\mathcal{N}\mathscr{F}}+\hat{V}_{\mathscr{F}\mathcal{N}}\right]\notag\\
    \widehat{H}_{eff}&=\hat{H}_{\mathcal{N}}^{(0)}+\frac{1}{2}\left[\hat{S}^{(1)}+\hat{S}^{(2)},\hat{V}_{\mathcal{N}\mathscr{F}}+\hat{V}_{\mathscr{F}\mathcal{N}}\right]_{\{|\mathcal{N}\rangle\}}\label{eq:Heff_sym_2nd_order}
\end{align}
\begin{figure*}[t!]
    \centering
    \subfloat[]{\includegraphics[width=0.49\linewidth]{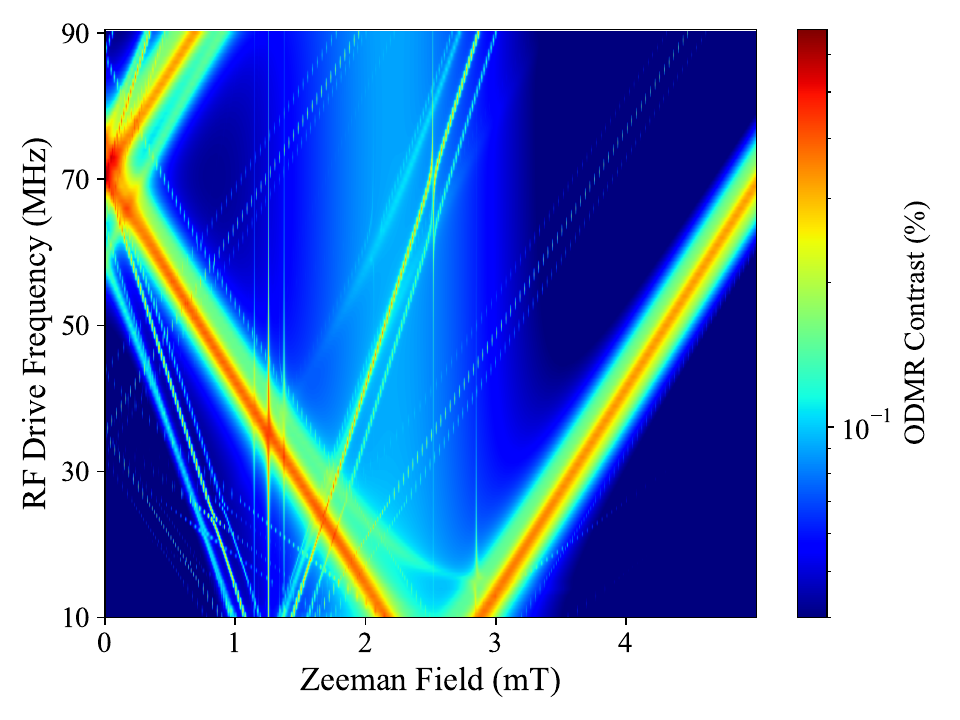}
    }
    \subfloat[]{\includegraphics[width=0.49\linewidth]{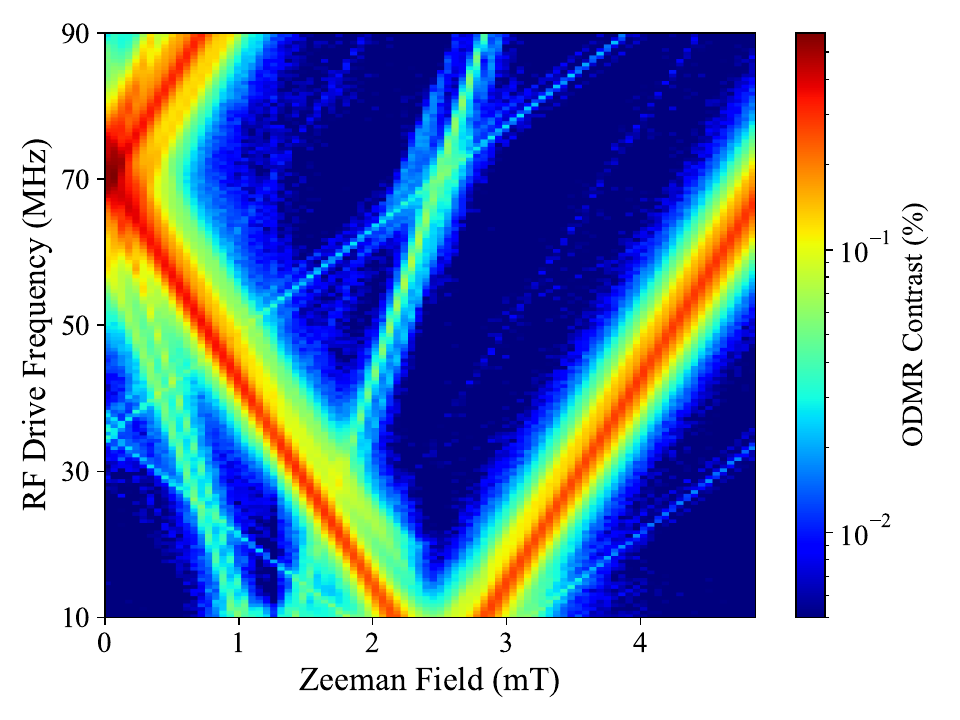}
    }
\caption{\justifying Room temperature ODMR Contrast of ${\rm V}_{\rm 2}$ silicon vacancies in natural abundance 4H-SiC, depicted in RF drive frequency versus Zeeman field phase space on a logarithmic color scale. (a) Simulated ODMR Contrast including hyperfine interactions with up to one next-nearest-neighbor $^{29}$Si nuclear spin, utilizing Eqs.~\eqref{eq:PL_Con} and \eqref{eq:PL_nat_ab_sum} and the methods of Section~\ref{sec:ODMR_sims_methods}. (b) Measured ODMR measurement following the methods of Section~\ref{sec:ODMR_measurements_methods}.}
\label{fig:natural_ab_odmr_sim_data_compare}
\end{figure*}

\section{Room Temperature ODMR and Analysis of Multiphoton Features}\label{sec:Analysis_of_ODMR_Transition_Lines}
In this section, we explore the ODMR spectrum of ${\rm V}_{\rm 2}$ silicon vacancies in both natural abundance and isotopically-pure 4H-SiC with color maps in RF drive frequency versus Zeeman field strength phase space, and catalog the observed spectral features. We provide a transition-by-transition description of each ODMR spectral feature, deriving effective two- and three-level Hamiltonians using the FSW transformation in Section~\ref{sec:FSW}. In order to analyze the selection rules of the multiphoton spin transitions with respect to the RF drive polarization, it is useful to define the following effective two-level single-quantum (SQ) and DQ circularly-polarized Rabi drives:
\begin{align}
    \hat{\Omega}_{g}&=\frac{\Omega_{g}}{2}\left(e^{-i\omega t}\hat{\sigma}_{+}+e^{+i\omega t}\hat{\sigma}_{-}\right)\label{eq:g_drive_op}\\
    \hat{\Omega}_{g}^{\star}&=\frac{\Omega_{g}}{2}\left(e^{+i\omega t}\hat{\sigma}_{+}+e^{-i\omega t}\hat{\sigma}_{-}\right)\label{eq:g_drive_star_op}\\
    \hat{\Omega}_{\Large g_{3\perp}}&=\frac{\Omega_{\Large g_{3\perp}}}{2}\left(e^{-i\omega t}\hat{\sigma}_{+}^{2}+e^{+i\omega t}\hat{\sigma}_{-}^{2}\right)\label{eq:g3_drive_op}\\
    \hat{\Omega}_{\Large g_{3\perp}}^{\star}&=\frac{\Omega_{\Large g_{3\perp}}}{2}\left(e^{+i\omega t}\hat{\sigma}_{+}^{2}+e^{-i\omega t}\hat{\sigma}_{-}^{2}\right)\label{eq:g3_drive_star_op}
\end{align}
where $\hat{\Omega}_{g}$ and $\hat{\Omega}_{\Large g_{3\perp}}$ are the co-rotating Rabi fields arising from the $g$ and $g_{3\perp}$ RF drive couplings, respectively, while $\hat{\Omega}_{g}^{\star}$ and $\hat{\Omega}_{\Large g_{3\perp}}^{\star}$ are the associated counter-rotating fields.

\subsection{Low-Field Silicon Vacancy ODMR Spectra}

\subsubsection{Natural Abundance 4H-SiC}
Figure~\ref{fig:natural_ab_odmr_sim_data_compare}(a) shows the simulated ODMR map in RF drive frequency versus Zeeman field strength phase space of silicon vacancies in natural abundance 4H-SiC. The optical rates used in the simulation were (in $\mu s^{-1}$) $k_{a}=0.05$, $k_{e}=56$, $k_{1}=32$, $k_{2}=108.1$, $k_{3}=1.6$, and $k_{4}=3.09$ using Ref.~\cite{LiuDi2024Tsvc} as a guide. The RF field strength used was $B_{1}\simeq54~\mu$T, which corresponds to a Rabi frequency of $1.3$ MHz for the brightest spectral line in Fig.~\ref{fig:natural_ab_odmr_sim_data_compare}(a). The coherence times used were $T_{1}=400$ $\mu s$ and $T_{2}=42$ $\mu s$. The hyperfine coupling tensors to next-nearest neighbor $^{29}$Si nuclei are isotropic with $A_{Si}\simeq8$ MHz \cite{PhysRevB.66.235202,CochraneC.J.2012Ioas}. Figure~\eqref{fig:natural_ab_odmr_sim_data_compare}(b) displays experimental ODMR data that matches the simulated ODMR quite well. The RF power used was $\simeq30$ dBm, corresponding to an expected Rabi frequency of $\approx1.2$ MHz. Therefore, we consider the RF field strength in the ODMR simulation calibrated to the applied RF power in the experiment. However, the spectral lines are not as sharp experimentally, as hyperfine interactions with $^{13}$C and multiple $^{29}$Si nuclei were not considered in the simulation. Thus, the sharp spectral features seen in the ODMR simulation appear broadened and attenuated in the ODMR measurement.

\subsubsection{Isotopically-Purified 4H-SiC}
\begin{figure*}[t!]
    \centering
    \subfloat[]{\includegraphics[width=0.49\linewidth]{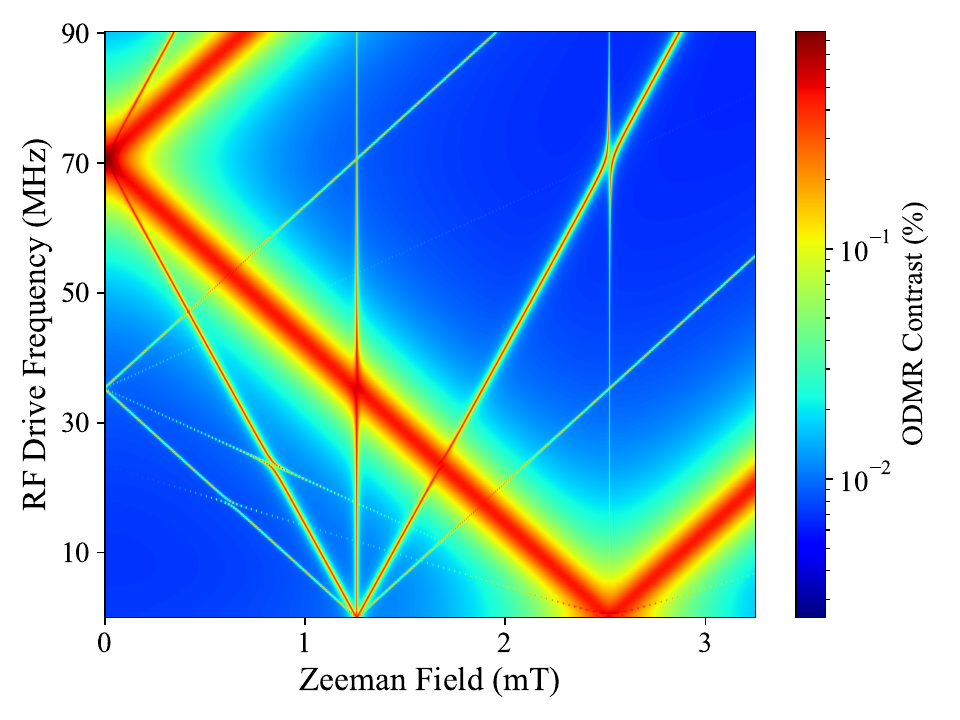}
    }
    \subfloat[]{\includegraphics[width=0.49\linewidth]{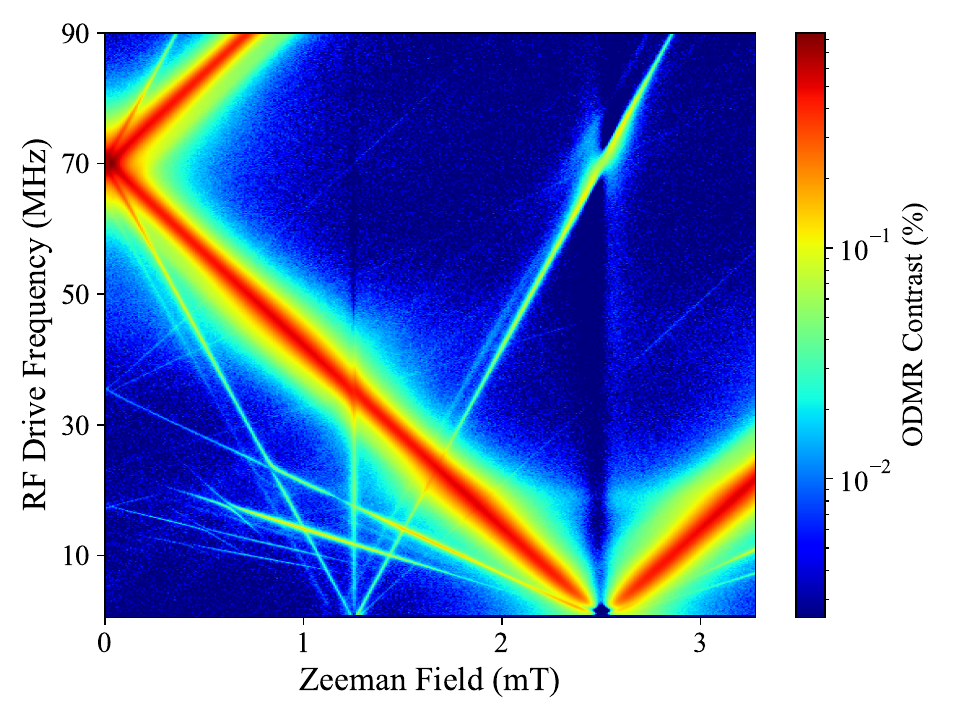}
    }
  \caption{\justifying Room temperature ODMR Contrast of ${\rm V}_{\rm 2}$ silicon vacancies in isotopically-purified 4H-SiC, depicted in RF drive frequency versus Zeeman field phase space on a logarithmic color scale. (a) Simulated ODMR Contrast Eq.\eqref{eq:PL_Con} using the same parameters as Fig.~\ref{fig:natural_ab_odmr_sim_data_compare}, but with hyperfine interactions neglected, following the methods of Section~\ref{sec:ODMR_sims_methods}. (b) Measured ODMR Contrast following the methods of Section~\ref{sec:ODMR_measurements_methods}.}
\label{fig:isopure_odmr_sim_data_compare}
\end{figure*}
\begin{figure}[b]
    \centering
    {\includegraphics[width=0.99\linewidth]{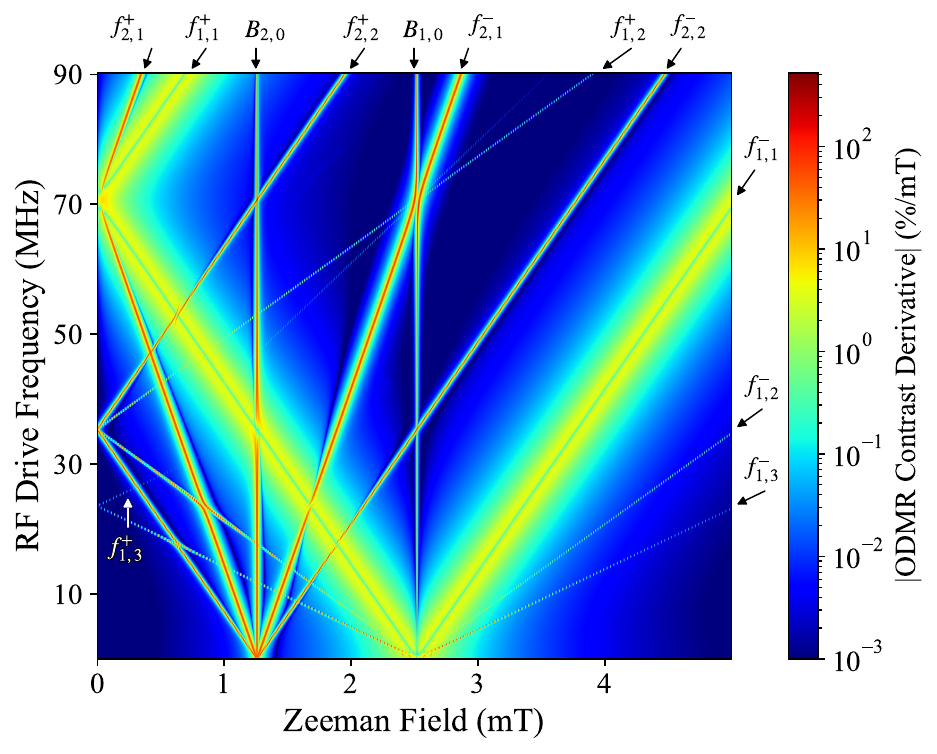}
    }
  \caption{\justifying Absolute value of the magnetic field derivative of the simulated ODMR Contrast shown in Fig.~\ref{fig:isopure_odmr_sim_data_compare}(a), depicted in RF drive frequency versus Zeeman field phase space on a logarithmic color scale. Spectral lines with finite slope are labeled as $f^{\pm}_{\Delta m_{s},\Delta N}$ in Eq.~\eqref{eq:spin_lines} and vertical spectral lines are labeled $B_{\Delta m_{s},\Delta N}$, where the subscripts label the change in spin quantum number ($\Delta m_{s}$) and Fourier mode ($\Delta N$).}
\label{fig:isopure_odmr_sim_data_derivative}
\end{figure}

Figure~\ref{fig:isopure_odmr_sim_data_compare} shows simulated and measured ODMR maps of silicon vacancies in isotopically-pure 4H-SiC in RF drive frequency versus Zeeman field strength phase space. The same simulation parameters were used for Fig.~\ref{fig:isopure_odmr_sim_data_compare}(a) as in Fig.~\eqref{fig:natural_ab_odmr_sim_data_compare}(a), except now with the hyperfine interactions neglected. The RF power used in Fig.~\ref{fig:isopure_odmr_sim_data_compare}(b) was 15 dBm, corresponding to the same expected Rabi frequency ($\approx1.2$ MHz) as in Fig.~\ref{fig:natural_ab_odmr_sim_data_compare}(b). Thus, the ODMR simulation and measurement of the isotopically-pure sample were also calibrated with respect to RF drive power. From comparing Figs.~\ref{fig:natural_ab_odmr_sim_data_compare} and \ref{fig:isopure_odmr_sim_data_compare}, it is evident that the isotopic purification both sharpens the ODMR spectral lines and reveals new spectral features, such as the vertical spectral lines and anticrossings of spectral lines along the line $hf=g\mu_{B}B_{0}$, where $f=\omega/2\pi$ is the RF drive frequency. Remarkably, these novel spectral features are also clearly observed in the experimental data, shown in Fig.~\ref{fig:isopure_odmr_sim_data_compare}(b). Figure~\ref{fig:isopure_odmr_sim_data_derivative} shows the magnitude of the Zeeman field derivative of the ODMR contrast in Fig.~\ref{fig:isopure_odmr_sim_data_compare}(a), in which the color depicts the sharpness or slope of the ODMR spectral lines, and more clearly shows the weaker features.

The experimental ODMR spectra in Fig.~\ref{fig:isopure_odmr_sim_data_compare}(b) display a few distinctions from the simulated spectra in Fig.~\ref{fig:isopure_odmr_sim_data_compare}(a). First, the PL contrast of some of the multi-photon spectral features, such as $f_{1,2}^{-}$ and $f_{1,3}^{-}$, appears to be enhanced in the experimental data due to harmonics in the RF drive. This is also the cause of some spurious spectral lines that do not correspond to a labeled feature in Fig.~\ref{fig:isopure_odmr_sim_data_derivative}, such as those with $1/4$ and $1/5$ of the slope of $f_{1,1}^{-}$, which would intercept the vertical axis at $f\simeq17.5$ and $f\simeq14$ MHz, respectively. Next, $B_{2,0}$ above $f\simeq35$ MHz and $B_{1,0}$ at all measured frequencies appear as faint dips, distinct from the sharp peaks in the simulated spectra, which were previously explained \cite{PhysRevB.103.014403} by hyperfine fields or a small misalignment of the Zeeman field with the silicon vacancy symmetry axis. Finally, we attribute the faint spectral lines parallel to $f_{2,1}^{-}$ (see labeling in Fig.~\ref{fig:isopure_odmr_sim_data_derivative}) that intercept the horizontal axis at $\approx1.17$ mT to a small ensemble of silicon vacancies with ZFS $D\simeq33$ MHz, which could arise from a tilted quantization of $\approx11\degree$ relative to the majority ensemble or a stray longitudinal electric field \cite{PhysRevB.110.024419}. 

We now introduce our convention for labeling the spectral features in Figs.~\ref{fig:isopure_odmr_sim_data_compare} and \ref{fig:isopure_odmr_sim_data_derivative}, with labels shown explicitly in Fig.~\ref{fig:isopure_odmr_sim_data_derivative}. Neglecting Bloch-Siegert and AC Stark shifts, each optically-bright ODMR line can be characterized by the changes in spin quantum number and Fourier mode with the equation:
\begin{align}\label{eq:spin_lines}
    \Delta N h f^{\pm}=\lvert2D\pm\Delta m_{s}g\mu_{B}B_{0}\rvert
\end{align}
where $\Delta m_{s}$ is the change in spin quantum number and $\Delta N$ is the change in Fourier mode, respectively. Conveniently, Eq.~\eqref{eq:spin_lines} is the equation of a line in RF drive frequency versus magnetic field phase space, with vertical and horizontal intercepts:
\begin{align}
    f(\Delta N)&=\frac{2D}{\Delta N}\\
    B_{0}(\Delta m_{s})&=\frac{2D}{g\mu_{B}\Delta m_{s}}
\end{align}
where $f(\Delta N)$ and $B_{0}(\Delta m_{s})$ are the RF drive frequency and Zeeman magnetic field intercepts, respectively. Thus, single-photon, two-photon, and three-photon transitions would be expected to have the respective vertical intercepts near $\simeq70$ MHz, $\simeq35$ MHz, and $\simeq23$ MHz, while SQ and DQ transitions would be expected to have horizontal intercepts near $\simeq2.5$ mT and $\simeq1.25$ mT, respectively. The vertical lines in Figs.~\ref{fig:isopure_odmr_sim_data_compare} and \ref{fig:isopure_odmr_sim_data_derivative} can also be characterized by Eq.~\eqref{eq:spin_lines} and correspond to multiphoton spin transitions with $\Delta N=0$, as explained in Section~\ref{sec:dN0}. Therefore, we label the spectral features in Figs.~\ref{fig:isopure_odmr_sim_data_compare} and \ref{fig:isopure_odmr_sim_data_derivative} with labels $f_{\Delta m_{s},\Delta N}$ for ODMR spectral lines with finite slope, and $B_{\Delta m_{s},\Delta N}$ for the vertical spectral lines.

\begin{figure*}[t]
    \centering
    \begin{minipage}[t]{0.448\linewidth}
        \vspace{0pt} 
        \centering
        \subfloat[]{\includegraphics[width=\linewidth]{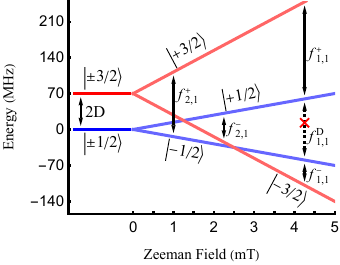}}
    \end{minipage}
        \begin{minipage}[t]{0.522\linewidth}
        \vspace{0pt} 
        \centering
        \subfloat[]{\includegraphics[width=\linewidth]{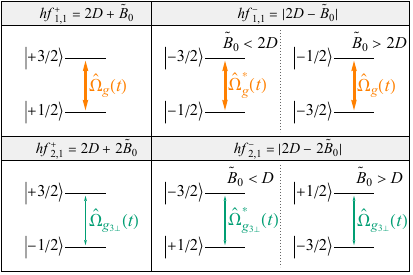}}
    \end{minipage}
    \caption{\justifying Single-photon ($\Delta N=1$) spin transitions of ${\rm V}_{\rm 2}$ silicon vacancies. (a) Diagram of ground spin state energies as a function of Zeeman magnetic field, with single-photon spin transition frequencies indicated by arrows. Optically-detectable spin transitions are indicated with solid arrows, while the optically-dark transition $f_{1,1}^{\text{D}}$ is indicated by a dashed arrow with a red `$\times$'. The subscripts in the resonant frequency label the change in both spin quantum number and Fourier mode $(\Delta m_{s},\Delta N)$. (b) Table of single-photon spin transitions depicted as effective two level systems with the respective resonance condition in the heading. The resonant drive operator of each spin transition is indicated using the definitions in Eqs.~\eqref{eq:g_drive_op}-\eqref{eq:g3_drive_star_op}, denoting co-rotating ($\hat{\Omega}_{g}$, $\hat{\Omega}_{\Large g_{3\perp}}$) or counter-rotating ($\hat{\Omega}_{g}^{\star}$, $\hat{\Omega}_{\Large g_{3\perp}}^{\star}$) polarizations driving SQ ($\hat{\Omega}_{g}~-$ orange) or DQ ($\hat{\Omega}_{\Large g_{3\perp}}~-$ teal) subspaces.}
    \label{fig:single-photon transitions}
\end{figure*}

\subsection{Single-Photon ODMR Features}\label{sec:dN1}
Figure~\ref{fig:single-photon transitions} shows the energy versus magnetic field diagrams of the single-photon transitions, which include both SQ and DQ features with vertical intercepts in Figs.~\ref{fig:natural_ab_odmr_sim_data_compare}-\ref{fig:isopure_odmr_sim_data_derivative} at $f\simeq 2D/h\simeq70$ MHz. $f_{1,1}^{\pm}$ are the SQ spectral features involving spin transitions between $|\pm3/2\rangle$ and $|\pm1/2\rangle$, driven by $\hat{\Omega}_{g}$ and $\hat{\Omega}_{g}^{\star}$, and are the brightest transitions in Figs.~\ref{fig:natural_ab_odmr_sim_data_compare} and \ref{fig:isopure_odmr_sim_data_compare}. $f_{2,1}^{\pm}$ are the DQ spectral features involving spin transitions between $|\pm3/2\rangle$ and $|\mp1/2\rangle$, and are driven by $\hat{\Omega}_{\Large g_{3\perp}}$ and $\hat{\Omega}_{\Large g_{3\perp}}^{\star}$. The transition $f_{1,1}^{D}$ between $|+1/2\rangle$ and $|-1/2\rangle$ is also indicated in Fig.~\ref{fig:single-photon transitions}(a), which is optically-dark in the absence of spin-mixing magnetic fields \cite{Patel2024}.

\subsection{Vertical ODMR Features --- $\Delta N=0$}\label{sec:dN0}
Figure~\ref{fig:vertical two-photon transitions} shows the energy versus magnetic field diagrams of the two-photon, $\Delta N=0$ spin transitions, which result in both SQ and DQ features. These features occur at the value of the Zeeman field at which the energy of $|-3/2\rangle$ crosses with $|1/2\rangle$ (for $B_{1,0}$) or $|-1/2\rangle$ (for $B_{2,0}$) or, forming $\Lambda-$ and V$-$systems, respectively. Because the initial and final spin states are degenerate, energy must be conserved, causing $\Delta N=0$ and the corresponding ODMR features to lack a vertical intercept. 

\subsubsection{The $B_{2,0}$ ODMR Feature}
\begin{figure*}[t]
    \centering
    \begin{minipage}[t]{0.448\linewidth}
        \vspace{0pt} 
        \centering
        \subfloat[]{\includegraphics[width=\linewidth]{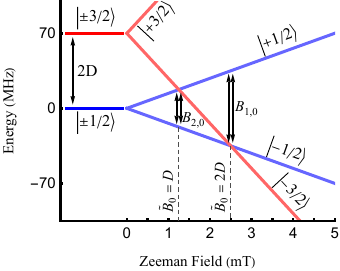}}
    \end{minipage}
        \begin{minipage}[t]{0.522\linewidth}
        \vspace{0pt} 
        \centering
        \subfloat[]{\includegraphics[width=\linewidth]{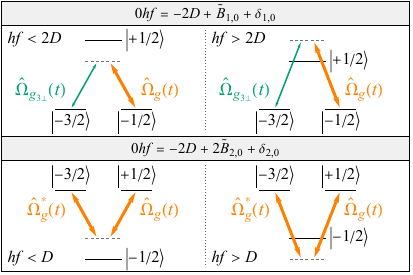}}
    \end{minipage}
    \caption{\justifying Two-photon, $\Delta N=0$ spin transitions of ${\rm V}_{\rm 2}$ silicon vacancies, resulting in the vertical ODMR spectral lines $B_{1,0}$ and $B_{2,0}$ in Figs.~\ref{fig:isopure_odmr_sim_data_compare} and \ref{fig:isopure_odmr_sim_data_derivative} with the subscripts labeling the change in both spin quantum number and Fourier mode $(\Delta m_{s},\Delta N)$. (a) Diagram of ground spin state energies as a function of Zeeman magnetic field. The two-photon spin transition frequencies occur at the level crossings of $|+1/2\rangle$ with $|-3/2\rangle$ ($\tilde{B}_{2,0}\equiv g\mu_{B}B_{2,0}=D$), and $|-1/2\rangle$ with $|-3/2\rangle$ ($\tilde{B}_{1,0}\equiv g\mu_{B}B_{1,0}=2D$). The double arrows indicate the energy separation between the two degenerate states and their virtual intermediate state. (b) Table of two-photon spin transitions between the two degenerate states and their intermediate state, arranged as $\Lambda$ ($B_{1,0}$) or V $-$ systems ($B_{2,0}$), with the resonance condition including the AC Stark shift ($\delta_{1,0}$ or $\delta_{2,0}$) in the heading. The resonant drive operators involved in each spin transition are indicated using the definitions in Eqs.~\eqref{eq:g_drive_op}-\eqref{eq:g3_drive_star_op}, denoting co-rotating ($\hat{\Omega}_{g}$, $\hat{\Omega}_{\Large g_{3\perp}}$) or counter-rotating ($\hat{\Omega}_{g}^{\star}$, $\hat{\Omega}_{\Large g_{3\perp}}^{\star}$) components with polarizations driving SQ ($\hat{\Omega}_{g}~-$ orange) or DQ ($\hat{\Omega}_{\Large g_{3\perp}}~-$ teal) subspaces.}
    \label{fig:vertical two-photon transitions}
\end{figure*}

$B_{2,0}$ is a $\Delta m_{s}=2$ and $\Delta N=0$ ODMR feature manifesting as a vertical line at $\tilde{B}_{0}\simeq D$ ($\approx1.25$ mT) in Figs.~\ref{fig:isopure_odmr_sim_data_compare} and \ref{fig:isopure_odmr_sim_data_derivative}. Contrary to the single-photon transitions, which are resonant with only a single component of the Rabi drive (co-rotating or counter-rotating) as indicated in Fig.~\ref{fig:single-photon transitions}, $B_{2,0}$ necessarily needs a non-zero linear RF drive polarization projection as shown in the bottom panel of Fig.~\ref{fig:vertical two-photon transitions}(b). Thus, $B_{2,0}$ is expected to vanish under perfectly circularly-polarized RF drive excitation.

Using the FSW transformation described in Section~\ref{sec:FSW} with cutoff harmonic $M_{\text{max.}}=\pm1$ and near-detuned manifold $\left\{|\mathcal{N}\rangle\right\}=\left\{|1/2,0\rangle,|-3/2,0\rangle\right\}$, the effective two-level Hamiltonian of $B_{2,0}$ was obtained:
\begin{align}
    \widehat{H}_{2,0}&\simeq \left\{-2D+2\tilde{B}_{0}+\delta_{2,0}\right\}\hat{S}_{z}^{\prime}+V_{2,0}\hat{S}_{x}^{\prime}\label{eq:Heff_2,0}
\end{align}
where $\hat{S}_{x}^{\prime}$ and $\hat{S}_{z}^{\prime}$ are the effective spin operators of the $\left\{|m_{s},N\rangle^{\prime}\right\}=\left\{|1/2,0\rangle^{\prime},|-3/2,0\rangle^{\prime}\right\}$ subspace, $\delta_{2,0}$ is the AC Stark shift, $V_{2,0}$ is the effective RF drive coupling, and $N$ is the Fourier mode degree of freedom. The state $|...\rangle^{\prime}$ denotes the dressing of the state $|...\rangle$ by the Schrieffer-Wolff transformation. Explicitly, the AC Stark shifts and effective resonant Rabi frequency ($\Omega_{2,0}=2V_{2,0}$) are (to $\mathcal{O}\left[B_{1}^{3}\right]$):
\begin{widetext}
    \begin{align}
        \delta_{2,0}&\simeq\frac{\Omega_{\Large g}^{2}}{8}\Bigg[3\frac{(\tilde{B}_{0}-2D)}{(\tilde{B}_{0}-2D)^{2}-\hbar^{2}\omega^{2}}-3\frac{(\tilde{B}_{0}+2D)}{(\tilde{B}_{0}+2D)^{2}-\hbar^{2}\omega^{2}}+4\frac{\tilde{B}_{0}}{\tilde{B}_{0}^{2}-\hbar^{2}\omega^{2}}\Bigg]+3\Omega_{\Large g_{3\perp}}^{2}\Bigg[\frac{(2\tilde{B}_{0}-2D)}{(2\tilde{B}_{0}-2D)^{2}-\hbar^{2}\omega^{2}}\Bigg]\label{eq:delta_2,0}\\
        \Omega_{2,0}&\simeq\frac{\sqrt{3}\Omega_{\Large g}^{2}}{2}\left(\frac{\tilde{B_{0}}}{\tilde{B_{0}}^{2}-\hbar^{2}\omega^{2}}-\frac{\tilde{B}_{0}-2D}{(\tilde{B}_{0}-2D)^{2}-\hbar^{2}\omega^{2}}\right)\label{eq:Omega_2,0}
    \end{align}
\end{widetext}

The RF drive dressing also effectively modifies the susceptibility of the spin to magnetic and electric fields, magnetic resonance condition, and opens a {\it transverse} decoherence channel arising from {\it longitudinal} noise fields. These effects can be seen by expanding Eqs.~\eqref{eq:Heff_2,0}: taking $B_{0}\rightarrow B_{0}+\lambda B_{z}$ and $D\rightarrow D+\lambda d_{\parallel}E_{z}$, where $B_{z}$ and $E_{z}$ could either be small target fields perturbing $B_{2,0}$ from perfect resonance or dynamic noise fields arising from classical fluctuators. One obtains to first order in $\lambda$:
\begin{align}
    \widehat{H}_{2,0}^{(1)}&\simeq\left\{d_{\parallel}E_{z}(-2+\epsilon_{E,(2,0)}^{(1)})+g\mu_{B}B_{z}(2+\epsilon_{B,(2,0)}^{(1)})\right\}\hat{S}_{z}^{\prime}\notag\\&+\left\{\eta_{E,(2,0)}^{(1)}d_{\parallel}E_{z}+\eta_{B,(2,0)}^{(1)}g\mu_{B}B_{z}\right\}\hat{S}_{x}^{\prime}
\end{align}
where $d_{\parallel}$ is the spin-electric field coupling, $\epsilon_{E,(2,0)}^{(1)}$ and $\eta_{E,(2,0)}^{(1)}$ are the first-order corrections to the effective longitudinal electric field coupling, and $\epsilon_{B,(2,0)}^{(1)}$ and $\eta_{B,(2,0)}^{(1)}$ are the first-order corrections to the effective longitudinal magnetic field coupling. Although the exact value of $d_{\parallel}$ has not been measured for silicon vacancies, to our knowledge, it is allowed by the $C_{3v}$ point symmetry \cite{PhysRevB.110.024419} and has been quantified for divacancies in 4H and 6H-SiC \cite{PhysRevLett.112.087601,PhysRevLett.112.187601} and nitrogen vacancy centers in diamond \cite{VANOORT1990529}. Explicitly, the $\epsilon_{E/B,(2,0)}^{(1)}$ and $\eta_{E/B,(2,0)}^{(1)}$ corrections to the longitudinal electric and magnetic couplings are (to $\mathcal{O}\left[B_{1}^{3}\right]$):
\begin{widetext}
    \begin{align}
        \epsilon_{E,(2,0)}^{(1)}&\simeq\frac{3\Omega_{\Large g}^{2}}{4}\Bigg[\frac{(\tilde{B}_{0}+2D)^{2}+\hbar^{2}\omega^{2}}{\left((\tilde{B}_{0}+2D)^{2}-\hbar^{2}\omega^{2}\right)^{2}}+\frac{(\tilde{B}_{0}-2D)^{2}+\hbar^{2}\omega^{2}}{\left((\tilde{B}_{0}-2D)^{2}-\hbar^{2}\omega^{2}\right)^{2}}\Bigg]+6\Omega_{\Large g_{3\perp}}^{2}\Bigg[\frac{(2\tilde{B}_{0}-2D)^{2}+\hbar^{2}\omega^{2}}{\left((2\tilde{B}_{0}-2D)^{2}-\hbar^{2}\omega^{2}\right)^{2}}\Bigg]\\
        \eta_{E,(2,0)}^{(1)}&\simeq-\frac{\sqrt{3}\Omega_{\Large g}^{2}}{2}\Bigg[\frac{(\tilde{B}_{0}-2D)^{2}+\hbar^{2}\omega^{2}}{\left((\tilde{B}_{0}-2D)^{2}-\hbar^{2}\omega^{2}\right)^{2}}\Bigg]\\
        \epsilon_{B,(2,0)}^{(1)}&\simeq\frac{\Omega_{\Large g}^{2}}{8}\Bigg[3\frac{(\tilde{B}_{0}+2D)^{2}+\hbar^{2}\omega^{2}}{\left((\tilde{B}_{0}+2D)^{2}-\hbar^{2}\omega^{2}\right)^{2}}-3\frac{(\tilde{B}_{0}-2D)^{2}+\hbar^{2}\omega^{2}}{\left((\tilde{B}_{0}-2D)^{2}-\hbar^{2}\omega^{2}\right)^{2}}-4\frac{\tilde{B}_{0}^{2}+\hbar^{2}\omega^{2}}{\left(\tilde{B}_{0}^{2}-\hbar^{2}\omega^{2}\right)^{2}}\Bigg]\notag\\&-6\Omega_{\Large g_{3\perp}}^{2}\Bigg[\frac{(2\tilde{B}_{0}-2D)^{2}+\hbar^{2}\omega^{2}}{\left((2\tilde{B}_{0}-2D)^{2}-\hbar^{2}\omega^{2}\right)^{2}}\Bigg]\label{eq:epsilonB_20}
    \end{align}
\end{widetext}
\begin{widetext}
    \begin{align}
        \eta_{B,(2,0)}^{(1)}&\simeq\frac{\sqrt{3}\Omega_{\Large g}^{2}}{4}\Bigg[\frac{(\tilde{B}_{0}-2D)^{2}+\hbar^{2}\omega^{2}}{\left((\tilde{B}_{0}-2D)^{2}-\hbar^{2}\omega^{2}\right)^{2}}-\frac{\tilde{B}_{0}^{2}+\hbar^{2}\omega^{2}}{\left(\tilde{B}_{0}^{2}-\hbar^{2}\omega^{2}\right)^{2}}\Bigg]
    \end{align}
\end{widetext}
\subsubsection{The $B_{1,0}$ ODMR Feature}
$B_{1,0}$ is a $\Delta m_{s}=1$ and $\Delta N=0$ ODMR feature and the vertical line at $\tilde{B}_{0}\simeq2D$ ($\approx2.5$ mT) in Figs.~\ref{fig:isopure_odmr_sim_data_compare} and \ref{fig:isopure_odmr_sim_data_derivative}. As indicated in the top panel of Fig.~\ref{fig:vertical two-photon transitions}(b), it is resonant with the {\it co-rotating} component of {\it both} effective Rabi drives, contrary to $B_{2,0}$. Thus, one expects high-fidelity control over $B_{1,0}$ with circular RF drive polarization, similar to the single-photon transitions as indicated in Fig.~\ref{fig:single-photon transitions}(b).

Using the FSW transformation described in Section~\ref{sec:FSW} with cutoff harmonic $M_{\text{max.}}=\pm1$ and near-detuned manifold $\left\{|\mathcal{N}\rangle\right\}=\left\{|-1/2,0\rangle,|-3/2,0\rangle\right\}$, the effective two-level Hamiltonian of $B_{1,0}$ was obtained:
\begin{align}
    \widehat{H}_{1,0}&\simeq \left\{-2D+\tilde{B}_{0}+\delta_{1,0}\right\}\hat{S}_{z}^{\prime}+V_{1,0}\hat{S}_{y}^{\prime}\label{eq:Heff_1,0}
\end{align}
where $\hat{S}_{y}^{\prime}$ and $\hat{S}_{z}^{\prime}$ are the effective spin operators of the $\left\{|m_{s},N\rangle^{\prime}\right\}=\left\{|-1/2,0\rangle^{\prime},|-3/2,0\rangle^{\prime}\right\}$ subspace, $\delta_{1,0}$ is the AC Stark shift, and $V_{1,0}$ is the effective RF drive coupling. The explicit forms of the AC Stark shift and effective Rabi frequency ($\Omega_{1,0}=2V_{1,0}$) are given by Eqs.~\eqref{eq:delta_1,0} and \eqref{eq:Omega_1,0} in Appendix~\ref{Appendix:B10}.

Similarly to $B_{2,0}$, expanding Eqs.~\eqref{eq:Heff_1,0}, \eqref{eq:delta_1,0}, and \eqref{eq:Omega_1,0} to first order in perturbative fields near perfect resonance reveals the modifications to the magnetic and electric field susceptibilities by the RF drive dressing:
\begin{align}
    \widehat{H}_{1,0}^{(1)}&\simeq\left\{d_{\parallel}E_{z}(-2+\epsilon_{E,(1,0)}^{(1)})+g\mu_{B}B_{z}(1+\epsilon_{B,(1,0)}^{(1)})\right\}\hat{S}_{z}^{\prime}\notag\\&+\left\{\eta_{E,(1,0)}^{(1)}d_{\parallel}E_{z}+\eta_{B,(1,0)}^{(1)}g\mu_{B}B_{z}\right\}\hat{S}_{y}^{\prime}
\end{align}
where the explicit forms of the first-order corrections to the longitudinal electric and magnetic couplings ($\epsilon_{E/B,(1,0)}^{(1)}$ and $\eta_{E/B,(1,0)}^{(1)}$) are (to $\mathcal{O}\left[B_{1}^{3}\right]$) given by Eqs.~\eqref{eq:epsilonE_1_0}-\eqref{eq:etaB_1_0} in Appendix~\ref{Appendix:B10}.

\subsection{Two-photon ODMR Features --- $\Delta N=2$}\label{sec:dN2}
\begin{figure*}[t]
    \centering
    \begin{minipage}[t]{0.448\linewidth}
        \vspace{0pt} 
        \centering
        \subfloat[]{\includegraphics[width=\linewidth]{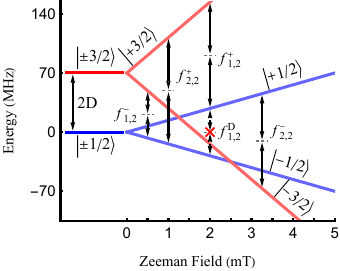}}
    \end{minipage}
        \begin{minipage}[t]{0.522\linewidth}
        \vspace{0pt} 
        \centering
        \subfloat[]{\includegraphics[width=\linewidth]{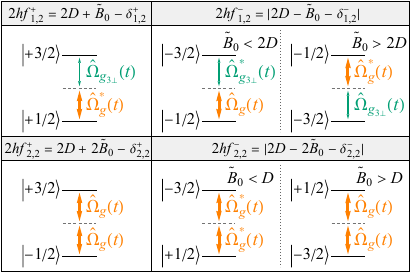}}
    \end{minipage}
    \caption{\justifying Two-photon, $\Delta N=2$ spin transitions of ${\rm V}_{\rm 2}$ silicon vacancies. (a) Diagram of ground spin state energies as a function of Zeeman magnetic field. The two-photon spin transitions are depicted with two arrows that connect the initial and final states with their intermediate virtual state (dashed line). Optically-detectable spin transitions are indicated with solid arrows, while the optically-dark transition $f_{1,2}^{\text{D}}$ is indicated by a dashed arrow with a red `$\times$'. The subscripts in the resonant frequency label the change in both spin quantum number and Fourier mode $(\Delta m_{s},\Delta N)$. (b) Table of spin transitions depicted as two-photon `ladder' transitions, with the resonance condition including the AC Stark shift ($\delta_{1,2}^{\pm}$ or $\delta_{2,2}^{\pm}$) in the heading. The resonant drive operators involved in each spin transition are indicated using the definitions in Eqs.~\eqref{eq:g_drive_op}-\eqref{eq:g3_drive_star_op}, denoting co-rotating ($\hat{\Omega}_{g}$, $\hat{\Omega}_{\Large g_{3\perp}}$) or counter-rotating ($\hat{\Omega}_{g}^{\star}$, $\hat{\Omega}_{\Large g_{3\perp}}^{\star}$) components with polarizations driving SQ ($\hat{\Omega}_{g}~-$ orange) or DQ ($\hat{\Omega}_{\Large g_{3\perp}}~-$ teal) subspaces.}
    \label{fig:ladder two-photon transitions}
\end{figure*}
Figure~\ref{fig:ladder two-photon transitions} shows the energy versus magnetic field diagrams of the two-photon $\Delta N=2$ spin transitions, which result in both SQ and DQ ODMR features. Contrary to the two-photon transitions discussed in Section~\ref{sec:dN0}, the initial and final spin states differ in energy and, thus, two RF photons must be absorbed and emitted for the Rabi oscillations to occur. The result is ODMR features with vertical intercepts in Figs.~\ref{fig:natural_ab_odmr_sim_data_compare}-\ref{fig:isopure_odmr_sim_data_derivative} at $f\simeq D/h\simeq35$ MHz.
\subsubsection{The $f_{2,2}^{\pm}$ ODMR features}
$f_{2,2}^{\pm}$ are $\Delta m=2$ and $\Delta N=2$ ODMR features manifesting as ODMR lines with vertical intercepts at $f\simeq35$ MHz running parallel to $f_{1,1}^{\pm}$ in Figs.~\ref{fig:natural_ab_odmr_sim_data_compare}-\ref{fig:isopure_odmr_sim_data_derivative}. $f_{2,2}^{-}$ also has a horizontal intercept near $\tilde{B}_{0}\simeq D$ ($\approx1.25$ mT) in Figs.~\ref{fig:natural_ab_odmr_sim_data_compare}-\ref{fig:isopure_odmr_sim_data_derivative}. As indicated in the bottom panel of Fig.~\ref{fig:ladder two-photon transitions}(b), the $f_{2,2}^{\pm}$ spin transitions are resonant with either $\hat{\Omega}_{g}$ or $\hat{\Omega}_{g}^{\star}$, depending on the region of Zeeman field and RF drive frequency phase space, and one expects high-fidelity control over $f_{2,2}^{\pm}$ with circularly polarized RF drive excitation, similar to $B_{1,0}$. In this section, we derive analytical expressions for $f_{2,2}^{-}$ ($\tilde{B}_{0}<D$) as the analogous expressions for $\tilde{B}_{0}>D$ can be found by taking $\omega\rightarrow-\omega$, and $f_{2,2}^{+}$ expressions can be found by taking $\tilde{B}_{0}\rightarrow-\tilde{B}_{0}$.

Using the FSW transformation described in Section~\ref{sec:FSW} with cutoff harmonic $M_{\text{Max.}}=\pm3$ and near-detuned manifold $\left\{|\mathcal{N}\rangle\right\}=\left\{|+1/2,0\rangle,|-3/2,2\rangle\right\}$, the effective two-level Hamiltonian of $f_{2,2}^{-}$ for $\tilde{B}_{0}<D$ was obtained:
\begin{align}
    \widehat{H}_{2,2}^{-}&\simeq \left\{2\tilde{B}_{0}-2D+2\hbar\omega+\delta_{2,2}^{-}\right\}\hat{S}_{z}^{\prime}+V_{2,2}^{-}\hat{S}_{x}^{\prime}\label{eq:Heff_2,2-}
\end{align}
where $\hat{S}_{x}^{\prime}$ and $\hat{S}_{z}^{\prime}$ are the effective spin operators of the $\left\{|m_{s},N\rangle^{\prime}\right\}=\left\{|1/2,0\rangle^{\prime},|-3/2,2\rangle^{\prime}\right\}$ subspace, $\delta_{2,2}^{-}$ is the AC Stark shift, and $V_{2,2}^{-}$ is the effective RF drive coupling. The explicit forms of the AC Stark shift and effective Rabi frequency ($\Omega_{2,2}^{-}=2V_{2,2}^{-}$) are:
\begin{widetext}
    \begin{align}
        \delta_{2,2}^{-}&\simeq\frac{\Omega_{\Large g}^{2}}{8}\Bigg[3\frac{(\tilde{B}_{0}-2D)}{(\tilde{B}_{0}-2D)^{2}-\hbar^{2}\omega^{2}}-3\frac{(\tilde{B}_{0}+2D)}{(\tilde{B}_{0}+2D)^{2}-\hbar^{2}\omega^{2}}+4\frac{\tilde{B}_{0}}{\tilde{B}_{0}^{2}-\hbar^{2}\omega^{2}}\Bigg]+3\Omega_{\Large g_{3\perp}}^{2}\Bigg[\frac{(2\tilde{B}_{0}-2D)}{(2\tilde{B}_{0}-2D)^{2}-\hbar^{2}\omega^{2}}\Bigg]\label{eq:delta_2,2-}\\
        \Omega_{2,2}^{-}&\simeq\frac{\sqrt{3}D\Omega_{\Large g}^{2}}{2(\tilde{B}_{0}+\hbar\omega)(\tilde{B}_{0}-2D+\hbar\omega)}\label{eq:Omega_2,2-}
    \end{align}
\end{widetext}

Expanding Eqs.~\eqref{eq:Heff_2,2-}-\eqref{eq:Omega_2,2-} to first order in perturbative fields near perfect resonance reveals the modifications to the magnetic and electric field susceptibilities by the RF drive dressing:
\begin{align}
    \widehat{H}_{2,2}^{-(1)}&\simeq\left\{d_{\parallel}E_{z}(-2+\epsilon_{E,(2,2)}^{-(1)})+g\mu_{B}B_{z}(2+\epsilon_{B,(2,2)}^{-(1)})\right\}\hat{S}_{z}^{\prime}\notag\\&+\left\{\eta_{E,(2,2)}^{-(1)}d_{\parallel}E_{z}+\eta_{B,(2,2)}^{-(1)}g\mu_{B}B_{z}\right\}\hat{S}_{x}^{\prime}
\end{align}
where the explicit forms of the first-order corrections to the longitudinal electric and magnetic couplings  ($\epsilon_{E/B,(2,2)}^{-(1)}$ and $\eta_{E/B,(2,2)}^{-(1)}$) are (to $\mathcal{O}\left[B_{1}^{3}\right]$):
\begin{widetext}
    \begin{align}
        \epsilon_{E,(2,2)}^{-(1)}&\simeq\frac{3\Omega_{\Large g}^{2}}{4}\Bigg[\frac{(\tilde{B}_{0}+2D)^{2}+\hbar^{2}\omega^{2}}{\left((\tilde{B}_{0}+2D)^{2}-\hbar^{2}\omega^{2}\right)^{2}}+\frac{(\tilde{B}_{0}-2D)^{2}+\hbar^{2}\omega^{2}}{\left((\tilde{B}_{0}-2D)^{2}-\hbar^{2}\omega^{2}\right)^{2}}\Bigg]+6\Omega_{\Large g_{3\perp}}^{2}\Bigg[\frac{(2\tilde{B}_{0}-2D)^{2}+\hbar^{2}\omega^{2}}{\left((2\tilde{B}_{0}-2D)^{2}-\hbar^{2}\omega^{2}\right)^{2}}\Bigg]\\
        \eta_{E,(2,2)}^{-(1)}&\simeq-\frac{\sqrt{3}\Omega_{\Large g}^{2}}{4(\tilde{B}_{0}-2D+\hbar\omega)^{2}}\\
        \epsilon_{B,(2,2)}^{-(1)}&\simeq\frac{\Omega_{\Large g}^{2}}{8}\Bigg[3\frac{(\tilde{B}_{0}+2D)^{2}+\hbar^{2}\omega^{2}}{\left((\tilde{B}_{0}+2D)^{2}-\hbar^{2}\omega^{2}\right)^{2}}-3\frac{(\tilde{B}_{0}-2D)^{2}+\hbar^{2}\omega^{2}}{\left((\tilde{B}_{0}-2D)^{2}-\hbar^{2}\omega^{2}\right)^{2}}-4\frac{\tilde{B}_{0}^{2}+\hbar^{2}\omega^{2}}{\left(\tilde{B}_{0}^{2}-\hbar^{2}\omega^{2}\right)^{2}}\Bigg]\notag\\&-6\Omega_{\Large g_{3\perp}}^{2}\Bigg[\frac{(2\tilde{B}_{0}-2D)^{2}+\hbar^{2}\omega^{2}}{\left((2\tilde{B}_{0}-2D)^{2}-\hbar^{2}\omega^{2}\right)^{2}}\Bigg]\\
        \eta_{B,(2,2)}^{-(1)}&\simeq-\frac{\sqrt{3}D\Omega_{\Large g}^{2}}{2}\Bigg[\frac{D-\hbar\omega}{(\tilde{B}_{0}+\hbar\omega)^{2}(\tilde{B}_{0}-2D+\hbar\omega)^{2}}\Bigg]
    \end{align}
\end{widetext}
\subsubsection{The $f_{1,2}^{\pm}$ ODMR features}
\begin{figure*}[t]
    \centering
    \begin{minipage}[t]{0.448\linewidth}
        \vspace{0pt} 
        \centering
        \subfloat[]{\includegraphics[width=\linewidth]{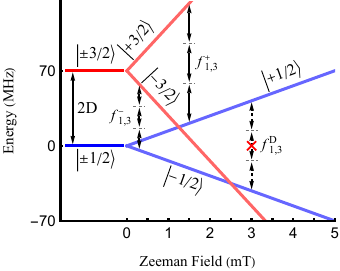}}
    \end{minipage}
        \begin{minipage}[t]{0.522\linewidth}
        \vspace{0pt} 
        \centering
        \subfloat[]{\includegraphics[width=\linewidth]{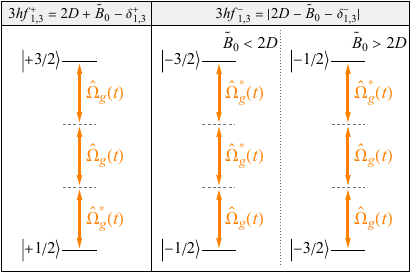}}
    \end{minipage}
    \caption{\justifying Three-photon, $\Delta N=3$ spin transitions of ${\rm V}_{\rm 2}$ silicon vacancies. (a) Diagram of ground spin state energies as a function of Zeeman magnetic field. The three-photon spin transitions are depicted with three arrows that connect the initial and final states with their two intermediate virtual states (dashed lines). Optically-detectable spin transitions are indicated with solid arrows, while the optically-dark transition $f_{1,3}^{\text{D}}$ is indicated by a dashed arrow with a red `$\times$'. The subscripts in the resonant frequency label the change in both spin quantum number and Fourier mode $(\Delta m_{s},\Delta N)$. (b) Table of spin transitions depicted as three-photon `ladder' transitions, with the resonance condition including the AC Stark shift $\delta_{1,3}^{\pm}$ in the heading. The resonant drive operators involved in each spin transition are indicated using the definitions in Eqs.~\eqref{eq:g_drive_op}-\eqref{eq:g3_drive_star_op}, denoting co-rotating ($\hat{\Omega}_{g}$, $\hat{\Omega}_{\Large g_{3\perp}}$) or counter-rotating ($\hat{\Omega}_{g}^{\star}$, $\hat{\Omega}_{\Large g_{3\perp}}^{\star}$) components with polarizations driving SQ ($\hat{\Omega}_{g}~-$ orange) or DQ ($\hat{\Omega}_{\Large g_{3\perp}}~-$ teal) subspaces.}
    \label{fig:ladder three-photon transitions}
\end{figure*}

$f_{1,2}^{\pm}$ are $\Delta m=1$ and $\Delta N=2$ ODMR features manifesting as ODMR lines with vertical intercepts at $f\simeq35$ MHz and with half the slope as $f_{1,1}^{\pm}$ in Figs.~\ref{fig:natural_ab_odmr_sim_data_compare}-\ref{fig:isopure_odmr_sim_data_derivative}. $f_{1,2}^{-}$ also has a horizontal intercept near $\tilde{B}_{0}\simeq2D$ ($\approx2.5$ mT) in Figs.~\ref{fig:natural_ab_odmr_sim_data_compare}-\ref{fig:isopure_odmr_sim_data_derivative}. As indicated in the top panel of Fig.~\ref{fig:ladder two-photon transitions}(b), the $f_{1,2}^{\pm}$ spectral features require a non-zero linear RF drive polarization projection from {\it both} effective Rabi drives such that $\hat{\Omega}_{g}$ and $\hat{\Omega}_{\Large g_{3\perp}}^{\star}$ or $\hat{\Omega}_{g}^{\star}$ and $\hat{\Omega}_{\Large g_{3\perp}}$ are resonant, depending on the spectral range. Thus, the $f_{1,2}^{\pm}$ ODMR features are expected to vanish under perfectly circularly-polarized RF drive excitation. In this section, we derive analytical expressions for $f_{1,2}^{-}$ $(\tilde{B}_{0}<2D)$ as the analogous expressions for $\tilde{B}_{0}>2D$ can be found by taking $\omega\rightarrow-\omega$, and $f_{1,2}^{+}$ expressions can be found by taking $\tilde{B}_{0}\rightarrow-\tilde{B}_{0}$.

Using the FSW transformation described in Section~\ref{sec:FSW} with cutoff harmonic $M_{\text{max.}}=\pm3$ and near-detuned manifold
$\left\{|\mathcal{N}\rangle\right\}=\left\{|-3/2,2\rangle,|-1/2,0\rangle\right\}$, the effective two-level Hamiltonian of $f_{1,2}^{-}$ for $\tilde{B}_{0}<2D$ was obtained:
\begin{align}
    \widehat{H}_{1,2}^{-}&\simeq \left\{\tilde{B}_{0}-2D+2\hbar\omega+\delta_{1,2}^{-}\right\}\hat{S}_{z}^{\prime}+V_{1,2}^{-}\hat{S}_{y}^{\prime}\label{eq:Heff_1,2-}
\end{align}
where $\hat{S}_{y}^{\prime}$ and $\hat{S}_{z}^{\prime}$ are the effective spin operators of the $\left\{|m_{s},N\rangle^{\prime}\right\}=\left\{|-3/2,2\rangle^{\prime},|-1/2,0\rangle^{\prime}\right\}$ subspace, $\delta_{1,2}^{-}$ is the AC Stark shift, and $V_{1,2}^{-}$ is the effective RF drive coupling. The explicit forms of the AC Stark shift and effective Rabi frequency ($\Omega_{1,2}^{-}=2V_{1,2}^{-}$) are given by Eqs.~\eqref{eq:delta_1,2-} and \eqref{eq:Omega_1,2-} in Appendix~\ref{Appendix:B12}.

Expanding Eqs.\eqref{eq:Heff_1,2-}-\eqref{eq:Omega_1,2-} to first order in perturbative fields near perfect resonance reveals the RF drive dressing-induced modified magnetic and electric field susceptibilities:
\begin{align}
    \widehat{H}_{1,2}^{-(1)}&\simeq\left\{d_{\parallel}E_{z}(-2+\epsilon_{E,(1,2)}^{-(1)})+g\mu_{B}B_{z}(1+\epsilon_{B,(1,2)}^{-(1)})\right\}\hat{S}_{z}^{\prime}\notag\\&+\left\{\eta_{E,(1,2)}^{-(1)}d_{\parallel}E_{z}+\eta_{B,(1,2)}^{-(1)}g\mu_{B}B_{z}\right\}\hat{S}_{y}^{\prime}
\end{align}
where the explicit forms of the first-order corrections to the longitudinal electric and magnetic couplings  ($\epsilon_{E/B,(1,2)}^{-(1)}$ and $\eta_{E/B,(1,2)}^{-(1)}$) are (to $\mathcal{O}\left[B_{1}^{3}\right]$) given by Eqs.~\eqref{eq:epsilonE_1,2}-\eqref{eq:etaB_1,2} in Appendix~\ref{Appendix:B12}.

\subsection{Three-photon ($f_{1,3}^{\pm}$) ODMR Features --- $\Delta N=3$}\label{sec:dN3}
Figure~\ref{fig:ladder three-photon transitions} shows the energy versus magnetic field diagrams of the three-photon $\Delta N=3$ spin transitions, which result in two SQ ODMR features, $f_{1,3}^{\pm}$. Similarly to the $\Delta N=2$ features described in Section~\ref{sec:dN2}, the initial and final spin states of $f_{1,3}^{\pm}$ differ in energy, requiring three RF drive photons to be simultaneously absorbed and then emitted for the Rabi oscillations to occur. The result is ODMR features with vertical intercepts in Figs.~\ref{fig:natural_ab_odmr_sim_data_compare}-\ref{fig:isopure_odmr_sim_data_derivative} at $f\simeq (2/3)\times D/h\simeq23$ MHz.

$f_{1,3}^{\pm}$ are $\Delta m=1$ and $\Delta N=3$ ODMR features manifesting as ODMR lines with one-third of the slope as $f_{1,1}^{\pm}$ in Figs.~\ref{fig:natural_ab_odmr_sim_data_compare}-\ref{fig:isopure_odmr_sim_data_derivative}. $f_{1,3}^{-}$ also has a horizontal intercept near $\tilde{B}_{0}\simeq2D$ ($\approx2.5$ mT) in Figs.~\ref{fig:natural_ab_odmr_sim_data_compare}-\ref{fig:isopure_odmr_sim_data_derivative}. As indicated in Fig.~\ref{fig:ladder three-photon transitions}(b), the $f_{1,3}^{\pm}$ spectral features require a non-zero linear RF drive polarization projection and would be expected to vanish under perfect circularly-polarized RF drive excitation. In this section, we derive analytical expressions for $f_{1,3}^{-}$ $(\tilde{B}_{0}<2D)$ as the analogous expressions for $f_{1,3}$ $(\tilde{B}_{0}>2D)$ can be found by taking $\omega\rightarrow-\omega$, and $f_{1,3}^{+}$ expressions can be found by taking $\tilde{B}_{0}\rightarrow-\tilde{B}_{0}$.

To obtain the effective two-level Hamiltonian of $f_{1,3}^{-}$, the FSW transformation described in Section~\ref{sec:FSW} was extended to include terms up to $\mathcal{O}\left[B_{1}^{4}\right]$. The first part was unchanged, and the Floquet Hamiltonian (Eq.~\eqref{eq:Floquet_NF}) was obtained using cutoff harmonic $M_{\text{max.}}=\pm4$ and near-detuned manifold $\left\{|\mathcal{N}\rangle\right\}=\left\{|-1/2,0\rangle,|-3/2,3\rangle\right\}$. However, as the first order Schrieffer-Wolff transformation as outlined in Sec.~\ref{sec:SW_transformation} necessarily produces a Hamiltonian quadratic in $B_{1}$, the second order Schrieffer-Wolff transformation, as explained in Section~\ref{sec:SW_transformation_2}, was used to obtain the two-level Hamiltonian. Applying the results of Eqs.\eqref{eq:Floquet_2nd_order}-\eqref{eq:Heff_sym_2nd_order} to $f_{1,3}^{-}$ with cutoff Harmonic $M_{\text{max.}}=\pm4$, the effective two-level Hamiltonian for $\tilde{B}_{0}<2D$ was obtained:
\begin{align}
    \widehat{H}_{1,3}^{-}&\simeq \left\{\tilde{B}_{0}-2D+3\hbar\omega+\delta_{1,3}^{-}\right\}\hat{S}_{z}^{\prime}+V_{1,3}^{-}\hat{S}_{x}^{\prime}\label{eq:Heff_1,3-}
\end{align}
where $\hat{S}_{x}^{\prime}$ and $\hat{S}_{z}^{\prime}$ are the effective spin operators of the $\left\{|m_{s},N\rangle^{\prime}\right\}=\left\{|-3/2,3\rangle^{\prime},|-1/2,0\rangle^{\prime}\right\}$ subspace, $\delta_{1,3}^{-}$ is the AC Stark shift, and $V_{1,3}^{-}$ is the effective RF drive coupling. The explicit forms of the AC Stark shift and effective Rabi frequency ($\Omega_{1,3}^{-}=2V_{1,3}^{-}$) are given by Eqs.~\eqref{eq:delta_1,3-} and \eqref{eq:Omega_1,3-} in Appendix~\ref{Appendix:B13}.

Expanding Eqs.\eqref{eq:Heff_1,3-} and \eqref{eq:delta_1,3-}-\eqref{eq:Omega_1,3-} to first order in perturbative fields near perfect resonance reveals the RF drive dressing-induced modified magnetic and electric field susceptibilities:
\begin{align}
    \widehat{H}_{1,3}^{-(1)}&\simeq\left\{d_{\parallel}E_{z}(-2+\epsilon_{E,(1,3)}^{-(1)})+g\mu_{B}B_{z}(1+\epsilon_{B,(1,3)}^{-(1)})\right\}\hat{S}_{z}^{\prime}\notag\\&+\left\{\eta_{E,(1,3)}^{-(1)}d_{\parallel}E_{z}+\eta_{B,(1,3)}^{-(1)}g\mu_{B}B_{z}\right\}\hat{S}_{x}^{\prime}
\end{align}
where the explicit forms of the first-order corrections to the longitudinal electric and magnetic couplings ($\epsilon_{E/B,(1,3)}^{-(1)}$ and $\eta_{E/B,(1,3)}^{-(1)}$) are (to $\mathcal{O}\left[B_{1}^{4}\right]$) are given by Eqs.~\eqref{eq:epsilonE_1,3}-\eqref{eq:etaB_1,3} in Appendix~\ref{Appendix:B13}.

\subsection{Anticrossings of ODMR lines}\label{sec:anti_crossing_ODMR}
The previous sections (Sections~\ref{sec:dN1}-\ref{sec:dN3}) focused on characterizing the ODMR spectral lines when they are individually well-resolved from all others. However, it is clear from Figs.~\ref{fig:isopure_odmr_sim_data_compare} and \ref{fig:isopure_odmr_sim_data_derivative} that some of these spectral lines anti-cross, violating this assumption. These anticrossings occur when the two spectral lines share a common quantum state, forming a three-level system. Therefore, in this section we derive new {\it three-level} effective Hamiltonians valid through each anticrossing.

The four anticrossings in Figs.~\ref{fig:isopure_odmr_sim_data_compare} and \ref{fig:isopure_odmr_sim_data_derivative} occur along the resonance line of the dark SQ transition $f_{1,1}^{D}=\tilde{B}_{0}/h$ and, thus, can also be understood as arising from the intersection between two optically-bright and one optically-dark spectral line. After performing the Floquet-Schrieffer-Wolff transformation, as will be discussed for each ant-crossing in the following sections, the effective Hamiltonian can be written in the following matrix form:
\begin{align}
    \widehat{H}_{eff}\doteq\begin{pmatrix}
        E_{1} && V_{12} && V_{13}\\
        V_{12}^{\star} && E_{2} && V_{23}\\
        V_{13}^{\star} && V_{23}^{\star} && E_{3}
    \end{pmatrix}\label{eq:Heff_3x3}
\end{align}
where the chosen basis of Eq.~\eqref{eq:Heff_3x3} is $\left\{|m_{s},N\rangle^{\prime}\right\}=\left\{|+1/2,l\rangle^{\prime},|-1/2,m\rangle^{\prime},|-3/2,n\rangle^{\prime}\right\}\equiv\left\{|1\rangle,|2\rangle,|3\rangle\right\}$ and $l,m,n$ are the Fourier modes. However, Eq.~\eqref{eq:Heff_3x3} still does not offer a comprehensive description of the two ODMR spectral lines near each anticrossing, as the states $|1\rangle,|2\rangle$, and $|3\rangle$ are not spectrally well-resolved. 

To obtain such a description, we move to a dressed basis, diagonalizing $\widehat{H}_{eff}$ with respect to the $\left\{|1\rangle,|2\rangle\right\}$ subspace, as the coherent transitions between $|1\rangle$ and $|2\rangle$ correspond to $f_{1,1}^{D}$ and are optically-dark while transitions between $|3\rangle$ and the manifold spanned by $\left\{|1\rangle,|2\rangle\right\}$ are optically-bright. We introduce the following unitary matrix parameterized by the mixing angle $\theta$:
\begin{align}
    \hat{U}\doteq\begin{pmatrix}
        \cos{\theta} && -\sin{\theta} && 0\\
        \sin{\theta} &&  \cos{\theta} && 0\\
        0            &&  0            && 1
    \end{pmatrix}\label{eq:U_theta}
\end{align}
where 
\begin{align}
    \begin{pmatrix}
        \cos{\theta}\\
        \sin{\theta}
    \end{pmatrix}=\left(2\Omega_{12}\right)^{-1/2}
    \begin{pmatrix}
        \sqrt{|\Omega_{12}|+\Delta_{12}}\\
        \sqrt{|\Omega_{12}|-\Delta_{12}}
    \end{pmatrix}\label{eq:U_theta_cos_sin}
\end{align}
with $\Delta_{12}=E_{1}-E_{2}$ and $\Omega_{12}=\sqrt{(\Delta_{12})^{2}+4|V_{12}|^{2}}$, which are the detuning and generalized Rabi frequency of the $|1\rangle-|2\rangle$ transition, respectively.

The Hamiltonian in the representation of $\left\{|+\rangle,|-\rangle,|3\rangle\right\}$ is:
\begin{align}
    \widehat{H}_{eff}^{\prime}\equiv\hat{U}^{\dagger}\widehat{H}_{eff}\hat{U}\doteq\begin{pmatrix}
        E_{+} && 0 && V_{+}\\
        0 && E_{-} && V_{-}\\
        V_{+}^{\star} && V_{-}^{\star} && E_{3}
    \end{pmatrix}\label{eq:Heff_3x3_pm}
\end{align}
with
\begin{align}
    E_{\pm}&=\frac{1}{2}\left(E_{1}+E_{2}\pm\Omega_{12}\right)
\end{align}
and
\begin{align}
    \begin{pmatrix}
        V_{+}\\
        V_{-}
    \end{pmatrix}&=\hat{U}^{\dagger}\begin{pmatrix}
        V_{13}\\
        V_{23}
    \end{pmatrix}
\end{align}
where the optically-bright spin transitions $|+\rangle\leftrightarrow|3\rangle$ and $|-\rangle\leftrightarrow|3\rangle$, are now spectrally resolved. Finally, these two transitions can be formally resolved with a first order Schrieffer-Wolff transformation since the leakage between the two manifolds is small. The resulting effective two-level Hamiltonians describing the modified ODMR spectral lines near each anticrossing are:
\begin{align}
    \hat{H}_{eff}^{(+)}&\doteq
    \begin{pmatrix}
        E_{+} && V_{+}\\
        V_{+}^{\star} && E_{3}+\frac{|V_{-}|^{2}}{E_{3}-E_{-}}
    \end{pmatrix}\label{eq:Heff_p}\\
    \hat{H}_{eff}^{(-)}&\doteq
    \begin{pmatrix}
        E_{-} && V_{-}\\
        V_{-}^{\star} && E_{3}+\frac{|V_{+}|^{2}}{E_{3}-E_{+}}
    \end{pmatrix}\label{eq:Heff_m}
\end{align}
Finally, the detuning and resonant Rabi frequency predicting the modified behavior of each ODMR spectral line near the anticrossings can be extracted from Eq.~\eqref{eq:Heff_p} and Eq.~\eqref{eq:Heff_m}:
\begin{align}
    \Delta_{eff}^{(\pm)}&=E_{\pm}-E_{3}-\frac{|V_{\mp}|^{2}}{E_{3}-E_{\mp}}\label{eq:DeltPM_2x2}\\
    \Omega_{eff}^{(\pm)}&=2V_{\pm}
\end{align}
\subsubsection{The $A_{1}$ anticrossing}\label{sec:A1}
The first anticrossing occurs at $hf\simeq\tilde{B}_{0}=D/2$ where $f_{2,2}^{-}$, $f_{1,3}^{-}$, and $f_{1,1}^{D}$ intersect. Using the FSW transformation in Section~\ref{sec:FSW} with cutoff harmonic $M_{\text{max.}}=\pm5$ and the Schrieffer-Wolff transformation taken to second order as described in Section~\ref{sec:SW_transformation_2} with near-detuned manifold $\left\{|\mathcal{N}\rangle\right\}=\left\{|1/2,1\rangle,|-1/2,0\rangle,|-3/2,3\rangle\right\}$, the effective three-level Hamiltonian is obtained with the same form as Eq.~\eqref{eq:Heff_3x3} with the following energies:
\begin{align}
    E_{1}&=-D+\frac{1}{2}\tilde{B}_{0}-\hbar\omega+\delta_{1}\\
    E_{2}&=-D-\frac{1}{2}\tilde{B}_{0}\\
    E_{3}&=+D-\frac{3}{2}\tilde{B}_{0}-3\hbar\omega+\delta_{3}
\end{align}
where $\delta_{1}$ and $\delta_{3}$ are AC Stark shifts. The couplings are:
\begin{align}
    V_{12}&=v_{12}^{(1)}+v_{12}^{(3)}\\
    V_{13}&=v_{13}^{(2)}\\
    V_{23}&=v_{23}^{(3)}
\end{align}
where the superscript label `$^{(n)}$' denotes the order of the term in powers of $(B_{1})^{n}$. The explicit forms of the AC Stark shifts and couplings can be found in Appendix~\ref{Appendix:A1}.
\subsubsection{The $A_{2}$ anticrossing}
The second anticrossing occurs at $hf\simeq\tilde{B}_{0}=2D/3$ where $f_{2,1}^{-}$, $f_{1,2}^{-}$, and $f_{1,1}^{D}$ intersect. Using the FSW transformation in Section~\ref{sec:FSW} with cutoff harmonic $M_{\text{max.}}=\pm5$ and the Schrieffer-Wolff transformation taken only to first order as in Section~\ref{sec:SW_transformation} with near-detuned manifold $\left\{|\mathcal{N}\rangle\right\}=\left\{|1/2,1\rangle,|-1/2,0\rangle,|-3/2,2\rangle\right\}$, the effective three-level Hamiltonian is obtained with the same form as as Eq.~\eqref{eq:Heff_3x3} with the following energies:
\begin{align}
    E_{1}&=-D+\frac{1}{2}\tilde{B}_{0}-\hbar\omega+\delta_{1}\\
    E_{2}&=-D-\frac{1}{2}\tilde{B}_{0}\\
    E_{3}&=+D-\frac{3}{2}\tilde{B}_{0}-2\hbar\omega+\delta_{3}
\end{align}
where $\delta_{1}$ and $\delta_{3}$ are AC Stark shifts, and their explicit forms can be found in Appendix~\ref{Appendix:A2}. The couplings are:
\begin{align}
    V_{12}&=\frac{1}{2}\Omega_{\Large g}\\
    V_{13}&=i\frac{\sqrt{3}}{2}\Omega_{\Large g_{3\perp}}\\
    V_{23}&=0
\end{align}
\subsubsection{The $A_{3}$ anticrossing}
The third anticrossing occurs at $hf\simeq\tilde{B}_{0}=D$ where $f_{1,1}^{-}$, $B_{2,0}$, and $f_{1,1}^{D}$ intersect. Using the FSW transformation in Section~\ref{sec:FSW} with cutoff harmonic $M_{\text{max.}}=\pm5$ and the Schrieffer-Wolff transformation taken only to first order as in Section~\ref{sec:SW_transformation} with near-detuned manifold $\left\{|\mathcal{N}\rangle\right\}=\left\{|1/2,1\rangle,|-1/2,0\rangle,|-3/2,1\rangle\right\}$, the effective three-level Hamiltonian is obtained with the same form as as Eq.~\eqref{eq:Heff_3x3} with the following energies:
\begin{align}
    E_{1}&=-D+\frac{1}{2}\tilde{B}_{0}-\hbar\omega+\delta_{1}\\
    E_{2}&=-D-\frac{1}{2}\tilde{B}_{0}\\
    E_{3}&=+D-\frac{3}{2}\tilde{B}_{0}-\hbar\omega+\delta_{3}
\end{align}
where $\delta_{1}$ and $\delta_{3}$ are AC Stark shifts, and their explicit forms can be found in Appendix~\ref{Appendix:A3}. The couplings are:
\begin{align}
    V_{12}&=\frac{1}{2}\Omega_{\Large g}\\
    V_{13}&=-\frac{\sqrt{3}(D+\hbar\omega)}{8(\tilde{B}_{0}-2D-\hbar\omega)(\tilde{B}_{0}+\hbar\omega)}\Omega_{\Large g}^{2}\\
    V_{23}&=\frac{\sqrt{3}}{4}\Omega_{\Large g}
\end{align}
\subsubsection{The $A_{4}$ anticrossing}
The fourth anticrossing occurs at $hf\simeq\tilde{B}_{0}=2D$ where $f_{2,1}^{-}$, $B_{1,0}$, and $f_{1,1}^{D}$ intersect. Using the FSW transformation in Section~\ref{sec:FSW} with cutoff harmonic $M_{\text{max.}}=\pm5$ and the Schrieffer-Wolff transformation taken only to first order as in Section~\ref{sec:SW_transformation} with near-detuned manifold $\left\{|\mathcal{N}\rangle\right\}=\left\{|1/2,1\rangle,|-1/2,0\rangle,|-3/2,0\rangle\right\}$, the effective three-level Hamiltonian is obtained with the same form as as Eq.~\eqref{eq:Heff_3x3} with the following energies:
\begin{align}
    E_{1}&=-D+\frac{1}{2}\tilde{B}_{0}-\hbar\omega+\delta_{1}\\
    E_{2}&=-D-\frac{1}{2}\tilde{B}_{0}\\
    E_{3}&=+D-\frac{3}{2}\tilde{B}_{0}+\delta_{3}
\end{align}
where $\delta_{1}$ and $\delta_{3}$ are AC Stark shifts, and their explicit forms can be found in Appendix~\ref{Appendix:A4}. The couplings are:
\begin{align}
    V_{12}&=\frac{1}{2}\Omega_{\Large g}\\
    V_{13}&=i\frac{\sqrt{3}}{2}\Omega_{\Large g_{3\perp}}\\
    V_{23}&=-i\frac{\sqrt{3}(3\tilde{B}_{0}-2D+2\hbar\omega)}{8(2\tilde{B}_{0}-2D+\hbar\omega)(\tilde{B}_{0}+\hbar\omega)}\Omega_{\Large g}\Omega_{\Large g_{3\perp}}
\end{align}

\section{Double-Quantum Magnetometry in Isotopically-Purified 4H-SiC}\label{sec:DQ_sensitivity}
In this section, we explore the interplay between DQ magnetic field sensitivity, inhomogeneous noise, and RF drive strength of silicon vacancy ODMR spectral lines at room temperature. The shot-noise-limited magnetic field sensitivity extracted from a cw-ODMR lineshape at a given RF drive frequency can be written as:
\begin{align}
    \eta=\frac{1}{\sqrt{N\times PL({B_{0}})}}\left[\bigg|\frac{d}{d B_{0}}\left\{\frac{\Delta PL}{PL}\right\}\bigg|\right]^{-1}_{B_{0}\Rightarrow B_{0,\text{opt.}}}\label{eq:exact_sensitivity}
\end{align}
where $N$ is the number defects, $PL({B_{0}})$ is the PL count rate per defect Eq.\eqref{eq:PL_ob} at the operating point $B_{0}$, and $\Delta PL/PL(B_{0})$ is the PL contrast. As shown in Appendix~\ref{Appendix:Lorentzian_sensitivity}, Eq.~\eqref{eq:exact_sensitivity} takes the following form if a Lorentzian lineshape is assumed \cite{RevModPhys.92.015004,PhysRevB.84.195204}:
\begin{align}
    \eta=\frac{4}{3\sqrt{3}}\frac{\Gamma}{\Delta m_{s}g\mu_{B}}\frac{1}{\mathcal{C}\sqrt{R}}\label{eq:lorentzian_sensitivity}
\end{align}
where $\Gamma$ is the full width at half maximum (FWHM), $\mathcal{C}$ is the maximum PL contrast (hereafter referred to simply as the Contrast), and $R$ is the total count rate of the ensemble. Following from Eq.~\eqref{eq:lorentzian_sensitivity}, one expects that one or more of the DQ ODMR transition lines analyzed in Section~\ref{sec:Analysis_of_ODMR_Transition_Lines} might offer two-fold-enhanced magnetic field sensitivity, due to $\Delta m_{s}=2$, as compared to the $f_{1,1}^{\pm}$ spectral features which are typically used for sensing with $\Delta m_{s}=1$ \cite{KrausH.2014Mfat,PhysRevApplied.15.064022}. However, as this same DQ sensitivity enhancement also results in a two-fold-enhanced susceptibility to magnetic noise, we focus on ODMR spectral lines in isotopically-purified 4H-SiC to minimize the magnetic noise. 

For color centers with low ODMR Contrast, such as silicon vacancies in SiC \cite{KrausH.2014Rqme,PhysRevB.92.161202}, the difference between $PL_{off}$ and the total count rate at the Zeeman field operating point of the sensor is negligible (see Appendix~\ref{Appendix:Lorentzian_sensitivity}). In this regime, the sensitivity of ODMR spectral lines to magnetic fields can be compared simply by their {\it responsivities} $\mathcal{R}$:
\begin{align}
    \mathcal{R}&\equiv\bigg|\frac{d}{d B_{0}}\left\{\frac{\Delta PL}{PL}({B_{0}})\right\}\bigg|_{B_{0}\Rightarrow B_{0,\text{opt.}}}\\
    \eta&\propto\frac{1}{\mathcal{R}}
\end{align}
which holds regardless of the assumed line shape of the ODMR spectral feature. 

According to the analysis by Dr\'eau {\it et al.} \cite{PhysRevB.84.195204}, the Rabi frequency which optimizes the sensitivity of a given spectral feature can be shown to depend directly on both the optical pumping and effective dephasing rates. Thus, to fairly compare the sensing prospects of ODMR spectral features with differing orders ($\Omega_{R}\propto \left(B_{1}\right)^{n}$), g-factors ($g$ and $g_{3\perp}$), and proximity to transition anticrossings $A_{1-4}$, we simultaneously optimize their individual responstivities with respect to the Zeeman field $B_{0}$ and the RF drive strength $B_{1}$. We denote these $B_{1}-$optimized responsivities $\mathcal{R}^{*}$, defined as:
\begin{align}
    \mathcal{R}^{*}&\equiv\bigg|\frac{d}{d B_{0}}\left\{\frac{\Delta PL}{PL}({B_{0}})\right\}\bigg|_{\small
    \left\{\begin{matrix}
        B_{0}\Rightarrow B_{0,\text{opt.}}\\
        B_{1}\Rightarrow B_{1,\text{opt.}}
    \end{matrix}\right\}
    }\\
    \eta^{\star}&\propto\frac{1}{\mathcal{R}^{\star}}
\end{align}

Finally, we define the responsivity enhancement factors between the $i^{th}$ DQ ODMR feature and the $f_{1,1}^{-}$ SQ ODMR feature $\mathcal{F}_{(2,i)}^{\star}$:
\begin{align}
    \mathcal{F}_{(2,i)}^{\star}&=\frac{\mathcal{R}_{2,i}^{\star}-\mathcal{R}_{1,1}^{\star}}{\mathcal{R}_{1,1}^{\star}}\label{eq:Fstar_enhancements}
\end{align}
where $i$ labels $=\Delta N$ of the DQ transition. Through the DQ-SQ responsivity enhancement factors, the corresponding sensitivities also be directly be compared, assuming similar count rates, as follows:
\begin{align}
    \frac{\eta_{1,1}^{\star}}{\eta_{2,i}^{\star}}&\simeq\mathcal{F}_{(2,i)}^{\star}+1
\end{align}

In the following sections, we investigate the prospects of DQ-enhanced magnetic field sensing, comparing SQ and DQ ODMR spectral features at $f=15$ MHz and $f=17.2$ MHz RF drive frequency. We first conduct ODMR measurements in the isotopically-purified 4H-SiC sample to assess the experimentally-accessible level of DQ sensing enhancement. Then, we simulate ODMR in the presence of inhomogeneous Gaussian noise to provide insights into the noise environment in our sample, and to reveal bottlenecks to DQ-enhanced sensing for future experiments. 
\begin{figure*}
    \centering
    \subfloat[]{\includegraphics[width=\linewidth]{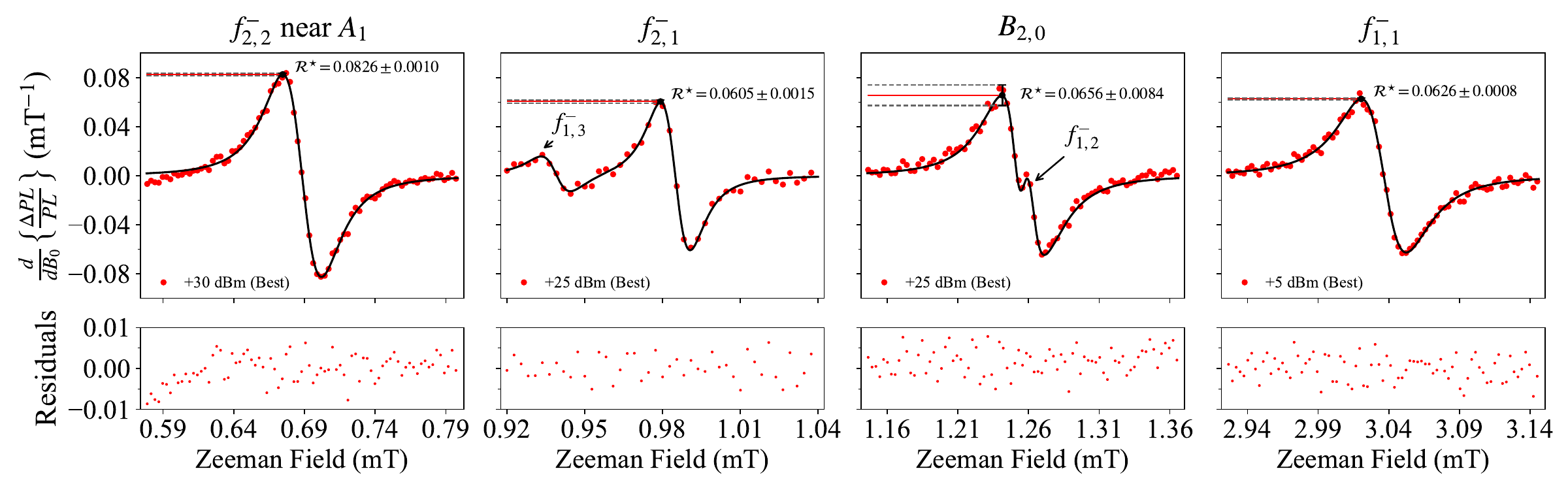}}\\
    \subfloat[]{\includegraphics[width=\linewidth]{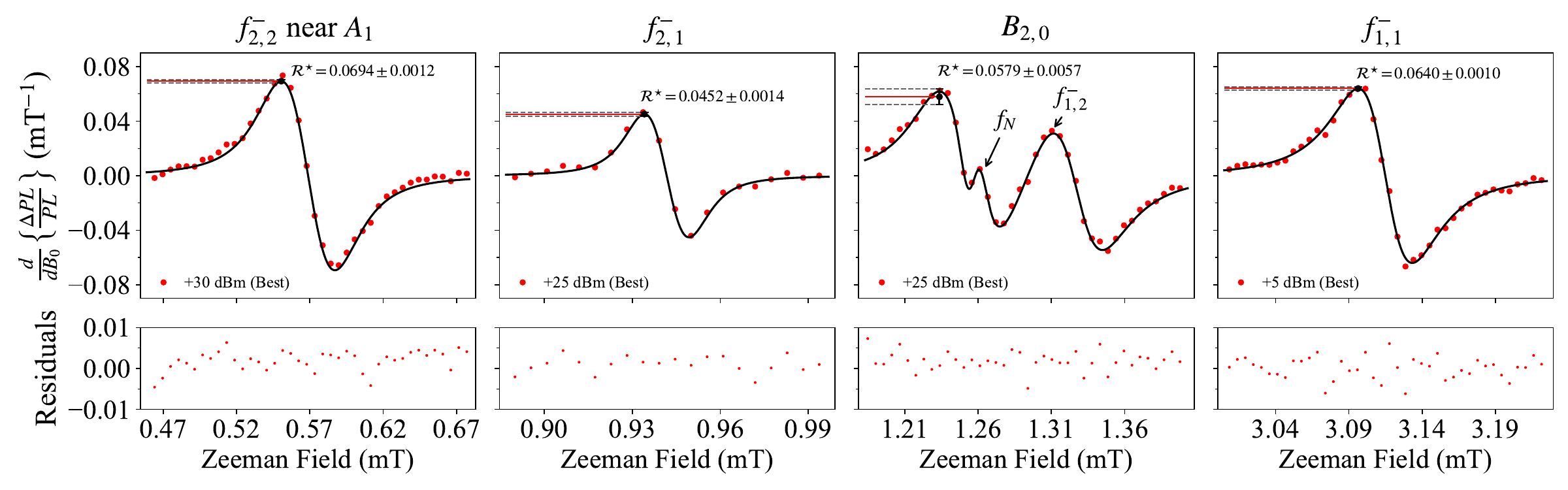}}
    \caption{RF-power-optimized Zeeman field derivatives of ODMR spectral lines at constant RF drive frequency (a) $f=15$ MHz, and (b) $f=17.2$ MHz. The numerical derivative of the measured spectra, in fractional Contrast per mT, are shown as red scatters with fits in solid black in the top panels. The RF power of each spectrum is denoted in each plot. The responsivities extracted from the fitted curves are depicted with a black marker and red horizontal line, and are labeled on the plot by $\mathcal{R}^{\star}$. The black error bars are accompanied by dashed gray horizontal lines. Intruding spectral lines $f_{1,3}^{-}$, $f_{1,2}^{-}$, and $f_{N}$ are labeled when present. Voigt fit residuals are plotted in the bottom panels as red scatters.}
    \label{fig:measured_responsivities_best}
\end{figure*}

\subsection{Measured Responsivities}\label{sec:measured_responsivities}
In this section, we measure ODMR spectral lines in the isotopically purified sample at 15 MHz and 17.2 MHz, using the same methods as Section~\ref{sec:ODMR_measurements_methods}, and optimize the Zeeman field response of each with respect to the RF drive power. As explained in Section~\ref{sec:ODMR_measurements_methods}, we use a 15 MHz long pass filter to attenuate the harmonics of the drive frequency, which were attributed to the spurious ODMR spectral lines and enhanced PL contrast of $f_{1,2}^{-}$ and $f_{1,3}^{-}$ in Fig.~\ref{fig:isopure_odmr_sim_data_compare}(b). We focus on the DQ features $f_{2,2}^{-}$, $f_{2,1}^{-}$, and $B_{2,0}$ and compare them with $f_{1,1}^{-}$, which is used as a reference to quantify DQ sensitivity enhancement. Comparing the results at these two frequencies also allows for the comparison of $f_{2,2}^{-}$ at different spectral proximities to the first anticrossing $A_{1}$. The resulting Zeeman field derivatives of the RF-power-optimized fractional PL contrasts are shown in Fig.~\ref{fig:measured_responsivities_best} as red scatters in the top panels of (a) and (b). The best responsivities $\mathcal{R}^{\star}$ with error bars were numerically extracted from a Voigt fit to the data, shown in solid black, as explained in Appendix~\ref{Appendix:measured_responsivities_fit}. The optimized responsivities $\mathcal{R}^{\star}$ and DQ-SQ enhancement factors $\mathcal{F}^{\star}_{(2,i)}$ of these ODMR spectral lines are summarized in Table~\ref{tab:measured_Rs_and_Fs}. Additional spectra measured at 5 dBm smaller and larger (if possible) RF powers are included in Figure~\ref{fig:measured_resp_15_17_w_neighbors} of Appendix~\ref{Appendix:measured_responsivities_fit} with fit parameters in Tables~\ref{tab:fits15} and \ref{tab:fits17}.
\begin{table}[htbp]
    \centering
    \renewcommand{\arraystretch}{1.6}   
    \setlength{\tabcolsep}{3.16pt}        
    \begin{tabular}{|| c | c | S[table-format=-2.0] | P | P ||}   
        \hline
        $f$ (MHz) & Line & {Power (dBm)} &  \multicolumn{2}{c|}{$\mathcal{R}^{\star}$ (\%/mT)} & \multicolumn{2}{c||}{$\mathcal{F}^{\star}$ (\%)} \\
        \hline
        \multirow{4}{*}{15}  & $f_{2,2}^{-}$ & 30  &  \underline{8.26} & 0.10 & \underline{31.9} & 2.3 \\
        \cline{2-7}
                                 & $f_{2,1}^{-}$ & 25 &  6.05 & 0.15 & -3.4 & 2.7 \\
        \cline{2-7}
                                 & $B_{2,0}$ & 25  & 6.56 & 0.84 & 4.8 & 13.5 \\
        \cline{2-7}
                                 & $f_{1,1}^{-}$ & 5  & 6.26 & 0.08 & \multicolumn{2}{c||}{---} \\
        \cline{1-7}
        \multirow{4}{*}{17.2}& $f_{2,2}^{-}$ & 30 & \underline{6.94} & 0.12 & \underline{8.4} & 2.5 \\
        \cline{2-7}
                                 & $f_{2,1}^{-}$ & 25  & 4.52 & 0.14 & -29.4 & 2.5 \\
        \cline{2-7}
                                 & $B_{2,0}$ & 25 & 5.79 & 0.57 & -9.5 & 9.0 \\
        \cline{2-7}
                                 & $f_{1,1}^{-}$ & 5  & 6.40 & 0.10 & \multicolumn{2}{c||}{---} \\
        \hline
    \end{tabular}
    \caption{RF-power-optimized responsivities $\mathcal{R}^{\star}$ and DQ responsivity enhancement factors $\mathcal{F}^{\star}$ extracted from the ODMR spectral lines at $f=15$ MHz and $f=17.2$ MHz RF drive frequencies in the isotopically-purified sample, with errors calculated using linear error propagation. Underlined values indicate lower bounds if the upper bound could not be constrained.}
    \label{tab:measured_Rs_and_Fs}
\end{table}

Remarkably, $f_{2,2}^{-}$  exhibits {\it at least} $\simeq32$ \% and $\simeq8$ \% enhanced responsivity relative to $f_{1,1}^{-}$ at 15 MHz and 17.2 MHz, respectively. To our knowledge, this is the first room-temperature demonstration of DQ-enhanced sensitivity in a continuous-wave ODMR setting. In contrast, while $f_{2,1}^{-}$ exhibits comparable responsivity to $f_{1,1}^{-}$ at 15 MHz, it exhibits $\simeq29$ \% diminished responsivity at 17.2 MHz. $B_{2,0}$ shows comparable responsivity to $f_{1,1}^{-}$ at both frequencies, but its errors prevent a statistically-meaningful calculation of $\mathcal{F}^{\star}$. These errors are likely due to the intruding spectral lines influencing the fit fidelity: $f_{1,2}^{-}$ of the $D\simeq33$ MHz ensemble at 15 MHz, $f_{1,2}^{-}$ of the main $D\simeq35$ MHz ensemble at 17.2 MHz, and $f_{N}$ at 17.2 MHz. $f_{N}$ is a weak multiphoton transition which becomes visible at high RF power, possibly $\Delta N=6$ and $\Delta m_{s}=1$, although we cannot confidently ascribe it to a particular set of states. 

\subsection{Simulated Responsivities}\label{sec:sim_Responsivities}
In this section, we numerically calculate the optimized responsivities $\mathcal{R}^{\star}$ and responsivity enhancement factors $\mathcal{F}^{\star}$ of the simulated ODMR spectral features in isotopically-purified 4H-SiC. To compare with the measurements in Fig.~\ref{fig:measured_responsivities_best}, we focus on $f_{2,2}^{-}$, $f_{2,1}^{-}$, $B_{2,0}$, and $f_{1,1}^{-}$ at 15 and 17.2 MHz. We plot the responsivities and enhancement factors as a function of the standard deviation of the inhomogeneous noise, which we take to be Gaussian, and consider both magnetic noise-dominated and electric noise-dominated regimes.
\subsubsection{Magnetic-Noise-Dominated Regime}
\begin{figure}[t!]
    \centering
    \subfloat[]
    {\includegraphics[width=0.49\linewidth]{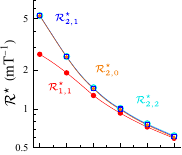}}
    \subfloat[]{\includegraphics[width=0.49\linewidth]{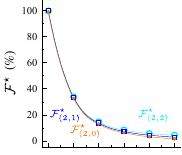}}\\
    \subfloat[]{\includegraphics[width=0.49\linewidth]{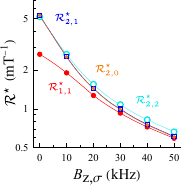}}
    \subfloat[]{\includegraphics[width=0.49\linewidth]{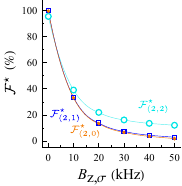}}
    \caption{(a) and (c): Simulated $B_{1}-$optimized responsivities $\mathcal{R}^{\star}$ as functions of the standard deviation of the inhomogeneous magnetic noise Eq.~\eqref{eq:PL_mag_noise Contrast Avg}. (b) and (d): Corresponding DQ-SQ sensitivity enhancement factors $\mathcal{F}^{\star}$ as functions of the standard deviation of the inhomogeneous magnetic noise $B_{z,\sigma}$. (a) and (b) are at 15 MHz, and (c) and (d) are at 17.2 MHz frequency. $f_{1,1}$ calculations are depicted with red circles, $f_{2,1}^{-}$ with blue squares, $B_{2,0}$ with orange diamonds, and $f_{2,2}^{-}$ with cyan circles. The solid lines are guides for the eye.}
    \label{fig:Rs_Fs_Bnoise}
\end{figure}

In this section, we consider inhomogeneous magnetic noise by taking $B_{0}\rightarrow B_{0}+B_{z}$ in the Hamiltonian Eq.\eqref{eq:Hg_t} and letting $B_{z}$ take on a Gaussian distribution of standard deviation $B_{z,\sigma}$ \cite{PhysRevB.103.195201}. This treatment covers slow magnetic noise, which could arise from the spatial variation of hyperfine couplings to dilute $^{29}$Si and $^{13}$C nuclear spins, and classical magnetic fluctuators with long correlation times. This results in a convolution of the Lorentzian PL contrast Eq.\eqref{eq:PL_Con} with the Gaussian noise distribution:
\begin{align}
    \frac{\Delta PL}{PL}\left(B_{0}\right)&\equiv\int_{-\infty}^{+\infty}P(B_{z})\frac{\Delta PL}{PL}\left(B_{0},B_{z}\right)\,dB_{z}\label{eq:PL_mag_noise Contrast Avg}\\
    P(B_{z})&\equiv\sqrt{\frac{1}{2\pi B_{z,\sigma}^{2}}}e^{-\frac{1}{2}\left(\frac{B_{z}}{B_{z,\sigma}}\right)^{2}}
\end{align}
where $P(B_{z})$ is a normalized Gaussian of standard deviation $B_{z,\sigma}$ and zero mean. 

Figure~\ref{fig:Rs_Fs_Bnoise} shows the $B_{1}-$optimized, simulated responsivities and DQ-SQ sensitivity enhancement factors of $f_{2,2}^{-}$ ($\mathcal{R}^{\star}_{2,2}$ and $\mathcal{F}_{(2,2)}^{\star}$), $f_{2,1}^{-}$ ($\mathcal{R}^{\star}_{2,1}$ and $\mathcal{F}_{(2,1)}^{\star}$), $B_{2,0}$ ($\mathcal{R}^{\star}_{2,0}$ and $\mathcal{F}_{(2,0)}^{\star}$), and $f_{1,1}^{-}$ ($\mathcal{R}^{\star}_{1,1}$) at 15 MHz and 17.2 MHz  frequencies as a function of $B_{z,\sigma}$. In Fig.~\ref{fig:Rs_Fs_Bnoise}, $B_{z,\sigma}$ is represented in frequency units, which allows for magnetic and electric noise to be compared on an equal footing, using the gyromagnetic ratio:
\begin{align}
    B_{z,\sigma}\Big[\text{Hz}\Big]=\gamma B_{z,\sigma}\Big[\text{T}\Big]
\end{align}
where $\gamma=g\mu_{B}/h\approx28$ MHz/mT is the gyromagnetic ratio, $g$ is the silicon vacancy g-factor, $\mu_{B}$ is the Bohr magneton, and $h$ is the Planck constant.

From Fig.~\ref{fig:Rs_Fs_Bnoise}, one sees that in the absence of magnetic noise ($B_{z,\sigma}=0$) all three DQ ODMR spectral features are $\simeq2\times$ more sensitive to magnetic fields, as predicted by the Lorentzian line shape sensitivity formula \cite{RevModPhys.92.015004,PhysRevB.84.195204} in Eq.~\eqref{eq:lorentzian_sensitivity}. As magnetic noise increases, however, the corresponding DQ-SQ enhancement factors $\mathcal{F}_{(2,i)}^{\star}$ do not decay identically as depicted in Fig.~\ref{fig:Rs_Fs_Bnoise}(b) and (d). Notably, $\mathcal{F}_{(2,2)}^{\star}$ decays more slowly than $\mathcal{F}_{(2,1)}^{\star}$ and $\mathcal{F}_{(2,0)}^{\star}$, especially at 17.2 MHz in Fig.~\ref{fig:Rs_Fs_Bnoise}(d), despite the same electronic spin states $|+1/2\rangle$ and $|-3/2\rangle$ being involved in the DQ $f_{2,2}^{-}$, $f_{2,1}^{-}$, and $B_{2,0}$ spectral features. We attribute the apparent magnetic noise resilience of $\mathcal{F}_{(2,2)}^{\star}$ at 17.2 MHz to its spectral proximity to the first anticrossing $A_{1}$ at $(f,B_{0})\simeq(17.5\text{ MHz},0.63\text{ mT})$ and the significant hybridization of the $|\pm1/2\rangle$ spin states in the resulting dressed state $|+\rangle=\cos{\theta}|1/2,1\rangle^{\prime}+\sin{\theta}|-1/2,0\rangle^{\prime}$. Numerous studies \cite{PhysRevA.91.012322,PhysRevLett.122.090502,Morishita2019,PhysRevApplied.23.064004,3mlm-jjqq} have consistently reported on the noise protection offered by dressed states. The mixing angle $\theta$ can be found by applying Eqs.~\eqref{eq:U_theta}-\eqref{eq:Heff_3x3_pm} to the results of Section~\ref{sec:A1}. 

\subsubsection{Electric-Noise-Dominated Regime}
In this section, we consider inhomogeneous electric noise by taking $D\rightarrow D+d_{\parallel}E_{z}$ in the Hamiltonian Eq.\eqref{eq:Hg_t} and letting $E_{z}$ take on a Gaussian distribution of width $E_{z,\sigma}$. This treatment covers slow electric noise, which could arise from spatial variations of local electric fields throughout the sample such as from charge traps, and classical electric fluctuators with long correlation times. The trends of this section also hold for other longitudinal quadrupolar fields which enter the Hamiltonian in the same manner (through $\hat{S}_{z}^{2}$), such as spatially inhomogeneous or slowly varying longitudinal strain \cite{PhysRevB.95.081405}. The result is a convolution of the Lorentzian PL contrast Eq.\eqref{eq:PL_Con} with the Gaussian noise distribution:
\begin{align}
    \frac{\Delta PL}{PL}\left(B_{0}\right)&\equiv\int_{-\infty}^{+\infty}P(E_{z})\frac{\Delta PL}{PL}\left(B_{0},E_{z}\right)\,dE_{z}\label{eq:PL_elec_noise Contrast Avg}\\
    P(E_{z})&\equiv\sqrt{\frac{1}{2\pi E_{z,\sigma}^{2}}}e^{-\frac{1}{2}\left(\frac{E_{z}}{E_{z,\sigma}}\right)^{2}}
\end{align}
where $P(E_{z})$ is a normalized Gaussian of standard deviation $E_{z,\sigma}$ and zero mean.
\begin{figure}[t!]
    \centering
    \subfloat[]
    {\includegraphics[width=0.49\linewidth]{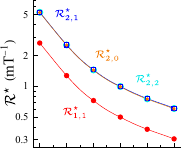}}
    \subfloat[]{\includegraphics[width=0.49\linewidth]{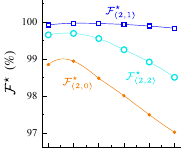}}\\
    \subfloat[]{\includegraphics[width=0.49\linewidth]{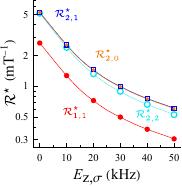}}
    \subfloat[]{\includegraphics[width=0.49\linewidth]{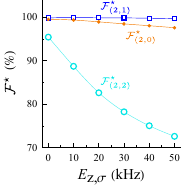}}
    \caption{(a) and (c): Simulated $B_{1}-$optimized responsivities $\mathcal{R}^{\star}$ as functions of the standard deviation of the inhomogeneous electric noise Eq.~\eqref{eq:PL_elec_noise Contrast Avg}. (b) and (d): Corresponding DQ-SQ sensitivity enhancement factors $\mathcal{F}^{\star}$, (note the different vertical axis values), as functions of the standard deviation of the inhomogeneous electric noise $E_{z,\sigma}$. (a) and (b) are at 15 MHz, and (c) and (d) are at 17.2 MHz frequency. $f_{1,1}$ calculations are depicted with red circles, $f_{2,1}^{-}$ with blue squares, $B_{2,0}$ with orange diamonds, and $f_{2,2}^{-}$ with cyan circles. The solid lines are guides for the eye.}
    \label{fig:responsivities_Enoise}
\end{figure}

Figure~\ref{fig:responsivities_Enoise} shows the $B_{1}-$optimized, simulated responsivities and DQ-SQ sensitivity enhancement factors of $f_{2,2}^{-}$, $f_{2,1}^{-}$, $B_{2,0}$, and $f_{1,1}^{-}$ at 15 MHz and 17.2 MHz frequencies as a function of $E_{z,\sigma}$. In Fig.~\ref{fig:responsivities_Enoise}, $E_{z,\sigma}$ is represented in frequency units to compare with the magnetic noise results, but could be converted to V/cm using the longitudinal spin electric field coupling $d_{\parallel}$:
\begin{align}
    E_{z,\sigma}\Big[\text{Hz}\Big]=d_{\parallel}E_{z,\sigma}\Big[\text{V}/\text{cm}\Big]
\end{align}
where $d_{\parallel}\sim10^{0}$ Hz$\cdot$cm/V for other defects in 4H-SiC with the same point group symmetry \cite{PhysRevLett.112.187601}. Thus, 1 kHz standard deviation of electric noise might correspond to $\approx1$ kV/cm standard deviation in electric fields, if the $d_{\parallel}$ for silicon vacancies is of similar magnitude (it has not been quantified to our knowledge).

From Fig.~\ref{fig:responsivities_Enoise}(a) and (b) one sees that, while all responsivities at 15 MHz decay with increased electric noise; the DQ-SQ enhancement factors $\mathcal{F}^{\star}$ are robust to electric noise and remain $\gtrsim97$ \% up to 50 kHz of electric noise. In contrast, while Fig.~\ref{fig:responsivities_Enoise}(c) and (d) show similar trends for $f_{1,1}^{-}$, $f_{2,1}^{-}$, and $B_{2,0}$; $\mathcal{F}_{(2,2)}^{\star}$ at 17.2 MHz diminishes to $\simeq72$ \% at 50 kHz of electric noise.
\begin{figure}[t!]
    \centering
    \subfloat[]{\includegraphics[width=\linewidth]{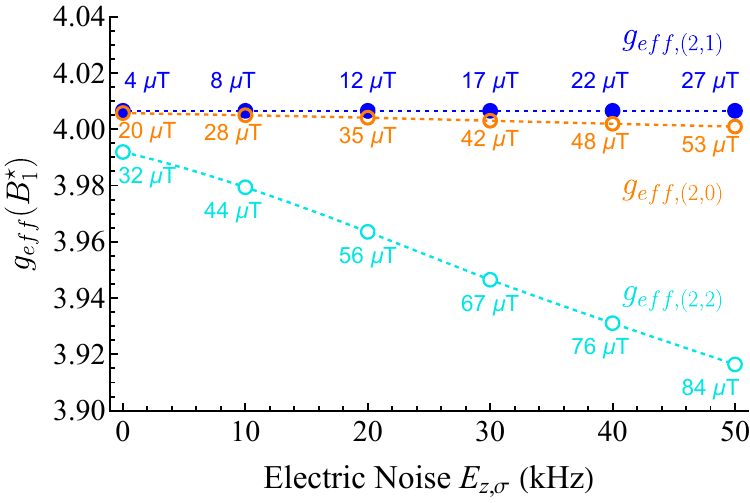}}\\
    \subfloat[]{\includegraphics[width=\linewidth]{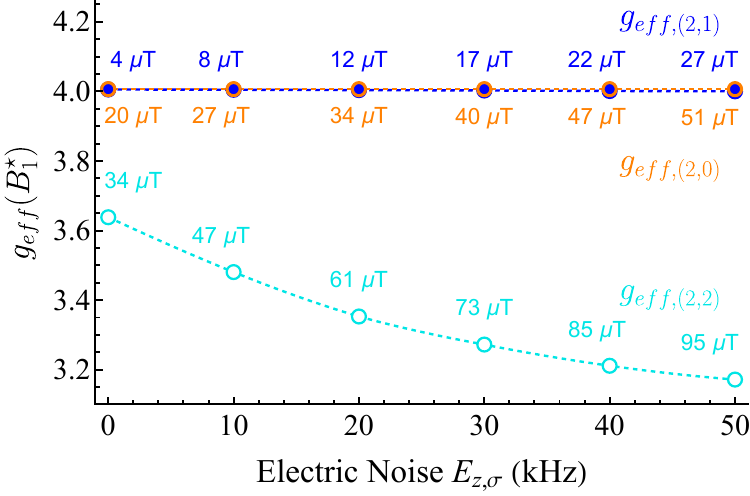}}
\caption{Calculated effective g-factors of DQ transitions $f_{2,1}^{-}$ (Eq.~\eqref{eq:geff_f21}$-$ blue), $B_{2,0}$ (Eq.~\eqref{eq:geff_f20}$-$ orange), and $f_{2,2}^{-}$ (Eq.~\eqref{eq:geff_f22}$-$ cyan) evaluated at the $B_{1}^{\star}$ values corresponding to $E_{z,\sigma}$ in Fig.~\ref{fig:responsivities_Enoise} at (a) 15 MHz, and (b) 17.2 MHz. Note the different vertical axis values between (a) and (b). The $B_{1}^{\star}$ values are indicated with colored text. The dashed lines are guides for the eye.}
\label{fig:enhancements_Enoise}
\end{figure}

A possible explanation of the enhanced susceptibility of $\mathcal{F}_{(2,2)}^{\star}$ at 17.2 MHz to electric noise can be gleaned by calculating the effective g-factors of $f_{2,1}^{-}$, $B_{2,0}$ and $f_{2,2}^{-}$ at 15 MHz and 17.2 MHz. This is motivated partly by Eq.~\eqref{eq:lorentzian_sensitivity}, which predicts $\eta\propto(1/\Delta m_{s}g\mu_{B})$ in the Lorentzian limit, and partly by the insight that heavily dressed states tend to display a modified magnetic field response \cite{PhysRevA.91.012322}. First, since $f_{2,1}^{-}$ is a single-photon transition in the weak-drive regime, both Bloch-Seigert and AC Stark shifts are negligible. Thus, one obtains:
\begin{align}
    g_{eff,(2,1)}=2\times g\label{eq:geff_f21}
\end{align}
where the factor of two comes directly from the DQ character ($\Delta m_{s}=2$). Next, as $B_{2,0}$ is a two-photon transition but not spectrally close to $A_{1-4}$ at 15 MHz or 17.2 MHz, one obtains:
\begin{align}
    g_{eff,(2,0)}=g\times\left(2+\epsilon_{B,(2,0)}^{(1)}\right)\label{eq:geff_f20}
\end{align}
where $\epsilon_{B,(2,0)}^{(1)}$ is given by Eq.~\eqref{eq:epsilonB_20}, and evaluated at the values of $B_{1}$ which optimize the responsivity with growing electric noise $\left\{B_{1}^{\star}\right\}$, and the on-resonance values of $B_{0}$ which cause the detuning in Eq.~\eqref{eq:Heff_2,0} to vanish:
\begin{align}
    B_{0}=\frac{2D-\delta_{2,0}\left[B_{1}^{\star}\right]}{2g\mu_{B}}
\end{align}
with $\delta_{2,0}\left[B_{1}\right]$ given in Eq.~\eqref{eq:delta_2,0}. Finally, as $f_{2,2}^{-}$ is a two-photon transition and spectrally close to $A_{1}$, one may perform a linear Taylor series expansion of $\Delta_{eff}^{(+)}$ near resonance in Eq.~\eqref{eq:DeltPM_2x2}, with parameters defined in Sections~\ref{sec:anti_crossing_ODMR} and \ref{sec:A1}, to numerically extract the effective g-factor:
\begin{align}
    \Delta_{eff}^{(+)}(B_{0})&\simeq\Delta_{eff}^{(+)}(B_{res})+g_{eff,(2,2)}\mu_{B}(B_{0}-B_{res})\\
    g_{eff,(2,2)}&\equiv\frac{d\Delta_{eff}^{(+)}}{d(\mu_{B}B_{0})}\Bigg|_{\displaystyle B_{res}}\label{eq:geff_f22}
\end{align}
where $B_{res}$ is defined such that $\Delta_{eff}^{(+)}(B_{res})=0$.

The calculated effective g-factors as a function of the respective $B_{1}^{\star}$ values which optimize the responsivity for increasing electric noise are shown in Fig.~\ref{fig:enhancements_Enoise}. Remarkably, the curves follow the same trends as the DQ-enhancement factors in Fig.~\ref{fig:responsivities_Enoise}(b) and (d). Therefore, we attribute the decay of $\mathcal{F}_{(2,2)}^{\star}$ to its spectral proximity to $A_{1}$, resulting in degraded magnetic field responsivity as evidenced by the reduction of $g_{eff,(2,2)}$.

\subsection{Discussion}\label{sec:exper_sim_disc}
A few insights can be gleaned from synthesizing our experimental and theoretical results. Most notably, our measurements and magnetic-noise-dominated simulations show that the $f_{2,2}^{-}$ ODMR spectral feature achieves DQ sensitivity enhancement at 15 and 17.2 MHz, offering the largest responsivity of all RF drive-optimized features. We attribute this to its spectral proximity to the $A_{1}$ anticrossing and the ensuing emergence of the dressed state $|+\rangle$, as discussed in Section~\ref{sec:anti_crossing_ODMR}. Furthermore, due to the qualitative agreement of our responsivity measurements and calculations, we conclude that the decoherence of the silicon vacancy ensemble in the isotopically-purified sample is most likely dominated by magnetic noise, in spite of the isotopic engineering. Moreover, our calculations show that magnetic noise is also the primary noise source limiting DQ responsivity enhancement; highlighting the importance of the host material's isotopic purity.

Although the trends of the responsivity measurements and calculations generally agree, there are a few discrepancies for future investigation. First, at the measured RF drive powers up to 30 dBm $\mathcal{F}_{2,2}^{\star}$ is much larger at 15 MHz than 17.2 MHz, which appears to contradict the trends of our magnetic noise calculations. However, we point out that the $\mathcal{F}_{2,2}^{\star}$ values in Table~\ref{tab:measured_Rs_and_Fs} are merely lower bounds. Thus, it is possible that if enough RF power was supplied to truly constrain $\mathcal{F}_{2,2}^{\star}$ at both RF drive frequencies, the measurements could indeed agree with the theoretical trends. On the other hand, if $\mathcal{F}_{2,2}^{\star}$ were to remain larger at 15 MHz than 17.2 MHz once constrained, as it currently appears in Table~\ref{tab:measured_Rs_and_Fs}, this could be direct evidence of the role electric noise plays in diminishing magnetic field responsivity near $A_{1}$ as depicted in Fig.~\ref{fig:responsivities_Enoise}(d). The next discrepancy is that the measured responsivity values are $\approx10\times$ smaller than the simulated values at 50 kHz of magnetic noise ($\approx0.06/\text{mT}$ compared to $\approx0.6/\text{mT}$). One explanation could be that the total magnetic noise of the isotopically-purified sample and its environment (the sample was not shielded) is simply much larger than the largest simulated value of 50 kHz, which was chosen for computational tractability. Finally, the measured $\mathcal{R}_{2,1}^{\star}$ at 17.2 MHz  was significantly smaller than the measured $\mathcal{R}_{2,2}^{\star}$, $\mathcal{R}_{2,0}^{\star}$, and $\mathcal{R}_{1,1}^{\star}$; which defies the calculated trends in both magnetic and electric noise regimes shown in Figs.~\ref{fig:Rs_Fs_Bnoise} and \ref{fig:responsivities_Enoise}. This discrepancy could indicate that the conventional Lindblad treatment of fast noise, Eqs.~\eqref{eq:LT_op} and \eqref{eq:LL_op} or similar \cite{PhysRevApplied.11.024013,PhysRevResearch.4.023022,PhysRevB.107.134117,10.1021/acs.nanolett.4c01333,10.1021/acs.nanolett.5c03056}, provides an incomplete description of decoherence mechanisms when several spectral features with distinct magnetic and electric noise couplings are considered; the elucidation of which is the subject of future work.

\section{Conclusions}
In this work, we thoroughly examined the room-temperature ODMR spectrum of ${\rm V}_{\rm 2}$ silicon vacancies in isotopically-purified 4H-SiC. Our ODMR simulations and measurements identified and explained the frequencies, intensities, power-dependence, lineshapes, and RF polarization selection rules of a rich spectrum of double-quantum and multi-photon transitions, RF drive frequency-independent spectral features, and anticrossings of spectral lines. We fully characterized all features using a Floquet-Schrieffer-Wolff transformation, which allowed for analytical derivations beyond the RWA of effective Hamiltonians, Rabi frequencies, AC Stark shifts, and RF-drive-modified magnetic and electric field susceptibilities. 

We then compared the magnetic field responsivities of three DQ cw-ODMR spectral lines with a SQ spectral line typically used for sensing. Our measurements on the isotopically-purified sample revealed a spectral line exhibiting $\geq32$ \% double-quantum-enhanced sensitivity at room-temperature, the first demonstration of its kind to our knowledge, which we attributed to its spectral proximity to one of the ODMR spectral line anticrossings. In addition, our theoretical calculations determined that, while both magnetic and electric noise degrade magnetic field sensitivity, magnetic noise is the primary barrier limiting double-quantum-enhanced sensitivity. This work highlights the intrinsic advantages of silicon vacancies in isotopically-purified 4H-SiC for DQ-enhanced sensing with cw-ODMR, especially near spectral line anticrossings, and motivates broader exploration of $C_{3v}$-symmetric color centers in nuclear-spin-dilute host materials with $S=3/2$ for DQ-enhanced magnetic field sensing.

During the preparation of this manuscript, by we became aware of a related study by Tibi\'assy {\it et al.} \cite{tibiassy}. 

\begin{acknowledgments}
This material is based upon work supported by the U.S. Department of Energy Office of Science National Quantum Information Science Research Centers as part of the Q-NEXT center, which supported the full characterization of spectral lines with derivations of effective Hamiltonians. In addition, ODMR simulations were supported by the U. S. Air Force Office of Scientific Research under Award number FA9550-24-1-0355. Research at the U.S. Naval Research Laboratory is supported by the Office of Naval Research. We wish to thank Joseph R. Sink for contributions to the base code (MagRes) that helped with these simulations.

\end{acknowledgments}

\section*{Data Availability Statement}
The simulated ODMR data that support the findings of this article will be openly available after publication. The measured ODMR data that support the findings of this article will not be publicly available upon publication because the cost of preparing, depositing, and hosting the data would be prohibitive within the terms of this research project. The measured ODMR data will be available from the authors upon reasonable request.

\section*{Conflict of Interest Statement}
The authors declare no conflict of interest.

\section*{AI Use Disclosure}
The authors used Claude (Anthropic, Opus 5.5) to assist with fitting the experimental ODMR data in Section~\ref{sec:measured_responsivities}, and calculating the resulting sensitivity metrics and standard errors as detailed in Appendix~\ref{Appendix:measured_responsivities_fit}. We specified the fit model, spectral windows of Zeeman field, error propagation methods, and parameter constraints. We reviewed the resulting scripts line-by-line and verified the outputs with visual comparisons with the data, and with analytic calculations of the sensitivity metrics when possible.

\appendix
\section{Expanded Effective Hamiltonian Parameters of Multi-Photon Spin Transitions}
In this appendix, we provide the explicit forms of the AC Stark shifts, effective Rabi frequencies, and first-order corrections to the magnetic and electric field susceptibilities of the multi-photon ODMR spectral features discussed in Section~\ref{sec:Analysis_of_ODMR_Transition_Lines}, which were omitted from the main text for brevity. All expressions were obtained with the Floquet-Schrieffer-Wolff transformation described in Section~\ref{sec:FSW}, using the cutoff harmonics and near-detuned manifolds given in the corresponding subsections of Section~\ref{sec:Analysis_of_ODMR_Transition_Lines}. The Appendices~\ref{Appendix:B10}-\ref{Appendix:B13} give the parameters of the effective two-level Hamiltonians corresponding to $B_{1,0}$, $f_{1,2}^{-}$ $(\tilde{B}_{0}<2D)$, and $f_{1,3}^{-}$ $(\tilde{B}_{0}<2D)$. The analogous expressions for $(\tilde{B}_{0}>2D)$ and the $f^{+}$ spectral features can be found by taking $\omega\rightarrow-\omega$ and $\tilde{B}_{0}\rightarrow-\tilde{B}_{0}$, respectively. The Appendices~\ref{Appendix:A1}-\ref{Appendix:A4} give the AC Stark shifts and effective couplings of the three-level Hamiltonians in Eq.\eqref{eq:Heff_3x3} near the anticrossings $A_{1-4}$ discussed in the Section~\ref{sec:anti_crossing_ODMR}.

\subsection{The $B_{1,0}$ ODMR Feature}\label{Appendix:B10}
\begin{widetext}
    \begin{align}
        \delta_{1,0}&\simeq\frac{\Omega_{\Large g}^{2}}{4}\Bigg[3\frac{(\tilde{B}_{0}-2D)}{(\tilde{B}_{0}-2D)^{2}-\hbar^{2}\omega^{2}}-2\frac{\tilde{B}_{0}}{\tilde{B}_{0}^{2}-\hbar^{2}\omega^{2}}\Bigg]+\frac{3\Omega_{\Large g_{3\perp}}^{2}}{2}\Bigg[\frac{(2\tilde{B}_{0}-2D)}{(2\tilde{B}_{0}-2D)^{2}-\hbar^{2}\omega^{2}}-\frac{(2\tilde{B}_{0}+2D)}{(2\tilde{B}_{0}+2D)^{2}-\hbar^{2}\omega^{2}}\Bigg]\label{eq:delta_1,0}\\
        \Omega_{1,0}&\simeq\sqrt{3}\Omega_{\Large g}\Omega_{\Large g_{3\perp}}\Bigg[\frac{\tilde{B}_{0}}{\tilde{B}_{0}^{2}-\hbar^{2}\omega^{2}}+\frac{(2\tilde{B}_{0}-2D)}{(2\tilde{B}_{0}-2D)^{2}-\hbar^{2}\omega^{2}}\Bigg]\label{eq:Omega_1,0}\\
        \epsilon_{E,(1,0)}^{(1)}&\simeq\frac{3\Omega_{\Large g}^{2}}{2}\Bigg[\frac{(\tilde{B}_{0}-2D)^{2}+\hbar^{2}\omega^{2}}{\left((\tilde{B}_{0}-2D)^{2}-\hbar^{2}\omega^{2}\right)^{2}}\Bigg]+3\Omega_{\Large g_{3\perp}}^{2}\Bigg[\frac{(2\tilde{B}_{0}-2D)^{2}+\hbar^{2}\omega^{2}}{\left((2\tilde{B}_{0}-2D)^{2}-\hbar^{2}\omega^{2}\right)^{2}}+\frac{(2\tilde{B}_{0}+2D)^{2}+\hbar^{2}\omega^{2}}{\left((2\tilde{B}_{0}+2D)^{2}-\hbar^{2}\omega^{2}\right)^{2}}\Bigg]\label{eq:epsilonE_1_0}\\
        \eta_{E,(1,0)}^{(1)}&\simeq\sqrt{3}\Omega_{\Large g}\Omega_{\Large g_{3\perp}}\Bigg[\frac{(2\tilde{B}_{0}-2D)^{2}+\hbar^{2}\omega^{2}}{\left((2\tilde{B}_{0}-2D)^{2}-\hbar^{2}\omega^{2}\right)^{2}}\Bigg]\label{eq:etaE_1_0}\\
        \epsilon_{B,(1,0)}^{(1)}&\simeq\frac{\Omega_{\Large g}^{2}}{4}\Bigg[2\frac{\tilde{B}_{0}^{2}+\hbar^{2}\omega^{2}}{\left(\tilde{B}_{0}^{2}-\hbar^{2}\omega^{2}\right)^{2}}+3\frac{(\tilde{B}_{0}-2D)^{2}+\hbar^{2}\omega^{2}}{\left((\tilde{B}_{0}-2D)^{2}-\hbar^{2}\omega^{2}\right)^{2}}\Bigg]\notag\\&+3\Omega_{\Large g_{3\perp}}^{2}\Bigg[\frac{(2\tilde{B}_{0}+2D)^{2}+\hbar^{2}\omega^{2}}{\left((2\tilde{B}_{0}+2D)^{2}-\hbar^{2}\omega^{2}\right)^{2}}-\frac{(2\tilde{B}_{0}-2D)^{2}+\hbar^{2}\omega^{2}}{\left((2\tilde{B}_{0}-2D)^{2}-\hbar^{2}\omega^{2}\right)^{2}}\Bigg]\label{eq:epsilonB_1_0}\\
        \eta_{B,(1,0)}^{(1)}&\simeq\frac{\sqrt{3}\Omega_{\Large g}\Omega_{\Large g_{3\perp}}}{2}\Bigg[-\frac{\tilde{B}_{0}^{2}+\hbar^{2}\omega^{2}}{\left(\tilde{B}_{0}^{2}-\hbar^{2}\omega^{2}\right)^{2}}-2\frac{(2\tilde{B}_{0}-2D)^{2}+\hbar^{2}\omega^{2}}{\left((2\tilde{B}_{0}-2D)^{2}-\hbar^{2}\omega^{2}\right)^{2}}+2\frac{D(3\tilde{B}_{0}-2D)}{(\tilde{B}_{0}^{2}-\hbar^{2}\omega^{2})\left((2\tilde{B}_{0}-2D)^{2}-\hbar^{2}\omega^{2}\right)}\Bigg]\label{eq:etaB_1_0}
    \end{align}
\end{widetext}

\subsection{The $f_{1,2}^{-}$ ODMR Feature}\label{Appendix:B12}
\begin{widetext}
    \begin{align}
        \delta_{1,2}^{-}&\simeq\frac{\Omega_{\Large g}^{2}}{4}\Bigg[3\frac{(\tilde{B}_{0}-2D)}{(\tilde{B}_{0}-2D)^{2}-\hbar^{2}\omega^{2}}-2\frac{\tilde{B}_{0}}{\tilde{B}_{0}^{2}-\hbar^{2}\omega^{2}}\Bigg]+\frac{3\Omega_{\Large g_{3\perp}}^{2}}{2}\Bigg[\frac{(2\tilde{B}_{0}-2D)}{(2\tilde{B}_{0}-2D)^{2}-\hbar^{2}\omega^{2}}-\frac{(2\tilde{B}_{0}+2D)}{(2\tilde{B}_{0}+2D)^{2}-\hbar^{2}\omega^{2}}\Bigg]\label{eq:delta_1,2-}\\
        \Omega_{1,2}^{-}&\simeq\frac{\sqrt{3}\Omega_{\Large g}\Omega_{\Large g_{3\perp}}}{2}\Bigg[\frac{3\tilde{B}_{0}-2D}{(\tilde{B}_{0}-\hbar\omega)(2\tilde{B}_{0}-2D+\hbar\omega)}\Bigg]\label{eq:Omega_1,2-}\\
        \epsilon_{E,(1,2)}^{-(1)}&\simeq\frac{3\Omega_{\Large g}^{2}}{2}\Bigg[\frac{(\tilde{B}_{0}-2D)^{2}+\hbar^{2}\omega^{2}}{\left((\tilde{B}_{0}-2D)^{2}-\hbar^{2}\omega^{2}\right)^{2}}\Bigg]+3\Omega_{\Large g_{3\perp}}^{2}\Bigg[\frac{(2\tilde{B}_{0}-2D)^{2}+\hbar^{2}\omega^{2}}{\left((2\tilde{B}_{0}-2D)^{2}-\hbar^{2}\omega^{2}\right)^{2}}+\frac{(2\tilde{B}_{0}+2D)^{2}+\hbar^{2}\omega^{2}}{\left((2\tilde{B}_{0}+2D)^{2}-\hbar^{2}\omega^{2}\right)^{2}}\Bigg]\label{eq:epsilonE_1,2}\\
        \eta_{E,(1,2)}^{-(1)}&\simeq\frac{\sqrt{3}\Omega_{\Large g}\Omega_{\Large g_{3\perp}}}{2(2\tilde{B}_{0}-2D+\hbar\omega)^{2}}\label{eq:etaE_1,2}\\
        \epsilon_{B,(1,2)}^{-(1)}&\simeq-\frac{3\Omega_{\Large g}^{2}}{4}\Bigg[3\frac{(\tilde{B}_{0}-2D)^{2}+\hbar^{2}\omega^{2}}{\left((\tilde{B}_{0}-2D)^{2}-\hbar^{2}\omega^{2}\right)^{2}}\Bigg]+3\Omega_{\Large g_{3\perp}}^{2}\Bigg[\frac{(2\tilde{B}_{0}+2D)^{2}+\hbar^{2}\omega^{2}}{\left((2\tilde{B}_{0}+2D)^{2}-\hbar^{2}\omega^{2}\right)^{2}}-\frac{(2\tilde{B}_{0}-2D)^{2}+\hbar^{2}\omega^{2}}{\left((2\tilde{B}_{0}-2D)^{2}-\hbar^{2}\omega^{2}\right)^{2}}\Bigg]\label{eq:epsilonB_1,2}
        \end{align}
\end{widetext}
\begin{widetext}
    \begin{align}
        \eta_{B,(1,2)}^{-(1)}&\simeq-\frac{\sqrt{3}\Omega_{\Large g}\Omega_{\Large g_{3\perp}}}{4}\Bigg[\frac{2}{(2\tilde{B}_{0}-2D+\hbar\omega)^{2}}+\frac{1}{(\tilde{B}_{0}-\hbar\omega)^{2}}\Bigg]\label{eq:etaB_1,2}
    \end{align}
\end{widetext}

\subsection{The $f_{1,3}^{-}$ ODMR Feature}\label{Appendix:B13}
\begin{widetext}
    \begin{align}
        \delta_{1,3}^{-}&\simeq\frac{\Omega_{\Large g}^{2}}{4}\Bigg[3\frac{(\tilde{B}_{0}-2D)}{(\tilde{B}_{0}-2D)^{2}-\hbar^{2}\omega^{2}}-2\frac{\tilde{B}_{0}}{\tilde{B}_{0}^{2}-\hbar^{2}\omega^{2}}\Bigg]+\frac{3\Omega_{\Large g_{3\perp}}^{2}}{2}\Bigg[\frac{(2\tilde{B}_{0}-2D)}{(2\tilde{B}_{0}-2D)^{2}-\hbar^{2}\omega^{2}}-\frac{(2\tilde{B}_{0}+2D)}{(2\tilde{B}_{0}+2D)^{2}-\hbar^{2}\omega^{2}}\Bigg]\label{eq:delta_1,3-}\\
        \Omega_{1,3}^{-}&\simeq\frac{\sqrt{3}}{16(\tilde{B}_{0}-2D+\hbar\omega)\hbar\omega}\Bigg\{\frac{\Omega_{\Large g}^{3}}{2}\Bigg[7-(2\tilde{B}_{0}-2D)\left(\frac{2}{\tilde{B}_{0}-\hbar\omega}+\frac{1}{\tilde{B}_{0}-D+\hbar\omega}\right)\Bigg]\notag\\&+3\Omega_{\Large g}\Omega_{\Large g_{3\perp}}^{2}\Bigg[2-3\tilde{B}_{0}^{2}\left(\frac{1}{(2\tilde{B}_{0}+2D-\hbar\omega)(\tilde{B}_{0}-2\hbar\omega)}+\frac{1}{(2\tilde{B}_{0}-2D+\hbar\omega)(3\tilde{B}_{0}+2\hbar\omega)}\right)\Bigg]\Bigg\}\label{eq:Omega_1,3-}\\
        \epsilon_{E,(1,3)}^{-(1)}&\simeq\frac{3\Omega_{\Large g}^{2}}{2}\Bigg[\frac{(\tilde{B}_{0}-2D)^{2}+\hbar^{2}\omega^{2}}{\left((\tilde{B}_{0}-2D)^{2}-\hbar^{2}\omega^{2}\right)^{2}}\Bigg]+3\Omega_{\Large g_{3\perp}}^{2}\Bigg[\frac{(2\tilde{B}_{0}-2D)^{2}+\hbar^{2}\omega^{2}}{\left((2\tilde{B}_{0}-2D)^{2}-\hbar^{2}\omega^{2}\right)^{2}}+\frac{(2\tilde{B}_{0}+2D)^{2}+\hbar^{2}\omega^{2}}{\left((2\tilde{B}_{0}+2D)^{2}-\hbar^{2}\omega^{2}\right)^{2}}\Bigg]\label{eq:epsilonE_1,3}\\
        \eta_{E,(1,3)}^{-(1)}&\simeq\frac{\sqrt{3}}{32(\tilde{B}_{0}-2D+\hbar\omega)^{2}\hbar\omega}\Bigg\{\Omega_{\Large g}^{3}\Bigg[3+\hbar\omega\frac{3\tilde{B}_{0}-4D+3\hbar\omega}{(\tilde{B}_{0}-D+\hbar\omega)^{2}}\Bigg]\notag\\&+6\Omega_{\Large g}\Omega_{\Large g_{3\perp}}^{2}\Bigg[2+9\tilde{B}_{0}^{2}\left(\frac{-\tilde{B}_{0}-4D+2\hbar\omega}{(2\tilde{B}_{0}+2D-\hbar\omega)^{2}(\tilde{B}_{0}-2\hbar\omega)}+\frac{-3\tilde{B}_{0}-4D-2\hbar\omega}{(2\tilde{B}_{0}-2D+\hbar\omega)^{2}(3\tilde{B}_{0}+2\hbar\omega)}\right)\Bigg]\Bigg\}\label{eq:etaE_1,3}\\
        \epsilon_{B,(1,3)}^{-(1)}&\simeq\frac{\Omega_{\Large g}^{2}}{4}\Bigg[2\frac{\tilde{B}_{0}^{2}+\hbar^{2}\omega^{2}}{\left(\tilde{B}_{0}^{2}-\hbar^{2}\omega^{2}\right)^{2}}-3\frac{(\tilde{B}_{0}-2D)^{2}+\hbar^{2}\omega^{2}}{\left((\tilde{B}_{0}-2D)^{2}-\hbar^{2}\omega^{2}\right)^{2}}\Bigg]\notag\\&+3\Omega_{\Large g_{3\perp}}^{2}\Bigg[\frac{(2\tilde{B}_{0}+2D)^{2}+\hbar^{2}\omega^{2}}{\left((2\tilde{B}_{0}+2D)^{2}-\hbar^{2}\omega^{2}\right)^{2}}-\frac{(2\tilde{B}_{0}-2D)^{2}+\hbar^{2}\omega^{2}}{\left((2\tilde{B}_{0}-2D)^{2}-\hbar^{2}\omega^{2}\right)^{2}}\Bigg]\label{eq:epsilonB_1,3}\\
        \eta_{B,(1,3)}^{-(1)}&\simeq\frac{\sqrt{3}}{64(\tilde{B}_{0}-2D+\hbar\omega)^{2}\hbar\omega}\Bigg\{\Omega_{\Large g}^{3}\Bigg[-5-8\frac{(\tilde{B}_{0}-D)(D-\hbar\omega)}{(\tilde{B}_{0}-\hbar\omega)^{2}}+\frac{(2\tilde{B}_{0}-2D)^{2}+2(2\tilde{B}_{0}-D)\hbar\omega}{(\tilde{B}_{0}-D+\hbar\omega)^{2}}\Bigg]\notag\\&+12\Omega_{\Large g}\Omega_{\Large g_{3\perp}}^{2}\Bigg[-1+3\frac{\tilde{B}_{0}^{2}}{(3\tilde{B}_{0}+4D)^{2}}\left(-4\frac{D}{\tilde{B}_{0}-2\hbar\omega}+14\frac{D}{2\tilde{B}_{0}+2D-\hbar\omega}-3\frac{\tilde{B}_{0}(3\tilde{B}_{0}+4D)}{(2\tilde{B}_{0}+2D-\hbar\omega)^{2}}\right)\notag\\&+3\frac{\tilde{B}_{0}^{2}}{(\tilde{B}_{0}-4D)^{2}}\left(-12\frac{D}{3\tilde{B}_{0}+2\hbar\omega}+10\frac{D}{2\tilde{B}_{0}-2D+\hbar\omega}+\frac{\tilde{B}_{0}(\tilde{B}_{0}-4D)}{(2\tilde{B}_{0}-2D+\hbar\omega)^{2}}\right)\label{eq:etaB_1,3}
    \end{align}
\end{widetext}

\subsection{Anticrossing $A_{1}$}\label{Appendix:A1}
\begin{widetext}
    \begin{align}
        \delta_{1}&\simeq\frac{\Omega_{\Large g}^{2}}{8}\Bigg[4\frac{1}{\tilde{B}_{0}+\hbar\omega}+3\frac{(\tilde{B}_{0}-2D)}{(\tilde{B}_{0}-2D)^{2}-\hbar^{2}\omega^{2}}-3\frac{(\tilde{B}_{0}+2D)}{(\tilde{B}_{0}+2D)^{2}-\hbar^{2}\omega^{2}}\Bigg]+\frac{3\Omega_{\Large g_{3\perp}}^{2}}{2}\Bigg[\frac{(2\tilde{B}_{0}+2D)}{(2\tilde{B}_{0}+2D)^{2}-\hbar^{2}\omega^{2}}\\&\hspace{1cm}+\frac{(2\tilde{B}_{0}-2D)}{(2\tilde{B}_{0}-2D)^{2}-\hbar^{2}\omega^{2}}\Bigg]\\
        \delta_{3}&\simeq\frac{\Omega_{\Large g}^{2}}{4}\Bigg[\frac{1}{\tilde{B}_{0}+\hbar\omega}-3\frac{(\tilde{B}_{0}-2D)}{(\tilde{B}_{0}-2D)^{2}-\hbar^{2}\omega^{2}}\Bigg]+\frac{3\Omega_{\Large g_{3\perp}}^{2}}{2}\Bigg[\frac{(2\tilde{B}_{0}+2D)}{(2\tilde{B}_{0}+2D)^{2}-\hbar^{2}\omega^{2}}-\frac{(2\tilde{B}_{0}-2D)}{(2\tilde{B}_{0}-2D)^{2}-\hbar^{2}\omega^{2}}\Bigg]\\
        v_{12}^{(1)}&\simeq\frac{\Omega_{\Large g}}{2}\\
        v_{12}^{(3)}&\simeq\frac{\Omega_{\Large g}^{3}}{64}\Bigg[-3\frac{(\tilde{B}_{0}-\hbar\omega)^{2}+2D^{2}}{\bigg((\tilde{B}_{0}-\hbar\omega)^{2}-(2D)^{2}\bigg)\bigg((\tilde{B}_{0}-\hbar\omega)^{2}-D^{2}\bigg)}+\frac{3}{\hbar\omega}\frac{\tilde{B}_{0}+\hbar\omega}{(\tilde{B}_{0}+\hbar\omega)^{2}-(2D)^{2}}\notag\\&+6\frac{D^{2}(3\tilde{B}_{0}+\hbar\omega)}{\bigg(\tilde{B}_{0}^{2}-D^{2}\bigg)\bigg(\tilde{B}_{0}+\hbar\omega\bigg)\bigg((\tilde{B}_{0}+\hbar\omega)^{2}-(2D)^{2}\bigg)}\notag-\frac{4}{\hbar\omega}\frac{1}{\tilde{B}_{0}+\hbar\omega}\Bigg]\\&-\frac{3\Omega_{\Large g}\Omega_{\Large g_{3\perp}}^{2}}{64}\Bigg[8\frac{(2D)^{2}+(2\tilde{B}_{0}+\hbar\omega)(\tilde{B}_{0}+2\hbar\omega)}{\bigg((2\tilde{B}_{0}+\hbar\omega)^{2}-(2D)^{2}\bigg)\bigg((\tilde{B}_{0}+2\hbar\omega)^{2}-(2D)^{2}\bigg)}+8\frac{\tilde{B}_{0}}{\bigg(\tilde{B}_{0}^{2}-(2D)^{2}\bigg)\bigg(\tilde{B}_{0}+\hbar\omega\bigg)}\\&+4\frac{1}{(\tilde{B}_{0}-2D)(2\tilde{B}_{0}-2D-\hbar\omega)}+\frac{5\tilde{B}_{0}+6D}{(\tilde{B}_{0}+D)(\tilde{B}_{0}+2D)(2\tilde{B}_{0}+2D-\hbar\omega)}+\frac{4\tilde{B}_{0}-\hbar\omega}{\hbar\omega(\tilde{B}_{0}+D)(2\tilde{B}_{0}-2D-\hbar\omega)}\Bigg]\\
        v_{13}^{(2)}&\simeq-\frac{\sqrt{3}D\Omega_{\Large g}^{2}}{8(\tilde{B}_{0}+\hbar\omega)(\tilde{B}_{0}-2D+\hbar\omega)}\\
        v_{23}^{(3)}&\simeq\frac{\sqrt{3}\Omega_{\Large g}^{3}}{128\hbar\omega}\Bigg[\frac{\tilde{B}_{0}+4D+\hbar\omega}{(\tilde{B}_{0}+\hbar\omega)(\tilde{B}_{0}-2D+\hbar\omega)}\Bigg]\notag\\&+\frac{3\sqrt{3}\Omega_{\Large g}\Omega_{\Large g_{3\perp}}^{2}}{32\hbar\omega}\Bigg[\frac{\tilde{B}_{0}^{3}(6D-19\hbar\omega)+4\hbar\omega(\tilde{B}_{0}+\hbar\omega)(-2D+\hbar\omega)^{2}+\tilde{B}_{0}^{2}(-12D^{2}+24D\hbar\omega-25\hbar^{2}\omega^{2})}{\bigg(\tilde{B}_{0}-2D+\hbar\omega\bigg)\bigg((2\tilde{B}_{0})^{2}-(-2D+\hbar\omega)^{2}\bigg)\bigg(\tilde{B}_{0}-2\hbar\omega\bigg)\bigg(3\tilde{B}_{0}+2\hbar\omega\bigg)}\Bigg]
    \end{align}
\end{widetext}

\subsection{Anticrossing $A_{2}$}\label{Appendix:A2}
\begin{widetext}
    \begin{align}
        \delta_{1}&\simeq\frac{\Omega_{\Large g}^{2}}{8}\Bigg[4\frac{1}{\tilde{B}_{0}+\hbar\omega}-3\frac{(\tilde{B}_{0}-2D)}{(\tilde{B}_{0}-2D)^{2}-\hbar^{2}\omega^{2}}-3\frac{(\tilde{B}_{0}+2D)}{(\tilde{B}_{0}+2D)^{2}-\hbar^{2}\omega^{2}}\Bigg]+\frac{3\Omega_{\Large g_{3\perp}}^{2}}{4}\Bigg[2\frac{(2\tilde{B}_{0}+2D)}{(2\tilde{B}_{0}+2D)^{2}-\hbar^{2}\omega^{2}}\\&\hspace{1cm}+\frac{1}{2\tilde{B}_{0}-2D-\hbar\omega}\Bigg]\\
        \delta_{3}&\simeq\frac{\Omega_{\Large g}^{2}}{4}\Bigg[\frac{1}{\tilde{B}_{0}+\hbar\omega}-3\frac{(\tilde{B}_{0}-2D)}{(\tilde{B}_{0}-2D)^{2}-\hbar^{2}\omega^{2}}\Bigg]+\frac{3\Omega_{\Large g_{3\perp}}^{2}}{4}\Bigg[2\frac{(2\tilde{B}_{0}+2D)}{(2\tilde{B}_{0}+2D)^{2}-\hbar^{2}\omega^{2}}-\frac{1}{2\tilde{B}_{0}-2D-\hbar\omega}\Bigg]
    \end{align}
\end{widetext}

\subsection{Anticrossing $A_{3}$}\label{Appendix:A3}
\begin{widetext}
    \begin{align}
        \delta_{1}&\simeq\frac{\Omega_{\Large g}^{2}}{16}\Bigg[8\frac{1}{\tilde{B}_{0}+\hbar\omega}-6\frac{(\tilde{B}_{0}+2D)}{(\tilde{B}_{0}+2D)^{2}-\hbar^{2}\omega^{2}}-3\frac{1}{\tilde{B}_{0}-2D-\hbar\omega}\Bigg]+\frac{3\Omega_{\Large g_{3\perp}}^{2}}{2}\Bigg[\frac{(2\tilde{B}_{0}+2D)}{(2\tilde{B}_{0}+2D)^{2}-\hbar^{2}\omega^{2}}\\&\hspace{1cm}+\frac{(2\tilde{B}_{0}-2D)}{(2\tilde{B}_{0}-2D)^{2}-\hbar^{2}\omega^{2}}\Bigg]\\
        \delta_{3}&\simeq\frac{\Omega_{\Large g}^{2}}{8}\Bigg[2\frac{1}{\tilde{B}_{0}+\hbar\omega}-3\frac{1}{\tilde{B}_{0}-2D-\hbar\omega}\Bigg]+\frac{3\Omega_{\Large g_{3\perp}}^{2}}{2}\Bigg[\frac{(2\tilde{B}_{0}+2D)}{(2\tilde{B}_{0}+2D)^{2}-\hbar^{2}\omega^{2}}-\frac{(2\tilde{B}_{0}-2D)}{(2\tilde{B}_{0}-2D)^{2}-\hbar^{2}\omega^{2}}\Bigg]
    \end{align}
\end{widetext}

\subsection{Anticrossing $A_{4}$}\label{Appendix:A4}
\begin{widetext}
    \begin{align}
        \delta_{1}&\simeq\frac{\Omega_{\Large g}^{2}}{8}\Bigg[4\frac{1}{\tilde{B}_{0}+\hbar\omega}-3\frac{(\tilde{B}_{0}+2D)}{(\tilde{B}_{0}+2D)^{2}-\hbar^{2}\omega^{2}}-3\frac{(\tilde{B}_{0}-2D)}{(\tilde{B}_{0}-2D)^{2}-\hbar^{2}\omega^{2}}\Bigg]+\frac{3\Omega_{\Large g_{3\perp}}^{2}}{4}\Bigg[2\frac{(2\tilde{B}_{0}+2D)}{(2\tilde{B}_{0}+2D)^{2}-\hbar^{2}\omega^{2}}\\&\hspace{1cm}+\frac{1}{2\tilde{B}_{0}-2D+\hbar\omega}\Bigg]\\
        \delta_{3}&\simeq\frac{\Omega_{\Large g}^{2}}{4}\Bigg[\frac{1}{\tilde{B}_{0}+\hbar\omega}-3\frac{(\tilde{B}_{0}-2D)}{(\tilde{B}_{0}-2D)^{2}-\hbar^{2}\omega^{2}}\Bigg]+\frac{3\Omega_{\Large g_{3\perp}}^{2}}{4}\Bigg[2\frac{(2\tilde{B}_{0}+2D)}{(2\tilde{B}_{0}+2D)^{2}-\hbar^{2}\omega^{2}}-\frac{1}{2\tilde{B}_{0}-2D+\hbar\omega}\Bigg]
    \end{align}
\end{widetext}

\section{Magnetic Field Sensitivity}
In this appendix, we provide supporting details for the magnetic field sensitivity analysis of Section~\ref{sec:DQ_sensitivity}. In Appendix~\ref{Appendix:Lorentzian_sensitivity}, we derive the Lorentzian lineshape limit of the shot-noise-limited sensitivity Eq.~\eqref{eq:lorentzian_sensitivity} beginning with Eq.~\eqref{eq:exact_sensitivity}, and justify neglecting the change in the count rate with magnetic field for color centers with low ODMR Contrast. In Appendix~\ref{Appendix:measured_responsivities_fit}, we provide details of the fits to the derivates of the measured ODMR spectral features at 15 and 17.2 MHz.

\subsection{Sensitivity of Lorentzian ODMR Lineshape}\label{Appendix:Lorentzian_sensitivity}
The shot-noise-limited sensitivity of a cw-ODMR lineshape is given by Eq.~\eqref{eq:exact_sensitivity}, reproduced here for clarity:
\begin{align}
    \eta=\left[\sqrt{N\times PL({B_{0}})}\bigg|\frac{d}{d B_{0}}\left\{\frac{\Delta PL}{PL}\right\}\bigg|\right]^{-1}_{B_{0}\Rightarrow B_{0,\text{opt.}}}
\end{align}
which can be simplified with a few approximations. First, for simplicity, a Lorentzian line shape of the PL contrast is assumed:
\begin{align}
    \frac{\Delta PL}{PL}=\mathcal{C}\times\frac{\left(\Gamma/2\right)^{2}}{\Delta(B_{0})^{2}+\left(\Gamma/2\right)^{2}}\label{eq:dPL_Lorentzian}
\end{align}
where $\mathcal{C}$ is the maximum Contrast, $\Gamma$ is the full width at half-maximum (FWHM), and $\Delta(B_{0})$ is the detuning. For silicon vacancy ODMR spectral lines, the detuning can be given by Eq.~\eqref{eq:spin_lines}(neglecting Stark shifts):
\begin{align}
    \Delta(B_{0})=|2D\pm\Delta m_{s}g\mu_{B}B_{0}|-\Delta N h f
\end{align}
Next, as silicon vacancies typically have Contrasts $\mathcal{C}\lesssim1\%$ \cite{KrausH.2014Rqme,PhysRevB.92.161202}, the magnetic field sensitivity depends much more strongly on the slope of the lineshape than the change in the count rate with $B_{0}$. Thus, a good approximation and simplification to Eq.~\eqref{eq:exact_sensitivity} is to exclude the count rate at the operating point from the optimization. The sensitivity formula then becomes:
\begin{align}
    \eta\simeq\frac{1}{\sqrt{N\times PL({B_{0,\text{opt.}}})}}\bigg|\frac{d}{d B_{0}}\left\{\frac{\Delta PL}{PL}({B_{0}})\right\}\bigg|^{-1}_{B_{0}\Rightarrow B_{0,\text{opt.}}}
\end{align}

The magnetic field derivative of the Lorentzian line shape in Eq.~\eqref{eq:dPL_Lorentzian} can be extremized at:
\begin{align}
    B_{0,\text{opt.}}&=B_{res}\pm\frac{\Gamma}{2\sqrt{3}\Delta m_{s}g\mu_{B}}
\end{align}
where $B_{res}$ satisfies $\Delta(B_{res})=0$, with an extremized value of the lineshape derivative:
\begin{align}
    \bigg|\frac{d}{d B_{0}}\left\{\frac{\Delta PL}{PL}\right\}\bigg|_{B_{0}\Rightarrow B_{0,\text{opt.}}}&=\frac{3\sqrt{3}\mathcal{C}\Delta m_{s}g\mu_{B}}{4\Gamma}\label{eq:Lorentzian_responsivity}\\
    \frac{\Delta PL}{PL}({B_{0,\text{opt.}}})&=\frac{3}{4}\mathcal{C}\label{eq:PL_contrast_Bopt}
\end{align}
The sensitivity then becomes:
\begin{align}
    \eta=\frac{1}{\sqrt{N\times PL({B_{0,\text{opt.}}})}}\frac{4\Gamma}{3\sqrt{3}\mathcal{C}\Delta m_{s}g\mu_{B}}
\end{align}
Finally, using Eq.~\eqref{eq:PL_contrast_Bopt}, the single-defect count rate at the operating point can instead be written in terms of $PL_{off}$ and the Contrast $\mathcal{C}$:
\begin{align}
    PL({B_{0,\text{opt.}}})=PL_{off}\left[1+\frac{3}{4}\mathcal{C}\right]\approx PL_{off}
\end{align}
Thus, for $\mathcal{C}\lesssim1\%$, 
the single-defect count rate at the operating point can simply be replaced with $PL_{off}$, and the sensitivity formula takes the familiar form \cite{RevModPhys.92.015004,PhysRevB.84.195204}:
\begin{align}
    \eta\simeq\frac{4}{3\sqrt{3}}\frac{\Gamma}{\Delta m_{s}g\mu_{B}}\frac{1}{\mathcal{C}\sqrt{R}}
\end{align}
where the total count rate $R=N\times PL_{off}$.

\subsection{Analysis of Measured Responsivities}\label{Appendix:measured_responsivities_fit}
\begin{figure*}
    \centering
    \subfloat[]{\includegraphics[width=\linewidth]{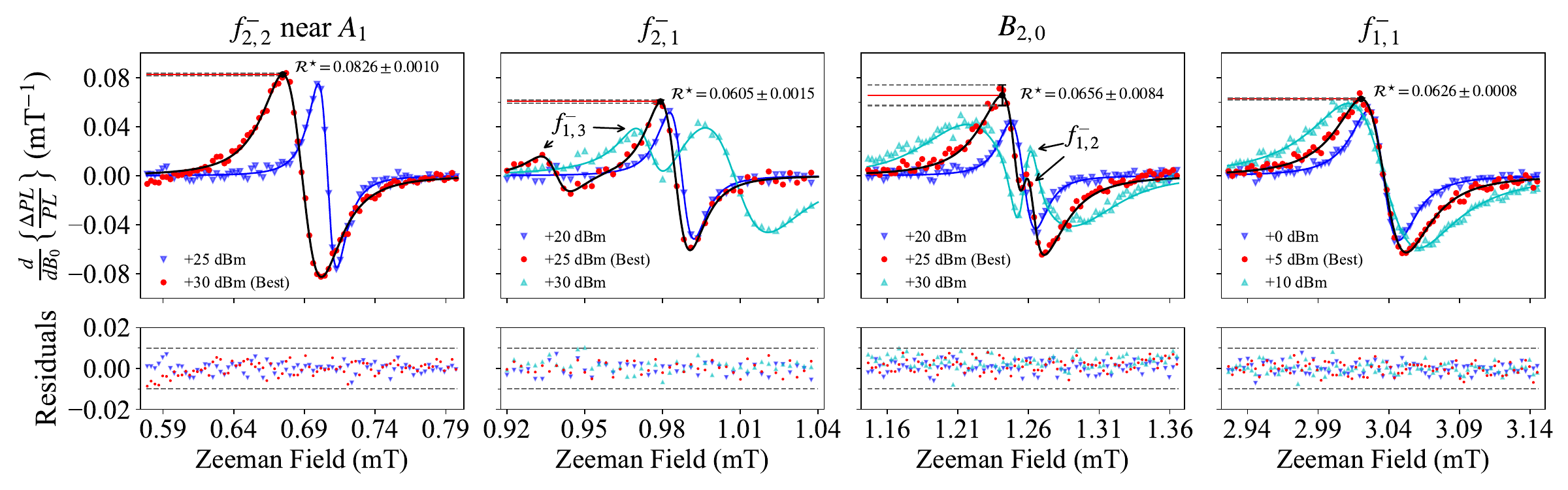}}\\
    \subfloat[]{\includegraphics[width=\linewidth]{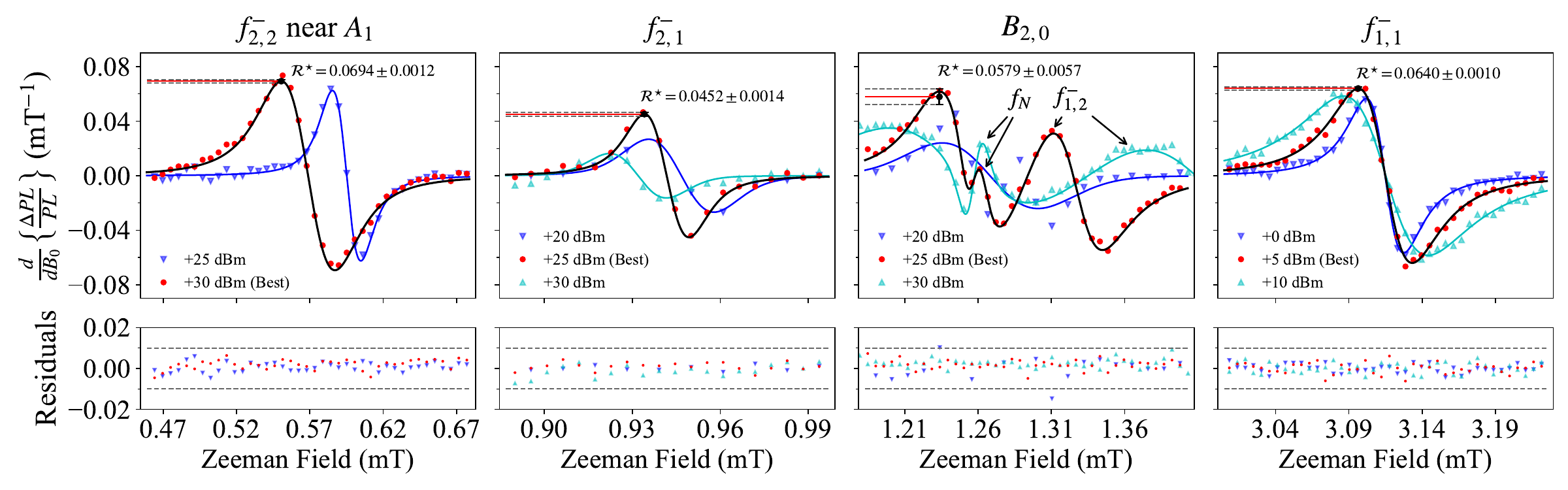}}
    \caption{Zeeman field derivatives of ODMR spectral lines at constant RF drive frequency (a) $f=15$ MHz, and (b) $f=17.2$ MHz. The numerical derivatives of the measured spectra, in fractional Contrast per mT, are shown as scatters with their fits as solid lines. The measurements at the RF powers providing the best responsivity ($\mathcal{R}^{\star}$) are shown using red scatters with solid black fits. Measurements at RF powers 5 dBm less (greater) than the optimum are shown with blue (cyan) scatters, and their corresponding fits with like-colored solid lines. The RF powers of the spectra are also denoted in each plot. The best responsivities extracted from the fitted curves are depicted with a black marker and red horizontal line, and are labeled on the plot by $\mathcal{R}^{\star}$. The black error bars are accompanied by dashed gray horizontal lines. Intruding spectral lines $f_{1,3}^{-}$, $f_{1,2}^{-}$, and $f_{N}$ are labeled when present. The fit residuals are plotted in the bottom panels, with the same color scheme as the top panel, as scatters: best power (red), best power -5 dBm (blue), best power +5 dBm (cyan - if applicable). The horizonal gray, dashed lines at $\pm0.01$ mT$^{-1}$ in the residual panels are guides for the eye.}
    \label{fig:measured_resp_15_17_w_neighbors}
\end{figure*}

Starting with the numerically-computed Zeeman field derivative of the measured ODMR scatter data, we fit the derivative of a Voigt profile in order to extract the responsivity (maximum slope) of each ODMR spectral line at each RF drive power. This approach allows for an accurate estimate of the true responsivities and their standard errors, which would not be accessible from extracting the maximum value of the numerical derivatives. The fitting, responsivity calculations, and error propagation base scripts were written with the assistance of Claude (Anthropic, Opus 5.5) under the direction of the authors who specified the fit model, spectral windows of Zeeman field, error propagation methods, and parameter constraints. We reviewed the scripts line-by-line and verified the outputs with a visual comparison of the data, fits, and residuals in Figs.~\ref{fig:measured_responsivities_best} and \ref{fig:measured_resp_15_17_w_neighbors}. When the Gaussian character of a fitted lineshape was consistent with zero, we also analytically calculated the responsivity and compared with the numerical values in Tables~\ref{tab:measured_Rs_and_Fs}-\ref{tab:fits17} as discussed at the end of this section and shown in Table~\ref{tab:comparing_Rs_w_RLs}.

A Voigt profile arises from the convolution of a Gaussian and Lorentzian function, such as a fundamental Lorentzian ODMR curve averaged by slow Gaussian noise or spatially inhomogeneous fields, and can be expressed as follows:
\begin{align}
    V(B_{0};B_{res},A,\gamma,\sigma)&=\frac{A}{\sqrt{2\pi\sigma^{2}}}Re\left[w(z)\right]\label{eq:Voigt_func}\\
    z&=\frac{B_{0}-B_{res}+i\gamma}{\sqrt{2\sigma^{2}}}
\end{align}
where $w(z)$ is the Faddeeva function, which can be implemented with the Python function \texttt{scipy.special.wofz}, $B_{0}$ is the Zeeman field coordinate, $B_{res}$ is the resonant Zeeman field value, $A$ is an amplitude, $\gamma$ is the half width at half maximum Lorentzian line shape parameter, and $\sigma$ is the standard deviation Gaussian line shape parameter. Taking the magnetic field derivative of the Voigt function in Eq.~\eqref{eq:Voigt_func}, one obtains:
\begin{align}
    \frac{dV}{dB_{0}}\bigg(B_{0};B_{res},A,\gamma,\sigma\bigg)&\equiv\frac{dV}{dz}\frac{dz}{dB_{0}}\notag\\&=\frac{A}{2\sigma^{2}\sqrt{\pi}}Re\left[-2zw(z)+\frac{2i}{\sqrt{\pi}}\right]\label{eq:dVoigt_func}
\end{align}

To extract the responsivity of each spectral line, we first fit the Voigt profile derivative Eq.~\eqref{eq:dVoigt_func} to the numerical magnetic field derivative of the PL contrast scatter data. In general, multiple spectral lines may be measurable within a single spectral window and, to cover this case, we fit the following functional form of the line shape derivative:
\begin{align}
    f(B_{0},\{\vec{B}_{res}\},\{\vec{A}\},\{\vec{\gamma}\},\{\vec{\sigma}\})&=\sum_{k=1}^{K}\left(\frac{dV}{dB_{0}}\right)_{k}
\end{align}
where $\left(\frac{dV}{dB_{0}}\right)_{k}$ is the function in Eq.~\eqref{eq:dVoigt_func} with the parameters $\{B_{res,k},A_{k},\gamma_{k},\sigma_{k}\}$ associated with the $k^{th}$ ODMR spectral line, and $K$ is the number of overlapping spectral lines. Initial parameter estimates of $B_{res}$ and the widths $\gamma$ and $\sigma$ were taken from the measured spectra. The fits were performed by unweighted nonlinear least squares with the Python function \texttt{scipy.optimize.curve\_fit}, and the standard errors of the fit parameters reported in Tables~\ref{tab:fits15} and \ref{tab:fits17} were obtained from the square root of the diagonal of the resulting covariance matrix, scaled by the residual variance of each fit.

The responsivity $\mathcal{R}$ of each ODMR spectral line was calculated by numerically maximizing the fitted derivative curves with respect to $B_{0}$, and the standard errors were obtained by linear error propagation of the covariance matrix of the best-fit parameters. For each spectral feature, the RF-power-optimized responsivity $\mathcal{R}^{\star}$ was taken to be the largest $\mathcal{R}$ of the measured RF powers. Finally, as the
DQ and SQ responsivities were extracted from independent fits, the standard error of the DQ-SQ responsivity enhancement factor $\mathcal{F}^{\star}$ in Eq.~\eqref{eq:Fstar_enhancements} follows from propagating the uncorrelated errors of
$\mathcal{R}^{\star}_{2,i}$ and $\mathcal{R}^{\star}_{1,1}$:
\begin{align}
    \sigma_{\mathcal{F}^{\star}_{(2,i)}} =
    \frac{\mathcal{R}^{\star}_{2,i}}{\mathcal{R}^{\star}_{1,1}}
    \sqrt{\left(\frac{\sigma_{\mathcal{R}^{\star}_{2,i}}}{\mathcal{R}^{\star}_{2,i}}\right)^{2}
    + \left(\frac{\sigma_{\mathcal{R}^{\star}_{1,1}}}{\mathcal{R}^{\star}_{1,1}}\right)^{2}}
\end{align}
where $\sigma_{\mathcal{R}^{\star}_{2,i}}$, $\sigma_{\mathcal{R}^{\star}_{1,1}}$, and $\sigma_{\mathcal{F}^{\star}_{(2,i)}}$ are the respective standard errors of $\mathcal{R}^{\star}_{2,i}$, $\mathcal{R}^{\star}_{1,1}$, and $\mathcal{F}^{\star}_{(2,i)}$.

Figure~\ref{fig:measured_resp_15_17_w_neighbors} shows the measured ODMR spectral line derivatives, fits, and fit residuals for the RF powers yielding the best responsivities, and at  $\pm5$ dBm RF power relative to the best power (where applicable). The measurements at 15 and 17.2 MHz RF drive frequency are shown in Fig.~\ref{fig:measured_resp_15_17_w_neighbors}(a) and (b), respectively. The best-fit parameters to the 15 and 17.2 MHz measurements at the RF drive powers shown in Fig.~\ref{fig:measured_resp_15_17_w_neighbors} are listed in Tables~\ref{tab:fits15} and \ref{tab:fits17}, respectively.

\begin{table*}[htbp]
    \centering
    \renewcommand{\arraystretch}{1.5}   
    \setlength{\tabcolsep}{9.38pt}        
    \begin{tabular}{|| c | c | S[table-format=-2.0] | P | P | P | P | P ||}   
        \hline
        Frequency & Feature & {Power (dBm)} & \multicolumn{2}{c|}{$A$ (nT)} & \multicolumn{2}{c|}{$B_{res}$ (mT)} & \multicolumn{2}{c|}{$\gamma$ ($\mu$T)} & \multicolumn{2}{c|}{$\sigma$ ($\mu$T)} & \multicolumn{2}{c||}{$\mathcal{R}$ (\%/mT)} \\
        \hline
        \multirow{15}{*}{15 MHz} & \multirow{2}{*}{$f_{2,2}^{-}$} & 25  & 46.4 & 1.9 & 0.7063 & 0.0001 & 11.3 & 0.5 & \multicolumn{2}{c|}{--} & 7.50 & 0.12 \\
        \cline{3-13}
                                 &                                & 30 & 200 & 7    & 0.6883 & 0.0001 & 21.5 & 0.9 & 4.2 & 1.2 & \textbf{8.26} & \textbf{0.10} \\
        \cline{2-13}
                                 & \multirow{3}{*}{$f_{2,1}^{-}$} & 20  & 14.6 & 1.3 & 0.9875 & 0.0001 & 7.3 & 0.8  & 1.5 & 1.0 & 5.16 & 0.16 \\
        \cline{3-13}
                                 &                                & 25  & 25.7 & 1.9 & 0.9850 & 0.0001 & 9.1 & 0.8  & 1.7 & 1.1 & \textbf{6.05} & \textbf{0.15} \\
        \cline{3-13}
                                 &                                & 30 & 108 & 10   & 1.0080 & 0.0003 & 22.2 & 2.2 & \multicolumn{2}{c|}{--} & 4.53 & 0.14 \\
        \cline{2-13}
                                 & \multirow{2}{*}{$f_{1,3}^{-}$} & 25  & 7.1 & 1.5  & 0.9389 & 0.0005   & 10.0 & 1.1 & \multicolumn{2}{c|}{--} & 1.47 & 0.15 \\
        \cline{3-13}
                                 &                                & 30 & 13.2 & 2.0 & 0.9752 & 0.0004   & 10.8 & 1.1 & \multicolumn{2}{c|}{--} & 2.35 & 0.16 \\
        \cline{2-13}
                                 & \multirow{3}{*}{$B_{2,0}$}     & 20  & 38.4 & 2.9 & 1.2562 & 0.0002 & 12.3 & 1.2 & 3.8 & 1.2 & 4.34 & 0.11 \\
        \cline{3-13}
                                 &                                & 25  & 192 & 14   & 1.2558 & 0.0003 & 24.5 & 1.7 & \multicolumn{2}{c|}{--} & \textbf{6.56} & \textbf{0.84} \\
        \cline{3-13}
                                 &                                & 30 & 400 & 50   & 1.2531 & 0.0006   & 28.7 & 8.5     & 26 & 5 & 4.23 & 0.16 \\
        \cline{2-13}
                                 & \multirow{2}{*}{$f_{1,2}^{-}$} & 25  & -2 & 5     & 1.2567 & 0.0003 & \multicolumn{2}{c|}{--} & 4.4 & 2.6 & 3.07 & 0.97 \\
        \cline{3-13}
                                 &                                & 30 & -10 & 4    & 1.2569 & 0.0003 & 5.9 & 3.4  & 3.5 & 1.9 & 3.68 & 0.23 \\
        \cline{2-13}
                                 & \multirow{3}{*}{$f_{1,1}^{-}$} & 0 & 91.9 & 2.8 & 3.0361 & 0.0002 & 19.0 & 0.3 & \multicolumn{2}{c|}{--} & 5.27 & 0.09 \\
        \cline{3-13}
                                 &                                & 5 & 230 & 5    & 3.0364 & 0.0002 & 27.6 & 0.4 & \multicolumn{2}{c|}{--} & \textbf{6.26} & \textbf{0.08} \\
        \cline{3-13}
                                 &                                & 10 & 531 & 8    & 3.0363 & 0.0002 & 43.2 & 0.4 & \multicolumn{2}{c|}{--} & 5.89 & 0.06 \\
        \hline
    \end{tabular}
    \caption{Fit parameters of the $f=15$ MHz ODMR spectral line derivatives corresponding to the fits in \ref{fig:measured_resp_15_17_w_neighbors}(a). A dash (--) marks a width consistent with zero. The $\mathcal{R}^{\star}$ value for each spectral window is indicated with bold text.}
    \label{tab:fits15}
\end{table*}

\begin{table*}[htbp]
    \centering
    \renewcommand{\arraystretch}{1.5}   
    \setlength{\tabcolsep}{8.51pt}        
    \begin{tabular}{|| c | c | S[table-format=-2.0] | P | P | P | P | P ||}   
        \hline
        Frequency & Feature & {Power (dBm)} & \multicolumn{2}{c|}{$A$ (nT)} & \multicolumn{2}{c|}{$B_{res}$ (mT)} & \multicolumn{2}{c|}{$\gamma$ ($\mu$T)} & \multicolumn{2}{c|}{$\sigma$ ($\mu$T)} & \multicolumn{2}{c||}{$\mathcal{R}$ (\%/mT)} \\
        \hline
        \multirow{16}{*}{17.2 MHz} & \multirow{2}{*}{$f_{2,2}^{-}$} & 25 & 62.1 & 3.9 & 0.5951 & 0.0002 & 12.6 & 1.1 & 4.8 & 0.9 & 6.25 & 0.13 \\
        \cline{3-13}
         &  & 30 & 239 & 13 & 0.5688 & 0.0003 & 23.0 & 1.9 & 9.5 & 1.5 & \textbf{6.94} & \textbf{0.12} \\
        \cline{2-13}
         & \multirow{3}{*}{$f_{2,1}^{-}$} & 20 & 18.8 & 1.5 & 0.9465 & 0.0001 & 7.2 & 1.0 & 4.6 & 0.7 & 4.29 & 0.10 \\
        \cline{3-13}
         &  & 25 & 24.0 & 2.5 & 0.9417 & 0.0002 & 8.4 & 1.4 & 4.5 & 1.0 & \textbf{4.52} & \textbf{0.14} \\
        \cline{3-13}
         &  & 30 & 7.7 & 3.8 & 0.9319 & 0.0008 & \multicolumn{2}{c|}{--} & 8.8 & 3.5 & 1.63 & 0.19 \\
        \cline{2-13}
         & \multirow{3}{*}{$B_{2,0}$} & 20 & 58.6 & 6.6 & 1.2556 & 0.0003 & 11.5 & 2.5 & 8.0 & 1.5 & 4.91 & 0.15 \\
        \cline{3-13}
         &  & 25 & 256 & 30 & 1.2544 & 0.0005 & 26.1 & 4.2 & 10.8 & 4.3 & \textbf{5.79} & \textbf{0.57} \\
        \cline{3-13}
         &  & 30 & 347 & 91 & 1.2485 & 0.0016 & \multicolumn{2}{c|}{--} & 49.3 & 9.6 & 3.21 & 0.15 \\
        \cline{2-13}
         & \multirow{2}{*}{$f_{N}$} & 25 & -5 & 8 & 1.2571 & 0.0005 & \multicolumn{2}{c|}{--} & 4.7 & 3.9 & 2.57 & 0.51 \\
        \cline{3-13}
         &  & 30 & -9.9 & 4.7 & 1.2573 & 0.0005 & 5.4 & 5.1 & 4.6 & 2.6 & 3.14 & 0.30 \\
        \cline{2-13}
         & \multirow{3}{*}{$f_{1,2}^{-}$} & 20 & 47.4 & 6.4 & 1.2950 & 0.0004 & 16.5 & 2.7 & \multicolumn{2}{c|}{--} & 3.41 & 0.17 \\
        \cline{3-13}
         &  & 25 & 237 & 21 & 1.3271 & 0.0005 & 31.3 & 3.1 & \multicolumn{2}{c|}{--} & 4.94 & 0.15 \\
        \cline{3-13}
         &  & 30 & 753 & 140 & 1.4099 & 0.0022 & 77.7 & 16.5 & \multicolumn{2}{c|}{--} & 2.57 & 0.16 \\
        \cline{2-13}
         & \multirow{3}{*}{$f_{1,1}^{-}$} & 0 & 125 & 6 & 3.1147 & 0.0002 & 21.0 & 1.1 & \multicolumn{2}{c|}{--} & 5.67 & 0.10 \\
        \cline{3-13}
         &  & 5 & 308 & 14 & 3.1148 & 0.0002 & 31.2 & 1.6 & \multicolumn{2}{c|}{--} & \textbf{6.40} & \textbf{0.10} \\
        \cline{3-13}
         &  & 10 & 678 & 32 & 3.1151 & 0.0003 & 48.3 & 2.6 & \multicolumn{2}{c|}{--} & 5.85 & 0.08 \\
        \hline
    \end{tabular}
    \caption{Fit parameters of the $f=17.2$ MHz ODMR spectral line derivatives corresponding to the fits in \ref{fig:measured_resp_15_17_w_neighbors}(b). A dash (--) marks a width consistent with zero. The $\mathcal{R}^{\star}$ value for each spectral window is indicated with bold text.}
    \label{tab:fits17}
\end{table*}

Finally, we verify the fitting methodology by comparing the responsivities calculated from the fitted ODMR lineshape derivatives with negligible Gaussian character against the analytical formula from Eq.~\eqref{eq:Lorentzian_responsivity}. A qualitative evaluation can also be found from visually inspecting the agreement between the data, fits, and calculated $\mathcal{R}^{\star}$ values in Figs.~\ref{fig:measured_responsivities_best} and \ref{fig:measured_resp_15_17_w_neighbors}. Taking the limit of $\sigma\rightarrow0$ in Eq.~\eqref{eq:Voigt_func}, one obtains a Lorentzian function of the form:
\begin{align}
    \lim_{\sigma\rightarrow0}V(B_{0})\equiv L(B_{0})=A\frac{\gamma}{(B_{0}-B_{res})^{2}+\gamma^{2}}\label{eq:Lorentzian_limit_Voigt}
\end{align}
Comparing Eq.~\eqref{eq:Lorentzian_limit_Voigt} with Eq.~\eqref{eq:dPL_Lorentzian}, one can write the analytic responsivity formula from Eq.~\eqref{eq:Lorentzian_responsivity} in terms of the fitted quantities $A$ and $\gamma$; one obtains:
\begin{align}
    \mathcal{R}_{L}=\frac{3\sqrt{3}A}{8\pi\gamma^{2}}\label{eq:analytic_RL}
\end{align}
The comparison of $\mathcal{R}_{L}$ and $\mathcal{R}$ for the fitted spectral line derivatives at 15 MHz with $\sigma\approx0$ are listed in Table~\ref{tab:comparing_Rs_w_RLs}, displaying a reasonably good agreement. The 15 MHz measurements were chosen for verification over the 17.2 MHz measurements because of the smaller Zeeman field step size (1.37 $\mu$T versus 2.73 $\mu$T), which allows for greater accuracy of the fitted parameters.
\begin{table}[htbp]
    \centering
    \renewcommand{\arraystretch}{1.6}   
    \setlength{\tabcolsep}{3.16pt}        
    \begin{tabular}{|| c | c | S[table-format=-2.0] | c | c ||}   
        \hline
        $f$ (MHz) & Line & {Power (dBm)} &  {$\mathcal{R}_{L}$ (\%/mT)} & {$\mathcal{R}$ (\%/mT)} \\
        \hline
        \multirow{8}{*}{15}  & $f_{2,2}^{-}$ & 25 &  7.51 & 7.50 \\
        \cline{2-5}
                                 & $f_{2,1}^{-}$ & 30 & 4.53 & 4.53 \\
        \cline{2-5}
                                 & $f_{1,3}^{-}$ & 25  & 1.47 & 1.47 \\
        \cline{2-5}
                                 & $f_{1,3}^{-}$ & 30 & 2.34 & 2.35 \\
        \cline{2-5}
                                 & $B_{2,0}$     & 25  & 6.61 & 6.56 \\
        \cline{2-5}
                                 & $f_{1,1}^{-}$ & 0 & 5.26 & 5.27 \\
        \cline{2-5}
                                 & $f_{1,1}^{-}$ & 5 & 6.24 & 6.26 \\
        \cline{2-5}
                                 & $f_{1,1}^{-}$ & 10 & 5.88 & 5.89\\
        \hline
    \end{tabular}
    \caption{Comparison of the analytical responsivities $\mathcal{R}_{L}$ of the ODMR spectral line derivatives at 15 MHz with $\sigma\approx0$ (those with a `--' in the $\sigma$ column in Table~\ref{tab:fits15}), using Eq.~\eqref{eq:analytic_RL} and the corresponding fitted $A$ and $\gamma$ parameters, with the numerically-computed responsivities $\mathcal{R}$. Both quantities are in units of (\%/mT).}
    \label{tab:comparing_Rs_w_RLs}
\end{table}

\clearpage


\begin{thebibliography}{95}%
\makeatletter
\providecommand \@ifxundefined [1]{%
 \@ifx{#1\undefined}
}%
\providecommand \@ifnum [1]{%
 \ifnum #1\expandafter \@firstoftwo
 \else \expandafter \@secondoftwo
 \fi
}%
\providecommand \@ifx [1]{%
 \ifx #1\expandafter \@firstoftwo
 \else \expandafter \@secondoftwo
 \fi
}%
\providecommand \natexlab [1]{#1}%
\providecommand \enquote  [1]{``#1''}%
\providecommand \bibnamefont  [1]{#1}%
\providecommand \bibfnamefont [1]{#1}%
\providecommand \citenamefont [1]{#1}%
\providecommand \href@noop [0]{\@secondoftwo}%
\providecommand \href [0]{\begingroup \@sanitize@url \@href}%
\providecommand \@href[1]{\@@startlink{#1}\@@href}%
\providecommand \@@href[1]{\endgroup#1\@@endlink}%
\providecommand \@sanitize@url [0]{\catcode `\\12\catcode `\$12\catcode
  `\&12\catcode `\#12\catcode `\^12\catcode `\_12\catcode `\%12\relax}%
\providecommand \@@startlink[1]{}%
\providecommand \@@endlink[0]{}%
\providecommand \url  [0]{\begingroup\@sanitize@url \@url }%
\providecommand \@url [1]{\endgroup\@href {#1}{\urlprefix }}%
\providecommand \urlprefix  [0]{URL }%
\providecommand \Eprint [0]{\href }%
\providecommand \doibase [0]{https://doi.org/}%
\providecommand \selectlanguage [0]{\@gobble}%
\providecommand \bibinfo  [0]{\@secondoftwo}%
\providecommand \bibfield  [0]{\@secondoftwo}%
\providecommand \translation [1]{[#1]}%
\providecommand \BibitemOpen [0]{}%
\providecommand \bibitemStop [0]{}%
\providecommand \bibitemNoStop [0]{.\EOS\space}%
\providecommand \EOS [0]{\spacefactor3000\relax}%
\providecommand \BibitemShut  [1]{\csname bibitem#1\endcsname}%
\let\auto@bib@innerbib\@empty
\bibitem [{\citenamefont {Awschalom}\ \emph {et~al.}(2018)\citenamefont
  {Awschalom}, \citenamefont {Hanson}, \citenamefont {Wrachtrup},\ and\
  \citenamefont {Zhou}}]{Awschalom2018}%
  \BibitemOpen
  \bibfield  {author} {\bibinfo {author} {\bibfnamefont {D.~D.}\ \bibnamefont
  {Awschalom}}, \bibinfo {author} {\bibfnamefont {R.}~\bibnamefont {Hanson}},
  \bibinfo {author} {\bibfnamefont {J.}~\bibnamefont {Wrachtrup}},\ and\
  \bibinfo {author} {\bibfnamefont {B.~B.}\ \bibnamefont {Zhou}},\ }\bibfield
  {title} {\bibinfo {title} {Quantum technologies with optically interfaced
  solid-state spins},\ }\href {https://doi.org/10.1038/s41566-018-0232-2}
  {\bibfield  {journal} {\bibinfo  {journal} {Nature Photonics}\ }\textbf
  {\bibinfo {volume} {12}},\ \bibinfo {pages} {516} (\bibinfo {year}
  {2018})}\BibitemShut {NoStop}%
\bibitem [{\citenamefont {Bayliss}\ \emph {et~al.}(2020)\citenamefont
  {Bayliss}, \citenamefont {Laorenza}, \citenamefont {Mintun}, \citenamefont
  {Kovos}, \citenamefont {Freedman},\ and\ \citenamefont
  {Awschalom}}]{doi:10.1126/science.abb9352}%
  \BibitemOpen
  \bibfield  {author} {\bibinfo {author} {\bibfnamefont {S.~L.}\ \bibnamefont
  {Bayliss}}, \bibinfo {author} {\bibfnamefont {D.~W.}\ \bibnamefont
  {Laorenza}}, \bibinfo {author} {\bibfnamefont {P.~J.}\ \bibnamefont
  {Mintun}}, \bibinfo {author} {\bibfnamefont {B.~D.}\ \bibnamefont {Kovos}},
  \bibinfo {author} {\bibfnamefont {D.~E.}\ \bibnamefont {Freedman}},\ and\
  \bibinfo {author} {\bibfnamefont {D.~D.}\ \bibnamefont {Awschalom}},\
  }\bibfield  {title} {\bibinfo {title} {Optically addressable molecular spins
  for quantum information processing},\ }\href
  {https://doi.org/10.1126/science.abb9352} {\bibfield  {journal} {\bibinfo
  {journal} {Science}\ }\textbf {\bibinfo {volume} {370}},\ \bibinfo {pages}
  {1309} (\bibinfo {year} {2020})}\BibitemShut {NoStop}%
\bibitem [{\citenamefont {Wolfowicz}\ \emph {et~al.}(2021)\citenamefont
  {Wolfowicz}, \citenamefont {Heremans}, \citenamefont {Anderson},
  \citenamefont {Kanai}, \citenamefont {Seo}, \citenamefont {Gali},
  \citenamefont {Galli},\ and\ \citenamefont {Awschalom}}]{Wolfowicz2021}%
  \BibitemOpen
  \bibfield  {author} {\bibinfo {author} {\bibfnamefont {G.}~\bibnamefont
  {Wolfowicz}}, \bibinfo {author} {\bibfnamefont {F.~J.}\ \bibnamefont
  {Heremans}}, \bibinfo {author} {\bibfnamefont {C.~P.}\ \bibnamefont
  {Anderson}}, \bibinfo {author} {\bibfnamefont {S.}~\bibnamefont {Kanai}},
  \bibinfo {author} {\bibfnamefont {H.}~\bibnamefont {Seo}}, \bibinfo {author}
  {\bibfnamefont {A.}~\bibnamefont {Gali}}, \bibinfo {author} {\bibfnamefont
  {G.}~\bibnamefont {Galli}},\ and\ \bibinfo {author} {\bibfnamefont {D.~D.}\
  \bibnamefont {Awschalom}},\ }\bibfield  {title} {\bibinfo {title} {Quantum
  guidelines for solid-state spin defects},\ }\href
  {https://doi.org/10.1038/s41578-021-00306-y} {\bibfield  {journal} {\bibinfo
  {journal} {Nature Reviews Materials}\ }\textbf {\bibinfo {volume} {6}},\
  \bibinfo {pages} {906} (\bibinfo {year} {2021})}\BibitemShut {NoStop}%
\bibitem [{\citenamefont {Feder}\ \emph {et~al.}(2025)\citenamefont {Feder},
  \citenamefont {Soloway}, \citenamefont {Verma}, \citenamefont {Geng},
  \citenamefont {Wang}, \citenamefont {Kifle}, \citenamefont {Riendeau},
  \citenamefont {Tsaturyan}, \citenamefont {Weiss}, \citenamefont {Xie},
  \citenamefont {Huang}, \citenamefont {Esser-Kahn}, \citenamefont {Gagliardi},
  \citenamefont {Awschalom},\ and\ \citenamefont {Maurer}}]{Feder2025}%
  \BibitemOpen
  \bibfield  {author} {\bibinfo {author} {\bibfnamefont {J.~S.}\ \bibnamefont
  {Feder}}, \bibinfo {author} {\bibfnamefont {B.~S.}\ \bibnamefont {Soloway}},
  \bibinfo {author} {\bibfnamefont {S.}~\bibnamefont {Verma}}, \bibinfo
  {author} {\bibfnamefont {Z.~Z.}\ \bibnamefont {Geng}}, \bibinfo {author}
  {\bibfnamefont {S.}~\bibnamefont {Wang}}, \bibinfo {author} {\bibfnamefont
  {B.~B.}\ \bibnamefont {Kifle}}, \bibinfo {author} {\bibfnamefont {E.~G.}\
  \bibnamefont {Riendeau}}, \bibinfo {author} {\bibfnamefont {Y.}~\bibnamefont
  {Tsaturyan}}, \bibinfo {author} {\bibfnamefont {L.~R.}\ \bibnamefont
  {Weiss}}, \bibinfo {author} {\bibfnamefont {M.}~\bibnamefont {Xie}}, \bibinfo
  {author} {\bibfnamefont {J.}~\bibnamefont {Huang}}, \bibinfo {author}
  {\bibfnamefont {A.}~\bibnamefont {Esser-Kahn}}, \bibinfo {author}
  {\bibfnamefont {L.}~\bibnamefont {Gagliardi}}, \bibinfo {author}
  {\bibfnamefont {D.~D.}\ \bibnamefont {Awschalom}},\ and\ \bibinfo {author}
  {\bibfnamefont {P.~C.}\ \bibnamefont {Maurer}},\ }\bibfield  {title}
  {\bibinfo {title} {A fluorescent-protein spin qubit},\ }\href
  {https://doi.org/10.1038/s41586-025-09417-w} {\bibfield  {journal} {\bibinfo
  {journal} {Nature}\ }\textbf {\bibinfo {volume} {645}},\ \bibinfo {pages}
  {73} (\bibinfo {year} {2025})}\BibitemShut {NoStop}%
\bibitem [{\citenamefont {Galli}\ \emph {et~al.}(2026)\citenamefont {Galli},
  \citenamefont {Castillo}, \citenamefont {Chattaraj}, \citenamefont {Chen},
  \citenamefont {Govoni}, \citenamefont {Jin}, \citenamefont {Nagura},
  \citenamefont {Poteshman}, \citenamefont {Somjit}, \citenamefont {Toriyama},
  \citenamefont {Yu},\ and\ \citenamefont {Zhang}}]{10.1021/acs.jctc.6c00670}%
  \BibitemOpen
  \bibfield  {author} {\bibinfo {author} {\bibfnamefont {G.}~\bibnamefont
  {Galli}}, \bibinfo {author} {\bibfnamefont {A.}~\bibnamefont {Castillo}},
  \bibinfo {author} {\bibfnamefont {S.}~\bibnamefont {Chattaraj}}, \bibinfo
  {author} {\bibfnamefont {S.}~\bibnamefont {Chen}}, \bibinfo {author}
  {\bibfnamefont {M.}~\bibnamefont {Govoni}}, \bibinfo {author} {\bibfnamefont
  {Y.}~\bibnamefont {Jin}}, \bibinfo {author} {\bibfnamefont {J.}~\bibnamefont
  {Nagura}}, \bibinfo {author} {\bibfnamefont {A.~N.}\ \bibnamefont
  {Poteshman}}, \bibinfo {author} {\bibfnamefont {V.}~\bibnamefont {Somjit}},
  \bibinfo {author} {\bibfnamefont {M.~Y.}\ \bibnamefont {Toriyama}}, \bibinfo
  {author} {\bibfnamefont {V.~W.-z.}\ \bibnamefont {Yu}},\ and\ \bibinfo
  {author} {\bibfnamefont {C.}~\bibnamefont {Zhang}},\ }\bibfield  {title}
  {\bibinfo {title} {Strategies to predict and design spin defects for quantum
  technologies},\ }\href {https://doi.org/10.1021/acs.jctc.6c00670} {\bibfield
  {journal} {\bibinfo  {journal} {Journal of Chemical Theory and Computation}\
  }\textbf {\bibinfo {volume} {22}},\ \bibinfo {pages} {7481} (\bibinfo {year}
  {2026})}\BibitemShut {NoStop}%
\bibitem [{\citenamefont {Roggors}\ \emph {et~al.}(2026)\citenamefont
  {Roggors}, \citenamefont {Unden}, \citenamefont {Aubele}, \citenamefont
  {Mentzel}, \citenamefont {Bayer}, \citenamefont {Salhov}, \citenamefont
  {Scharpf}, \citenamefont {Plenio}, \citenamefont {Retzker}, \citenamefont
  {Jelezko}, \citenamefont {Eichhorn}, \citenamefont {Schaub}, \citenamefont
  {Pfender}, \citenamefont {Neumann},\ and\ \citenamefont
  {Schwartz}}]{Roggors2026}%
  \BibitemOpen
  \bibfield  {author} {\bibinfo {author} {\bibfnamefont {S.}~\bibnamefont
  {Roggors}}, \bibinfo {author} {\bibfnamefont {T.}~\bibnamefont {Unden}},
  \bibinfo {author} {\bibfnamefont {A.}~\bibnamefont {Aubele}}, \bibinfo
  {author} {\bibfnamefont {P.}~\bibnamefont {Mentzel}}, \bibinfo {author}
  {\bibfnamefont {G.}~\bibnamefont {Bayer}}, \bibinfo {author} {\bibfnamefont
  {A.}~\bibnamefont {Salhov}}, \bibinfo {author} {\bibfnamefont
  {J.}~\bibnamefont {Scharpf}}, \bibinfo {author} {\bibfnamefont {M.~B.}\
  \bibnamefont {Plenio}}, \bibinfo {author} {\bibfnamefont {A.}~\bibnamefont
  {Retzker}}, \bibinfo {author} {\bibfnamefont {F.}~\bibnamefont {Jelezko}},
  \bibinfo {author} {\bibfnamefont {T.~R.}\ \bibnamefont {Eichhorn}}, \bibinfo
  {author} {\bibfnamefont {T.~A.}\ \bibnamefont {Schaub}}, \bibinfo {author}
  {\bibfnamefont {M.}~\bibnamefont {Pfender}}, \bibinfo {author} {\bibfnamefont
  {P.}~\bibnamefont {Neumann}},\ and\ \bibinfo {author} {\bibfnamefont
  {I.}~\bibnamefont {Schwartz}},\ }\bibfield  {title} {\bibinfo {title} {A
  single-molecule spin--photon interface},\ }\href
  {https://doi.org/10.1038/s41586-026-11147-6} {\bibfield  {journal} {\bibinfo
  {journal} {Nature}\ }\textbf {\bibinfo {volume} {658}},\ \bibinfo {pages}
  {1153} (\bibinfo {year} {2026})}\BibitemShut {NoStop}%
\bibitem [{\citenamefont {Wolf}\ \emph {et~al.}(2015)\citenamefont {Wolf},
  \citenamefont {Neumann}, \citenamefont {Nakamura}, \citenamefont {Sumiya},
  \citenamefont {Ohshima}, \citenamefont {Isoya},\ and\ \citenamefont
  {Wrachtrup}}]{PhysRevX.5.041001}%
  \BibitemOpen
  \bibfield  {author} {\bibinfo {author} {\bibfnamefont {T.}~\bibnamefont
  {Wolf}}, \bibinfo {author} {\bibfnamefont {P.}~\bibnamefont {Neumann}},
  \bibinfo {author} {\bibfnamefont {K.}~\bibnamefont {Nakamura}}, \bibinfo
  {author} {\bibfnamefont {H.}~\bibnamefont {Sumiya}}, \bibinfo {author}
  {\bibfnamefont {T.}~\bibnamefont {Ohshima}}, \bibinfo {author} {\bibfnamefont
  {J.}~\bibnamefont {Isoya}},\ and\ \bibinfo {author} {\bibfnamefont
  {J.}~\bibnamefont {Wrachtrup}},\ }\bibfield  {title} {\bibinfo {title}
  {Subpicotesla diamond magnetometry},\ }\href
  {https://doi.org/10.1103/PhysRevX.5.041001} {\bibfield  {journal} {\bibinfo
  {journal} {Phys. Rev. X}\ }\textbf {\bibinfo {volume} {5}},\ \bibinfo {pages}
  {041001} (\bibinfo {year} {2015})}\BibitemShut {NoStop}%
\bibitem [{\citenamefont {Barry}\ \emph {et~al.}(2020)\citenamefont {Barry},
  \citenamefont {Schloss}, \citenamefont {Bauch}, \citenamefont {Turner},
  \citenamefont {Hart}, \citenamefont {Pham},\ and\ \citenamefont
  {Walsworth}}]{RevModPhys.92.015004}%
  \BibitemOpen
  \bibfield  {author} {\bibinfo {author} {\bibfnamefont {J.~F.}\ \bibnamefont
  {Barry}}, \bibinfo {author} {\bibfnamefont {J.~M.}\ \bibnamefont {Schloss}},
  \bibinfo {author} {\bibfnamefont {E.}~\bibnamefont {Bauch}}, \bibinfo
  {author} {\bibfnamefont {M.~J.}\ \bibnamefont {Turner}}, \bibinfo {author}
  {\bibfnamefont {C.~A.}\ \bibnamefont {Hart}}, \bibinfo {author}
  {\bibfnamefont {L.~M.}\ \bibnamefont {Pham}},\ and\ \bibinfo {author}
  {\bibfnamefont {R.~L.}\ \bibnamefont {Walsworth}},\ }\bibfield  {title}
  {\bibinfo {title} {Sensitivity optimization for {NV}-diamond magnetometry},\
  }\href {https://doi.org/10.1103/RevModPhys.92.015004} {\bibfield  {journal}
  {\bibinfo  {journal} {Rev. Mod. Phys.}\ }\textbf {\bibinfo {volume} {92}},\
  \bibinfo {pages} {015004} (\bibinfo {year} {2020})}\BibitemShut {NoStop}%
\bibitem [{\citenamefont {Fang}\ \emph {et~al.}(2024)\citenamefont {Fang},
  \citenamefont {Wang}, \citenamefont {Marie},\ and\ \citenamefont
  {Sun}}]{Fang2024}%
  \BibitemOpen
  \bibfield  {author} {\bibinfo {author} {\bibfnamefont {H.-H.}\ \bibnamefont
  {Fang}}, \bibinfo {author} {\bibfnamefont {X.-J.}\ \bibnamefont {Wang}},
  \bibinfo {author} {\bibfnamefont {X.}~\bibnamefont {Marie}},\ and\ \bibinfo
  {author} {\bibfnamefont {H.-B.}\ \bibnamefont {Sun}},\ }\bibfield  {title}
  {\bibinfo {title} {Quantum sensing with optically accessible spin defects in
  van der {W}aals layered materials},\ }\href
  {https://doi.org/10.1038/s41377-024-01630-y} {\bibfield  {journal} {\bibinfo
  {journal} {Light: Science \& Applications}\ }\textbf {\bibinfo {volume}
  {13}},\ \bibinfo {pages} {303} (\bibinfo {year} {2024})}\BibitemShut
  {NoStop}%
\bibitem [{\citenamefont {Roberts}\ \emph {et~al.}(2025)\citenamefont
  {Roberts}, \citenamefont {Abudayyeh}, \citenamefont {Li},\ and\ \citenamefont
  {Li}}]{10.1021/acsnano.5c00802}%
  \BibitemOpen
  \bibfield  {author} {\bibinfo {author} {\bibfnamefont {H.}~\bibnamefont
  {Roberts}}, \bibinfo {author} {\bibfnamefont {H.}~\bibnamefont {Abudayyeh}},
  \bibinfo {author} {\bibfnamefont {X.}~\bibnamefont {Li}},\ and\ \bibinfo
  {author} {\bibfnamefont {X.}~\bibnamefont {Li}},\ }\bibfield  {title}
  {\bibinfo {title} {Quantum sensing with spin defects beyond diamond},\ }\href
  {https://doi.org/10.1021/acsnano.5c00802} {\bibfield  {journal} {\bibinfo
  {journal} {ACS Nano}\ }\textbf {\bibinfo {volume} {19}},\ \bibinfo {pages}
  {22528} (\bibinfo {year} {2025})}\BibitemShut {NoStop}%
\bibitem [{\citenamefont {Neumann}\ \emph {et~al.}(2008)\citenamefont
  {Neumann}, \citenamefont {Mizuochi}, \citenamefont {Rempp}, \citenamefont
  {Hemmer}, \citenamefont {Watanabe}, \citenamefont {Yamasaki}, \citenamefont
  {Jacques}, \citenamefont {Gaebel}, \citenamefont {Jelezko},\ and\
  \citenamefont {Wrachtrup}}]{doi:10.1126/science.1157233}%
  \BibitemOpen
  \bibfield  {author} {\bibinfo {author} {\bibfnamefont {P.}~\bibnamefont
  {Neumann}}, \bibinfo {author} {\bibfnamefont {N.}~\bibnamefont {Mizuochi}},
  \bibinfo {author} {\bibfnamefont {F.}~\bibnamefont {Rempp}}, \bibinfo
  {author} {\bibfnamefont {P.}~\bibnamefont {Hemmer}}, \bibinfo {author}
  {\bibfnamefont {H.}~\bibnamefont {Watanabe}}, \bibinfo {author}
  {\bibfnamefont {S.}~\bibnamefont {Yamasaki}}, \bibinfo {author}
  {\bibfnamefont {V.}~\bibnamefont {Jacques}}, \bibinfo {author} {\bibfnamefont
  {T.}~\bibnamefont {Gaebel}}, \bibinfo {author} {\bibfnamefont
  {F.}~\bibnamefont {Jelezko}},\ and\ \bibinfo {author} {\bibfnamefont
  {J.}~\bibnamefont {Wrachtrup}},\ }\bibfield  {title} {\bibinfo {title}
  {Multipartite entanglement among single spins in diamond},\ }\href
  {https://doi.org/10.1126/science.1157233} {\bibfield  {journal} {\bibinfo
  {journal} {Science}\ }\textbf {\bibinfo {volume} {320}},\ \bibinfo {pages}
  {1326} (\bibinfo {year} {2008})}\BibitemShut {NoStop}%
\bibitem [{\citenamefont {Weber}\ \emph {et~al.}(2010)\citenamefont {Weber},
  \citenamefont {Koehl}, \citenamefont {Varley}, \citenamefont {Janotti},
  \citenamefont {Buckley}, \citenamefont {Van~de Walle},\ and\ \citenamefont
  {Awschalom}}]{doi:10.1073/pnas.1003052107}%
  \BibitemOpen
  \bibfield  {author} {\bibinfo {author} {\bibfnamefont {J.~R.}\ \bibnamefont
  {Weber}}, \bibinfo {author} {\bibfnamefont {W.~F.}\ \bibnamefont {Koehl}},
  \bibinfo {author} {\bibfnamefont {J.~B.}\ \bibnamefont {Varley}}, \bibinfo
  {author} {\bibfnamefont {A.}~\bibnamefont {Janotti}}, \bibinfo {author}
  {\bibfnamefont {B.~B.}\ \bibnamefont {Buckley}}, \bibinfo {author}
  {\bibfnamefont {C.~G.}\ \bibnamefont {Van~de Walle}},\ and\ \bibinfo {author}
  {\bibfnamefont {D.~D.}\ \bibnamefont {Awschalom}},\ }\bibfield  {title}
  {\bibinfo {title} {Quantum computing with defects},\ }\href
  {https://doi.org/10.1073/pnas.1003052107} {\bibfield  {journal} {\bibinfo
  {journal} {Proceedings of the National Academy of Sciences}\ }\textbf
  {\bibinfo {volume} {107}},\ \bibinfo {pages} {8513} (\bibinfo {year}
  {2010})}\BibitemShut {NoStop}%
\bibitem [{\citenamefont {Fung}\ \emph {et~al.}(2024)\citenamefont {Fung},
  \citenamefont {Rosenfeld}, \citenamefont {Schaefer}, \citenamefont
  {Kabcenell}, \citenamefont {Gieseler}, \citenamefont {Zhou}, \citenamefont
  {Madhavan}, \citenamefont {Aslam}, \citenamefont {Yacoby},\ and\
  \citenamefont {Lukin}}]{PhysRevLett.132.263602}%
  \BibitemOpen
  \bibfield  {author} {\bibinfo {author} {\bibfnamefont {F.}~\bibnamefont
  {Fung}}, \bibinfo {author} {\bibfnamefont {E.}~\bibnamefont {Rosenfeld}},
  \bibinfo {author} {\bibfnamefont {J.~D.}\ \bibnamefont {Schaefer}}, \bibinfo
  {author} {\bibfnamefont {A.}~\bibnamefont {Kabcenell}}, \bibinfo {author}
  {\bibfnamefont {J.}~\bibnamefont {Gieseler}}, \bibinfo {author}
  {\bibfnamefont {T.~X.}\ \bibnamefont {Zhou}}, \bibinfo {author}
  {\bibfnamefont {T.}~\bibnamefont {Madhavan}}, \bibinfo {author}
  {\bibfnamefont {N.}~\bibnamefont {Aslam}}, \bibinfo {author} {\bibfnamefont
  {A.}~\bibnamefont {Yacoby}},\ and\ \bibinfo {author} {\bibfnamefont {M.~D.}\
  \bibnamefont {Lukin}},\ }\bibfield  {title} {\bibinfo {title} {Toward
  programmable quantum processors based on spin qubits with mechanically
  mediated interactions and transport},\ }\href
  {https://doi.org/10.1103/PhysRevLett.132.263602} {\bibfield  {journal}
  {\bibinfo  {journal} {Phys. Rev. Lett.}\ }\textbf {\bibinfo {volume} {132}},\
  \bibinfo {pages} {263602} (\bibinfo {year} {2024})}\BibitemShut {NoStop}%
\bibitem [{\citenamefont {Togan}\ \emph {et~al.}(2010)\citenamefont {Togan},
  \citenamefont {Chu}, \citenamefont {Trifonov}, \citenamefont {Jiang},
  \citenamefont {Maze}, \citenamefont {Childress}, \citenamefont {Dutt},
  \citenamefont {S{\o}rensen}, \citenamefont {Hemmer}, \citenamefont {Zibrov},\
  and\ \citenamefont {Lukin}}]{Togan2010}%
  \BibitemOpen
  \bibfield  {author} {\bibinfo {author} {\bibfnamefont {E.}~\bibnamefont
  {Togan}}, \bibinfo {author} {\bibfnamefont {Y.}~\bibnamefont {Chu}}, \bibinfo
  {author} {\bibfnamefont {A.~S.}\ \bibnamefont {Trifonov}}, \bibinfo {author}
  {\bibfnamefont {L.}~\bibnamefont {Jiang}}, \bibinfo {author} {\bibfnamefont
  {J.}~\bibnamefont {Maze}}, \bibinfo {author} {\bibfnamefont {L.}~\bibnamefont
  {Childress}}, \bibinfo {author} {\bibfnamefont {M.~V.~G.}\ \bibnamefont
  {Dutt}}, \bibinfo {author} {\bibfnamefont {A.~S.}\ \bibnamefont
  {S{\o}rensen}}, \bibinfo {author} {\bibfnamefont {P.~R.}\ \bibnamefont
  {Hemmer}}, \bibinfo {author} {\bibfnamefont {A.~S.}\ \bibnamefont {Zibrov}},\
  and\ \bibinfo {author} {\bibfnamefont {M.~D.}\ \bibnamefont {Lukin}},\
  }\bibfield  {title} {\bibinfo {title} {Quantum entanglement between an
  optical photon and a solid-state spin qubit},\ }\href
  {https://doi.org/10.1038/nature09256} {\bibfield  {journal} {\bibinfo
  {journal} {Nature}\ }\textbf {\bibinfo {volume} {466}},\ \bibinfo {pages}
  {730} (\bibinfo {year} {2010})}\BibitemShut {NoStop}%
\bibitem [{\citenamefont {Islam}\ \emph {et~al.}(2026)\citenamefont {Islam},
  \citenamefont {Singh}, \citenamefont {Zhao}, \citenamefont {Singh},\ and\
  \citenamefont {Qarony}}]{Islam2026}%
  \BibitemOpen
  \bibfield  {author} {\bibinfo {author} {\bibfnamefont {M.~S.}\ \bibnamefont
  {Islam}}, \bibinfo {author} {\bibfnamefont {K.}~\bibnamefont {Singh}},
  \bibinfo {author} {\bibfnamefont {Y.}~\bibnamefont {Zhao}}, \bibinfo {author}
  {\bibfnamefont {N.}~\bibnamefont {Singh}},\ and\ \bibinfo {author}
  {\bibfnamefont {W.}~\bibnamefont {Qarony}},\ }\bibfield  {title} {\bibinfo
  {title} {Spin-photon qubits for scalable quantum network},\ }\href
  {https://doi.org/10.1038/s41377-026-02345-y} {\bibfield  {journal} {\bibinfo
  {journal} {Light: Science \& Applications}\ }\textbf {\bibinfo {volume}
  {15}},\ \bibinfo {pages} {301} (\bibinfo {year} {2026})}\BibitemShut
  {NoStop}%
\bibitem [{\citenamefont {Majumder}\ \emph {et~al.}(2026)\citenamefont
  {Majumder}, \citenamefont {Torun}, \citenamefont {Schr\"{o}der},
  \citenamefont {Pieplow}, \citenamefont {Kumar},\ and\ \citenamefont
  {Saha}}]{Majumder:26}%
  \BibitemOpen
  \bibfield  {author} {\bibinfo {author} {\bibfnamefont {A.}~\bibnamefont
  {Majumder}}, \bibinfo {author} {\bibfnamefont {C.~G.}\ \bibnamefont {Torun}},
  \bibinfo {author} {\bibfnamefont {T.}~\bibnamefont {Schr\"{o}der}}, \bibinfo
  {author} {\bibfnamefont {G.}~\bibnamefont {Pieplow}}, \bibinfo {author}
  {\bibfnamefont {P.}~\bibnamefont {Kumar}},\ and\ \bibinfo {author}
  {\bibfnamefont {K.}~\bibnamefont {Saha}},\ }\bibfield  {title} {\bibinfo
  {title} {Quantum networks using color defects in diamond: principles,
  progress, and perspectives},\ }\href {https://doi.org/10.1364/OPTICA.607038}
  {\bibfield  {journal} {\bibinfo  {journal} {Optica}\ }\textbf {\bibinfo
  {volume} {13}},\ \bibinfo {pages} {2319} (\bibinfo {year}
  {2026})}\BibitemShut {NoStop}%
\bibitem [{\citenamefont {Balasubramanian}\ \emph {et~al.}(2009)\citenamefont
  {Balasubramanian}, \citenamefont {Neumann}, \citenamefont {Twitchen},
  \citenamefont {Markham}, \citenamefont {Kolesov}, \citenamefont {Mizuochi},
  \citenamefont {Isoya}, \citenamefont {Achard}, \citenamefont {Beck},
  \citenamefont {Tissler}, \citenamefont {Jacques}, \citenamefont {Hemmer},
  \citenamefont {Jelezko},\ and\ \citenamefont
  {Wrachtrup}}]{BalasubramanianGopalakrishnan2009Usct}%
  \BibitemOpen
  \bibfield  {author} {\bibinfo {author} {\bibfnamefont {G.}~\bibnamefont
  {Balasubramanian}}, \bibinfo {author} {\bibfnamefont {P.}~\bibnamefont
  {Neumann}}, \bibinfo {author} {\bibfnamefont {D.}~\bibnamefont {Twitchen}},
  \bibinfo {author} {\bibfnamefont {M.}~\bibnamefont {Markham}}, \bibinfo
  {author} {\bibfnamefont {R.}~\bibnamefont {Kolesov}}, \bibinfo {author}
  {\bibfnamefont {N.}~\bibnamefont {Mizuochi}}, \bibinfo {author}
  {\bibfnamefont {J.}~\bibnamefont {Isoya}}, \bibinfo {author} {\bibfnamefont
  {J.}~\bibnamefont {Achard}}, \bibinfo {author} {\bibfnamefont
  {J.}~\bibnamefont {Beck}}, \bibinfo {author} {\bibfnamefont {J.}~\bibnamefont
  {Tissler}}, \bibinfo {author} {\bibfnamefont {V.}~\bibnamefont {Jacques}},
  \bibinfo {author} {\bibfnamefont {P.~R.}\ \bibnamefont {Hemmer}}, \bibinfo
  {author} {\bibfnamefont {F.}~\bibnamefont {Jelezko}},\ and\ \bibinfo {author}
  {\bibfnamefont {J.}~\bibnamefont {Wrachtrup}},\ }\bibfield  {title} {\bibinfo
  {title} {Ultralong spin coherence time in isotopically engineered diamond},\
  }\href {https://doi.org/10.1038/nmat2420} {\bibfield  {journal} {\bibinfo
  {journal} {Nature Materials}\ }\textbf {\bibinfo {volume} {8}},\ \bibinfo
  {pages} {383} (\bibinfo {year} {2009})}\BibitemShut {NoStop}%
\bibitem [{\citenamefont {Bar-Gill}\ \emph {et~al.}(2013)\citenamefont
  {Bar-Gill}, \citenamefont {Pham}, \citenamefont {Jarmola}, \citenamefont
  {Budker},\ and\ \citenamefont {Walsworth}}]{Bar-GillN.2013Sesc}%
  \BibitemOpen
  \bibfield  {author} {\bibinfo {author} {\bibfnamefont {N.}~\bibnamefont
  {Bar-Gill}}, \bibinfo {author} {\bibfnamefont {L.}~\bibnamefont {Pham}},
  \bibinfo {author} {\bibfnamefont {A.}~\bibnamefont {Jarmola}}, \bibinfo
  {author} {\bibfnamefont {D.}~\bibnamefont {Budker}},\ and\ \bibinfo {author}
  {\bibfnamefont {R.}~\bibnamefont {Walsworth}},\ }\bibfield  {title} {\bibinfo
  {title} {Solid-state electronic spin coherence time approaching one second},\
  }\href {https://doi.org/10.1038/ncomms2771} {\bibfield  {journal} {\bibinfo
  {journal} {Nature Communications}\ }\textbf {\bibinfo {volume} {4}},\
  \bibinfo {pages} {1743} (\bibinfo {year} {2013})}\BibitemShut {NoStop}%
\bibitem [{\citenamefont {Widmann}\ \emph {et~al.}(2015)\citenamefont
  {Widmann}, \citenamefont {Lee}, \citenamefont {Rendler}, \citenamefont {Son},
  \citenamefont {Fedder}, \citenamefont {Paik}, \citenamefont {Yang},
  \citenamefont {Zhao}, \citenamefont {Yang}, \citenamefont {Booker},
  \citenamefont {Denisenko}, \citenamefont {Jamali}, \citenamefont
  {Momenzadeh}, \citenamefont {Gerhardt}, \citenamefont {Ohshima},
  \citenamefont {Gali}, \citenamefont {Janz{\'e}n},\ and\ \citenamefont
  {Wrachtrup}}]{WidmannMatthias2015Ccos}%
  \BibitemOpen
  \bibfield  {author} {\bibinfo {author} {\bibfnamefont {M.}~\bibnamefont
  {Widmann}}, \bibinfo {author} {\bibfnamefont {S.-Y.}\ \bibnamefont {Lee}},
  \bibinfo {author} {\bibfnamefont {T.}~\bibnamefont {Rendler}}, \bibinfo
  {author} {\bibfnamefont {N.~T.}\ \bibnamefont {Son}}, \bibinfo {author}
  {\bibfnamefont {H.}~\bibnamefont {Fedder}}, \bibinfo {author} {\bibfnamefont
  {S.}~\bibnamefont {Paik}}, \bibinfo {author} {\bibfnamefont {L.-P.}\
  \bibnamefont {Yang}}, \bibinfo {author} {\bibfnamefont {N.}~\bibnamefont
  {Zhao}}, \bibinfo {author} {\bibfnamefont {S.}~\bibnamefont {Yang}}, \bibinfo
  {author} {\bibfnamefont {I.}~\bibnamefont {Booker}}, \bibinfo {author}
  {\bibfnamefont {A.}~\bibnamefont {Denisenko}}, \bibinfo {author}
  {\bibfnamefont {M.}~\bibnamefont {Jamali}}, \bibinfo {author} {\bibfnamefont
  {S.~A.}\ \bibnamefont {Momenzadeh}}, \bibinfo {author} {\bibfnamefont
  {I.}~\bibnamefont {Gerhardt}}, \bibinfo {author} {\bibfnamefont
  {T.}~\bibnamefont {Ohshima}}, \bibinfo {author} {\bibfnamefont
  {A.}~\bibnamefont {Gali}}, \bibinfo {author} {\bibfnamefont {E.}~\bibnamefont
  {Janz{\'e}n}},\ and\ \bibinfo {author} {\bibfnamefont {J.}~\bibnamefont
  {Wrachtrup}},\ }\bibfield  {title} {\bibinfo {title} {Coherent control of
  single spins in silicon carbide at room temperature},\ }\href
  {https://doi.org/10.1038/nmat4145} {\bibfield  {journal} {\bibinfo  {journal}
  {Nature Materials}\ }\textbf {\bibinfo {volume} {14}},\ \bibinfo {pages}
  {164} (\bibinfo {year} {2015})}\BibitemShut {NoStop}%
\bibitem [{\citenamefont {Christle}\ \emph {et~al.}(2015)\citenamefont
  {Christle}, \citenamefont {Falk}, \citenamefont {Andrich}, \citenamefont
  {Klimov}, \citenamefont {Hassan}, \citenamefont {Son}, \citenamefont
  {Janz{\'e}n}, \citenamefont {Ohshima},\ and\ \citenamefont
  {Awschalom}}]{ChristleDavidJ.2015Iesi}%
  \BibitemOpen
  \bibfield  {author} {\bibinfo {author} {\bibfnamefont {D.~J.}\ \bibnamefont
  {Christle}}, \bibinfo {author} {\bibfnamefont {A.~L.}\ \bibnamefont {Falk}},
  \bibinfo {author} {\bibfnamefont {P.}~\bibnamefont {Andrich}}, \bibinfo
  {author} {\bibfnamefont {P.~V.}\ \bibnamefont {Klimov}}, \bibinfo {author}
  {\bibfnamefont {J.~U.}\ \bibnamefont {Hassan}}, \bibinfo {author}
  {\bibfnamefont {N.~T.}\ \bibnamefont {Son}}, \bibinfo {author} {\bibfnamefont
  {E.}~\bibnamefont {Janz{\'e}n}}, \bibinfo {author} {\bibfnamefont
  {T.}~\bibnamefont {Ohshima}},\ and\ \bibinfo {author} {\bibfnamefont {D.~D.}\
  \bibnamefont {Awschalom}},\ }\bibfield  {title} {\bibinfo {title} {Isolated
  electron spins in silicon carbide with millisecond coherence times},\ }\href
  {https://doi.org/10.1038/nmat4144} {\bibfield  {journal} {\bibinfo  {journal}
  {Nature Materials}\ }\textbf {\bibinfo {volume} {14}},\ \bibinfo {pages}
  {160} (\bibinfo {year} {2015})}\BibitemShut {NoStop}%
\bibitem [{\citenamefont {Ramsay}\ \emph {et~al.}(2023)\citenamefont {Ramsay},
  \citenamefont {Hekmati}, \citenamefont {Patrickson}, \citenamefont {Baber},
  \citenamefont {Arvidsson-Shukur}, \citenamefont {Bennett},\ and\
  \citenamefont {Luxmoore}}]{RamsayAndrewJ.2023Cpos}%
  \BibitemOpen
  \bibfield  {author} {\bibinfo {author} {\bibfnamefont {A.~J.}\ \bibnamefont
  {Ramsay}}, \bibinfo {author} {\bibfnamefont {R.}~\bibnamefont {Hekmati}},
  \bibinfo {author} {\bibfnamefont {C.~J.}\ \bibnamefont {Patrickson}},
  \bibinfo {author} {\bibfnamefont {S.}~\bibnamefont {Baber}}, \bibinfo
  {author} {\bibfnamefont {D.~R.~M.}\ \bibnamefont {Arvidsson-Shukur}},
  \bibinfo {author} {\bibfnamefont {A.~J.}\ \bibnamefont {Bennett}},\ and\
  \bibinfo {author} {\bibfnamefont {I.~J.}\ \bibnamefont {Luxmoore}},\
  }\bibfield  {title} {\bibinfo {title} {Coherence protection of spin qubits in
  hexagonal boron nitride},\ }\href
  {https://doi.org/10.1038/s41467-023-36196-7} {\bibfield  {journal} {\bibinfo
  {journal} {Nature Communications}\ }\textbf {\bibinfo {volume} {14}},\
  \bibinfo {pages} {461} (\bibinfo {year} {2023})}\BibitemShut {NoStop}%
\bibitem [{\citenamefont {Herbschleb}\ \emph {et~al.}(2019)\citenamefont
  {Herbschleb}, \citenamefont {Kato}, \citenamefont {Maruyama}, \citenamefont
  {Danjo}, \citenamefont {Makino}, \citenamefont {Yamasaki}, \citenamefont
  {Ohki}, \citenamefont {Hayashi}, \citenamefont {Morishita}, \citenamefont
  {Fujiwara},\ and\ \citenamefont {Mizuochi}}]{HerbschlebE.D.2019Ucta}%
  \BibitemOpen
  \bibfield  {author} {\bibinfo {author} {\bibfnamefont {E.~D.}\ \bibnamefont
  {Herbschleb}}, \bibinfo {author} {\bibfnamefont {H.}~\bibnamefont {Kato}},
  \bibinfo {author} {\bibfnamefont {Y.}~\bibnamefont {Maruyama}}, \bibinfo
  {author} {\bibfnamefont {T.}~\bibnamefont {Danjo}}, \bibinfo {author}
  {\bibfnamefont {T.}~\bibnamefont {Makino}}, \bibinfo {author} {\bibfnamefont
  {S.}~\bibnamefont {Yamasaki}}, \bibinfo {author} {\bibfnamefont
  {I.}~\bibnamefont {Ohki}}, \bibinfo {author} {\bibfnamefont {K.}~\bibnamefont
  {Hayashi}}, \bibinfo {author} {\bibfnamefont {H.}~\bibnamefont {Morishita}},
  \bibinfo {author} {\bibfnamefont {M.}~\bibnamefont {Fujiwara}},\ and\
  \bibinfo {author} {\bibfnamefont {N.}~\bibnamefont {Mizuochi}},\ }\bibfield
  {title} {\bibinfo {title} {Ultra-long coherence times amongst
  room-temperature solid-state spins},\ }\href
  {https://doi.org/10.1038/s41467-019-11776-8} {\bibfield  {journal} {\bibinfo
  {journal} {Nature Communications}\ }\textbf {\bibinfo {volume} {10}},\
  \bibinfo {pages} {3766} (\bibinfo {year} {2019})}\BibitemShut {NoStop}%
\bibitem [{\citenamefont {Taylor}\ \emph {et~al.}(2008)\citenamefont {Taylor},
  \citenamefont {Cappellaro}, \citenamefont {Childress}, \citenamefont {Jiang},
  \citenamefont {Budker}, \citenamefont {Hemmer}, \citenamefont {Yacoby},
  \citenamefont {Walsworth},\ and\ \citenamefont {Lukin}}]{TaylorJ.M.2008Hdmw}%
  \BibitemOpen
  \bibfield  {author} {\bibinfo {author} {\bibfnamefont {J.~M.}\ \bibnamefont
  {Taylor}}, \bibinfo {author} {\bibfnamefont {P.}~\bibnamefont {Cappellaro}},
  \bibinfo {author} {\bibfnamefont {L.}~\bibnamefont {Childress}}, \bibinfo
  {author} {\bibfnamefont {L.}~\bibnamefont {Jiang}}, \bibinfo {author}
  {\bibfnamefont {D.}~\bibnamefont {Budker}}, \bibinfo {author} {\bibfnamefont
  {P.~R.}\ \bibnamefont {Hemmer}}, \bibinfo {author} {\bibfnamefont
  {A.}~\bibnamefont {Yacoby}}, \bibinfo {author} {\bibfnamefont
  {R.}~\bibnamefont {Walsworth}},\ and\ \bibinfo {author} {\bibfnamefont
  {M.~D.}\ \bibnamefont {Lukin}},\ }\bibfield  {title} {\bibinfo {title}
  {High-sensitivity diamond magnetometer with nanoscale resolution},\ }\href
  {https://doi.org/10.1038/nphys1075} {\bibfield  {journal} {\bibinfo
  {journal} {Nature Physics}\ }\textbf {\bibinfo {volume} {4}},\ \bibinfo
  {pages} {810} (\bibinfo {year} {2008})}\BibitemShut {NoStop}%
\bibitem [{\citenamefont {Lekavicius}\ \emph {et~al.}(2023)\citenamefont
  {Lekavicius}, \citenamefont {Carter}, \citenamefont {Pennachio},
  \citenamefont {White}, \citenamefont {Hajzus}, \citenamefont {Purdy},
  \citenamefont {Gaskill}, \citenamefont {Yeats},\ and\ \citenamefont
  {Myers-Ward}}]{PhysRevApplied.19.044086}%
  \BibitemOpen
  \bibfield  {author} {\bibinfo {author} {\bibfnamefont {I.}~\bibnamefont
  {Lekavicius}}, \bibinfo {author} {\bibfnamefont {S.}~\bibnamefont {Carter}},
  \bibinfo {author} {\bibfnamefont {D.}~\bibnamefont {Pennachio}}, \bibinfo
  {author} {\bibfnamefont {S.}~\bibnamefont {White}}, \bibinfo {author}
  {\bibfnamefont {J.}~\bibnamefont {Hajzus}}, \bibinfo {author} {\bibfnamefont
  {A.}~\bibnamefont {Purdy}}, \bibinfo {author} {\bibfnamefont
  {D.}~\bibnamefont {Gaskill}}, \bibinfo {author} {\bibfnamefont
  {A.}~\bibnamefont {Yeats}},\ and\ \bibinfo {author} {\bibfnamefont
  {R.}~\bibnamefont {Myers-Ward}},\ }\bibfield  {title} {\bibinfo {title}
  {Magnetometry based on silicon-vacancy centers in isotopically purified
  4{H}-{S}i{C}},\ }\href {https://doi.org/10.1103/PhysRevApplied.19.044086}
  {\bibfield  {journal} {\bibinfo  {journal} {Phys. Rev. Appl.}\ }\textbf
  {\bibinfo {volume} {19}},\ \bibinfo {pages} {044086} (\bibinfo {year}
  {2023})}\BibitemShut {NoStop}%
\bibitem [{\citenamefont {Kraus}\ \emph
  {et~al.}(2014{\natexlab{a}})\citenamefont {Kraus}, \citenamefont {Soltamov},
  \citenamefont {Fuchs}, \citenamefont {Simin}, \citenamefont {Sperlich},
  \citenamefont {Baranov}, \citenamefont {Astakhov},\ and\ \citenamefont
  {Dyakonov}}]{KrausH.2014Mfat}%
  \BibitemOpen
  \bibfield  {author} {\bibinfo {author} {\bibfnamefont {H.}~\bibnamefont
  {Kraus}}, \bibinfo {author} {\bibfnamefont {V.}~\bibnamefont {Soltamov}},
  \bibinfo {author} {\bibfnamefont {F.}~\bibnamefont {Fuchs}}, \bibinfo
  {author} {\bibfnamefont {D.}~\bibnamefont {Simin}}, \bibinfo {author}
  {\bibfnamefont {A.}~\bibnamefont {Sperlich}}, \bibinfo {author}
  {\bibfnamefont {P.}~\bibnamefont {Baranov}}, \bibinfo {author} {\bibfnamefont
  {G.}~\bibnamefont {Astakhov}},\ and\ \bibinfo {author} {\bibfnamefont
  {V.}~\bibnamefont {Dyakonov}},\ }\bibfield  {title} {\bibinfo {title}
  {Magnetic field and temperature sensing with atomic-scale spin defects in
  silicon carbide},\ }\href {https://doi.org/10.1038/srep05303} {\bibfield
  {journal} {\bibinfo  {journal} {Scientific Reports}\ }\textbf {\bibinfo
  {volume} {4}},\ \bibinfo {pages} {5303} (\bibinfo {year}
  {2014}{\natexlab{a}})}\BibitemShut {NoStop}%
\bibitem [{\citenamefont {Cochrane}\ \emph {et~al.}(2016)\citenamefont
  {Cochrane}, \citenamefont {Blacksberg}, \citenamefont {Anders},\ and\
  \citenamefont {Lenahan}}]{CochraneCoreyJ.2016Vmfs}%
  \BibitemOpen
  \bibfield  {author} {\bibinfo {author} {\bibfnamefont {C.~J.}\ \bibnamefont
  {Cochrane}}, \bibinfo {author} {\bibfnamefont {J.}~\bibnamefont
  {Blacksberg}}, \bibinfo {author} {\bibfnamefont {M.~A.}\ \bibnamefont
  {Anders}},\ and\ \bibinfo {author} {\bibfnamefont {P.~M.}\ \bibnamefont
  {Lenahan}},\ }\bibfield  {title} {\bibinfo {title} {Vectorized magnetometer
  for space applications using electrical readout of atomic scale defects in
  silicon carbide},\ }\href {https://doi.org/10.1038/srep37077} {\bibfield
  {journal} {\bibinfo  {journal} {Scientific Reports}\ }\textbf {\bibinfo
  {volume} {6}},\ \bibinfo {pages} {37077} (\bibinfo {year}
  {2016})}\BibitemShut {NoStop}%
\bibitem [{\citenamefont {Gottscholl}\ \emph {et~al.}(2021)\citenamefont
  {Gottscholl}, \citenamefont {Diez}, \citenamefont {Soltamov}, \citenamefont
  {Kasper}, \citenamefont {Krau{\ss}e}, \citenamefont {Sperlich}, \citenamefont
  {Kianinia}, \citenamefont {Bradac}, \citenamefont {Aharonovich},\ and\
  \citenamefont {Dyakonov}}]{GottschollAndreas2021Sdih}%
  \BibitemOpen
  \bibfield  {author} {\bibinfo {author} {\bibfnamefont {A.}~\bibnamefont
  {Gottscholl}}, \bibinfo {author} {\bibfnamefont {M.}~\bibnamefont {Diez}},
  \bibinfo {author} {\bibfnamefont {V.}~\bibnamefont {Soltamov}}, \bibinfo
  {author} {\bibfnamefont {C.}~\bibnamefont {Kasper}}, \bibinfo {author}
  {\bibfnamefont {D.}~\bibnamefont {Krau{\ss}e}}, \bibinfo {author}
  {\bibfnamefont {A.}~\bibnamefont {Sperlich}}, \bibinfo {author}
  {\bibfnamefont {M.}~\bibnamefont {Kianinia}}, \bibinfo {author}
  {\bibfnamefont {C.}~\bibnamefont {Bradac}}, \bibinfo {author} {\bibfnamefont
  {I.}~\bibnamefont {Aharonovich}},\ and\ \bibinfo {author} {\bibfnamefont
  {V.}~\bibnamefont {Dyakonov}},\ }\bibfield  {title} {\bibinfo {title} {Spin
  defects in h{BN} as promising temperature, pressure and magnetic field
  quantum sensors},\ }\href {https://doi.org/10.1038/s41467-021-24725-1}
  {\bibfield  {journal} {\bibinfo  {journal} {Nature Communications}\ }\textbf
  {\bibinfo {volume} {12}},\ \bibinfo {pages} {4480} (\bibinfo {year}
  {2021})}\BibitemShut {NoStop}%
\bibitem [{\citenamefont {Dolde}\ \emph {et~al.}(2011)\citenamefont {Dolde},
  \citenamefont {Fedder}, \citenamefont {Doherty}, \citenamefont {N{\"o}bauer},
  \citenamefont {Rempp}, \citenamefont {Balasubramanian}, \citenamefont {Wolf},
  \citenamefont {Reinhard}, \citenamefont {Hollenberg}, \citenamefont
  {Jelezko},\ and\ \citenamefont {Wrachtrup}}]{DoldeF.2011Esus}%
  \BibitemOpen
  \bibfield  {author} {\bibinfo {author} {\bibfnamefont {F.}~\bibnamefont
  {Dolde}}, \bibinfo {author} {\bibfnamefont {H.}~\bibnamefont {Fedder}},
  \bibinfo {author} {\bibfnamefont {M.~W.}\ \bibnamefont {Doherty}}, \bibinfo
  {author} {\bibfnamefont {T.}~\bibnamefont {N{\"o}bauer}}, \bibinfo {author}
  {\bibfnamefont {F.}~\bibnamefont {Rempp}}, \bibinfo {author} {\bibfnamefont
  {G.}~\bibnamefont {Balasubramanian}}, \bibinfo {author} {\bibfnamefont
  {T.}~\bibnamefont {Wolf}}, \bibinfo {author} {\bibfnamefont {F.}~\bibnamefont
  {Reinhard}}, \bibinfo {author} {\bibfnamefont {L.~C.~L.}\ \bibnamefont
  {Hollenberg}}, \bibinfo {author} {\bibfnamefont {F.}~\bibnamefont
  {Jelezko}},\ and\ \bibinfo {author} {\bibfnamefont {J.}~\bibnamefont
  {Wrachtrup}},\ }\bibfield  {title} {\bibinfo {title} {Electric-field sensing
  using single diamond spins},\ }\href {https://doi.org/10.1038/nphys1969}
  {\bibfield  {journal} {\bibinfo  {journal} {Nature Physics}\ }\textbf
  {\bibinfo {volume} {7}},\ \bibinfo {pages} {459} (\bibinfo {year}
  {2011})}\BibitemShut {NoStop}%
\bibitem [{\citenamefont {Udvarhelyi}\ \emph {et~al.}(2023)\citenamefont
  {Udvarhelyi}, \citenamefont {Clua-Provost}, \citenamefont {Durand},
  \citenamefont {Li}, \citenamefont {Edgar}, \citenamefont {Gil}, \citenamefont
  {Cassabois}, \citenamefont {Jacques},\ and\ \citenamefont
  {Gali}}]{UdvarhelyiPeter2023Apds}%
  \BibitemOpen
  \bibfield  {author} {\bibinfo {author} {\bibfnamefont {P.}~\bibnamefont
  {Udvarhelyi}}, \bibinfo {author} {\bibfnamefont {T.}~\bibnamefont
  {Clua-Provost}}, \bibinfo {author} {\bibfnamefont {A.}~\bibnamefont
  {Durand}}, \bibinfo {author} {\bibfnamefont {J.}~\bibnamefont {Li}}, \bibinfo
  {author} {\bibfnamefont {J.~H.}\ \bibnamefont {Edgar}}, \bibinfo {author}
  {\bibfnamefont {B.}~\bibnamefont {Gil}}, \bibinfo {author} {\bibfnamefont
  {G.}~\bibnamefont {Cassabois}}, \bibinfo {author} {\bibfnamefont
  {V.}~\bibnamefont {Jacques}},\ and\ \bibinfo {author} {\bibfnamefont
  {A.}~\bibnamefont {Gali}},\ }\bibfield  {title} {\bibinfo {title} {A planar
  defect spin sensor in a two-dimensional material susceptible to strain and
  electric fields},\ }\href {https://doi.org/10.1038/s41524-023-01111-7}
  {\bibfield  {journal} {\bibinfo  {journal} {npj Computational Materials}\
  }\textbf {\bibinfo {volume} {9}},\ \bibinfo {pages} {150} (\bibinfo {year}
  {2023})}\BibitemShut {NoStop}%
\bibitem [{\citenamefont {Klimov}\ \emph {et~al.}(2014)\citenamefont {Klimov},
  \citenamefont {Falk}, \citenamefont {Buckley},\ and\ \citenamefont
  {Awschalom}}]{PhysRevLett.112.087601}%
  \BibitemOpen
  \bibfield  {author} {\bibinfo {author} {\bibfnamefont {P.~V.}\ \bibnamefont
  {Klimov}}, \bibinfo {author} {\bibfnamefont {A.~L.}\ \bibnamefont {Falk}},
  \bibinfo {author} {\bibfnamefont {B.~B.}\ \bibnamefont {Buckley}},\ and\
  \bibinfo {author} {\bibfnamefont {D.~D.}\ \bibnamefont {Awschalom}},\
  }\bibfield  {title} {\bibinfo {title} {Electrically driven spin resonance in
  silicon carbide color centers},\ }\href
  {https://doi.org/10.1103/PhysRevLett.112.087601} {\bibfield  {journal}
  {\bibinfo  {journal} {Phys. Rev. Lett.}\ }\textbf {\bibinfo {volume} {112}},\
  \bibinfo {pages} {087601} (\bibinfo {year} {2014})}\BibitemShut {NoStop}%
\bibitem [{\citenamefont {Falk}\ \emph {et~al.}(2014)\citenamefont {Falk},
  \citenamefont {Klimov}, \citenamefont {Buckley}, \citenamefont {Iv\'ady},
  \citenamefont {Abrikosov}, \citenamefont {Calusine}, \citenamefont {Koehl},
  \citenamefont {Gali},\ and\ \citenamefont
  {Awschalom}}]{PhysRevLett.112.187601}%
  \BibitemOpen
  \bibfield  {author} {\bibinfo {author} {\bibfnamefont {A.~L.}\ \bibnamefont
  {Falk}}, \bibinfo {author} {\bibfnamefont {P.~V.}\ \bibnamefont {Klimov}},
  \bibinfo {author} {\bibfnamefont {B.~B.}\ \bibnamefont {Buckley}}, \bibinfo
  {author} {\bibfnamefont {V.}~\bibnamefont {Iv\'ady}}, \bibinfo {author}
  {\bibfnamefont {I.~A.}\ \bibnamefont {Abrikosov}}, \bibinfo {author}
  {\bibfnamefont {G.}~\bibnamefont {Calusine}}, \bibinfo {author}
  {\bibfnamefont {W.~F.}\ \bibnamefont {Koehl}}, \bibinfo {author}
  {\bibfnamefont {A.}~\bibnamefont {Gali}},\ and\ \bibinfo {author}
  {\bibfnamefont {D.~D.}\ \bibnamefont {Awschalom}},\ }\bibfield  {title}
  {\bibinfo {title} {Electrically and mechanically tunable electron spins in
  silicon carbide color centers},\ }\href
  {https://doi.org/10.1103/PhysRevLett.112.187601} {\bibfield  {journal}
  {\bibinfo  {journal} {Phys. Rev. Lett.}\ }\textbf {\bibinfo {volume} {112}},\
  \bibinfo {pages} {187601} (\bibinfo {year} {2014})}\BibitemShut {NoStop}%
\bibitem [{\citenamefont {Anisimov}\ \emph {et~al.}(2016)\citenamefont
  {Anisimov}, \citenamefont {Simin}, \citenamefont {Soltamov}, \citenamefont
  {Lebedev}, \citenamefont {Baranov}, \citenamefont {Astakhov},\ and\
  \citenamefont {Dyakonov}}]{Anisimov2016}%
  \BibitemOpen
  \bibfield  {author} {\bibinfo {author} {\bibfnamefont {A.~N.}\ \bibnamefont
  {Anisimov}}, \bibinfo {author} {\bibfnamefont {D.}~\bibnamefont {Simin}},
  \bibinfo {author} {\bibfnamefont {V.~A.}\ \bibnamefont {Soltamov}}, \bibinfo
  {author} {\bibfnamefont {S.~P.}\ \bibnamefont {Lebedev}}, \bibinfo {author}
  {\bibfnamefont {P.~G.}\ \bibnamefont {Baranov}}, \bibinfo {author}
  {\bibfnamefont {G.~V.}\ \bibnamefont {Astakhov}},\ and\ \bibinfo {author}
  {\bibfnamefont {V.}~\bibnamefont {Dyakonov}},\ }\bibfield  {title} {\bibinfo
  {title} {Optical thermometry based on level anticrossing in silicon
  carbide},\ }\href {https://doi.org/10.1038/srep33301} {\bibfield  {journal}
  {\bibinfo  {journal} {Scientific Reports}\ }\textbf {\bibinfo {volume} {6}},\
  \bibinfo {pages} {33301} (\bibinfo {year} {2016})}\BibitemShut {NoStop}%
\bibitem [{\citenamefont {Acosta}\ \emph {et~al.}(2010)\citenamefont {Acosta},
  \citenamefont {Bauch}, \citenamefont {Ledbetter}, \citenamefont {Waxman},
  \citenamefont {Bouchard},\ and\ \citenamefont
  {Budker}}]{PhysRevLett.104.070801}%
  \BibitemOpen
  \bibfield  {author} {\bibinfo {author} {\bibfnamefont {V.~M.}\ \bibnamefont
  {Acosta}}, \bibinfo {author} {\bibfnamefont {E.}~\bibnamefont {Bauch}},
  \bibinfo {author} {\bibfnamefont {M.~P.}\ \bibnamefont {Ledbetter}}, \bibinfo
  {author} {\bibfnamefont {A.}~\bibnamefont {Waxman}}, \bibinfo {author}
  {\bibfnamefont {L.-S.}\ \bibnamefont {Bouchard}},\ and\ \bibinfo {author}
  {\bibfnamefont {D.}~\bibnamefont {Budker}},\ }\bibfield  {title} {\bibinfo
  {title} {Temperature dependence of the nitrogen-vacancy magnetic resonance in
  diamond},\ }\href {https://doi.org/10.1103/PhysRevLett.104.070801} {\bibfield
   {journal} {\bibinfo  {journal} {Phys. Rev. Lett.}\ }\textbf {\bibinfo
  {volume} {104}},\ \bibinfo {pages} {070801} (\bibinfo {year}
  {2010})}\BibitemShut {NoStop}%
\bibitem [{\citenamefont {Yamazaki}\ \emph {et~al.}(2023)\citenamefont
  {Yamazaki}, \citenamefont {Masuyama}, \citenamefont {Kojima},\ and\
  \citenamefont {Ohshima}}]{PhysRevApplied.20.L031001}%
  \BibitemOpen
  \bibfield  {author} {\bibinfo {author} {\bibfnamefont {Y.}~\bibnamefont
  {Yamazaki}}, \bibinfo {author} {\bibfnamefont {Y.}~\bibnamefont {Masuyama}},
  \bibinfo {author} {\bibfnamefont {K.}~\bibnamefont {Kojima}},\ and\ \bibinfo
  {author} {\bibfnamefont {T.}~\bibnamefont {Ohshima}},\ }\bibfield  {title}
  {\bibinfo {title} {Highly sensitive temperature sensing using the silicon
  vacancy in silicon carbide by simultaneously resonated optically detected
  magnetic resonance},\ }\href
  {https://doi.org/10.1103/PhysRevApplied.20.L031001} {\bibfield  {journal}
  {\bibinfo  {journal} {Phys. Rev. Appl.}\ }\textbf {\bibinfo {volume} {20}},\
  \bibinfo {pages} {L031001} (\bibinfo {year} {2023})}\BibitemShut {NoStop}%
\bibitem [{\citenamefont {Mathur}\ \emph {et~al.}(2022)\citenamefont {Mathur},
  \citenamefont {Mukherjee}, \citenamefont {Gao}, \citenamefont {Luo},
  \citenamefont {McCullian}, \citenamefont {Li}, \citenamefont {Vamivakas},\
  and\ \citenamefont {Fuchs}}]{NikhilMathur2022Esso}%
  \BibitemOpen
  \bibfield  {author} {\bibinfo {author} {\bibfnamefont {N.}~\bibnamefont
  {Mathur}}, \bibinfo {author} {\bibfnamefont {A.}~\bibnamefont {Mukherjee}},
  \bibinfo {author} {\bibfnamefont {X.}~\bibnamefont {Gao}}, \bibinfo {author}
  {\bibfnamefont {J.}~\bibnamefont {Luo}}, \bibinfo {author} {\bibfnamefont
  {B.~A.}\ \bibnamefont {McCullian}}, \bibinfo {author} {\bibfnamefont
  {T.}~\bibnamefont {Li}}, \bibinfo {author} {\bibfnamefont {A.~N.}\
  \bibnamefont {Vamivakas}},\ and\ \bibinfo {author} {\bibfnamefont {G.~D.}\
  \bibnamefont {Fuchs}},\ }\bibfield  {title} {\bibinfo {title} {Excited-state
  spin-resonance spectroscopy of {V}$_{{{{{{{{\rm{{B}}}}}}}}}}^{-}$ defect
  centers in hexagonal boron nitride},\ }\href
  {https://doi.org/10.1038/s41467-022-30772-z} {\bibfield  {journal} {\bibinfo
  {journal} {Nature Communications}\ }\textbf {\bibinfo {volume} {13}},\
  \bibinfo {pages} {3233} (\bibinfo {year} {2022})}\BibitemShut {NoStop}%
\bibitem [{\citenamefont {Doherty}\ \emph {et~al.}(2014)\citenamefont
  {Doherty}, \citenamefont {Struzhkin}, \citenamefont {Simpson}, \citenamefont
  {McGuinness}, \citenamefont {Meng}, \citenamefont {Stacey}, \citenamefont
  {Karle}, \citenamefont {Hemley}, \citenamefont {Manson}, \citenamefont
  {Hollenberg},\ and\ \citenamefont {Prawer}}]{PhysRevLett.112.047601}%
  \BibitemOpen
  \bibfield  {author} {\bibinfo {author} {\bibfnamefont {M.~W.}\ \bibnamefont
  {Doherty}}, \bibinfo {author} {\bibfnamefont {V.~V.}\ \bibnamefont
  {Struzhkin}}, \bibinfo {author} {\bibfnamefont {D.~A.}\ \bibnamefont
  {Simpson}}, \bibinfo {author} {\bibfnamefont {L.~P.}\ \bibnamefont
  {McGuinness}}, \bibinfo {author} {\bibfnamefont {Y.}~\bibnamefont {Meng}},
  \bibinfo {author} {\bibfnamefont {A.}~\bibnamefont {Stacey}}, \bibinfo
  {author} {\bibfnamefont {T.~J.}\ \bibnamefont {Karle}}, \bibinfo {author}
  {\bibfnamefont {R.~J.}\ \bibnamefont {Hemley}}, \bibinfo {author}
  {\bibfnamefont {N.~B.}\ \bibnamefont {Manson}}, \bibinfo {author}
  {\bibfnamefont {L.~C.~L.}\ \bibnamefont {Hollenberg}},\ and\ \bibinfo
  {author} {\bibfnamefont {S.}~\bibnamefont {Prawer}},\ }\bibfield  {title}
  {\bibinfo {title} {Electronic properties and metrology applications of the
  diamond {NV}$^{\ensuremath{-}}$ center under pressure},\ }\href
  {https://doi.org/10.1103/PhysRevLett.112.047601} {\bibfield  {journal}
  {\bibinfo  {journal} {Phys. Rev. Lett.}\ }\textbf {\bibinfo {volume} {112}},\
  \bibinfo {pages} {047601} (\bibinfo {year} {2014})}\BibitemShut {NoStop}%
\bibitem [{\citenamefont {Lyu}\ \emph {et~al.}(2022)\citenamefont {Lyu},
  \citenamefont {Tan}, \citenamefont {Wu}, \citenamefont {Zhang}, \citenamefont
  {Zhang}, \citenamefont {Mu}, \citenamefont {Z{\'u}{\~n}iga-P{\'e}rez},
  \citenamefont {Cai},\ and\ \citenamefont {Gao}}]{LyuXiaodan2022SQSw}%
  \BibitemOpen
  \bibfield  {author} {\bibinfo {author} {\bibfnamefont {X.}~\bibnamefont
  {Lyu}}, \bibinfo {author} {\bibfnamefont {Q.}~\bibnamefont {Tan}}, \bibinfo
  {author} {\bibfnamefont {L.}~\bibnamefont {Wu}}, \bibinfo {author}
  {\bibfnamefont {C.}~\bibnamefont {Zhang}}, \bibinfo {author} {\bibfnamefont
  {Z.}~\bibnamefont {Zhang}}, \bibinfo {author} {\bibfnamefont
  {Z.}~\bibnamefont {Mu}}, \bibinfo {author} {\bibfnamefont {J.}~\bibnamefont
  {Z{\'u}{\~n}iga-P{\'e}rez}}, \bibinfo {author} {\bibfnamefont
  {H.}~\bibnamefont {Cai}},\ and\ \bibinfo {author} {\bibfnamefont
  {W.}~\bibnamefont {Gao}},\ }\bibfield  {title} {\bibinfo {title} {Strain
  quantum sensing with spin defects in hexagonal boron nitride},\ }\href
  {https://doi.org/10.1021/acs.nanolett.2c01722} {\bibfield  {journal}
  {\bibinfo  {journal} {Nano Letters}\ }\textbf {\bibinfo {volume} {22}},\
  \bibinfo {pages} {6553} (\bibinfo {year} {2022})}\BibitemShut {NoStop}%
\bibitem [{\citenamefont {Yan}\ \emph {et~al.}(2018)\citenamefont {Yan},
  \citenamefont {Wang}, \citenamefont {Li}, \citenamefont {Cheng},
  \citenamefont {Cui}, \citenamefont {Liu}, \citenamefont {Xu}, \citenamefont
  {Li},\ and\ \citenamefont {Guo}}]{PhysRevApplied.10.044042}%
  \BibitemOpen
  \bibfield  {author} {\bibinfo {author} {\bibfnamefont {F.-F.}\ \bibnamefont
  {Yan}}, \bibinfo {author} {\bibfnamefont {J.-F.}\ \bibnamefont {Wang}},
  \bibinfo {author} {\bibfnamefont {Q.}~\bibnamefont {Li}}, \bibinfo {author}
  {\bibfnamefont {Z.-D.}\ \bibnamefont {Cheng}}, \bibinfo {author}
  {\bibfnamefont {J.-M.}\ \bibnamefont {Cui}}, \bibinfo {author} {\bibfnamefont
  {W.-Z.}\ \bibnamefont {Liu}}, \bibinfo {author} {\bibfnamefont {J.-S.}\
  \bibnamefont {Xu}}, \bibinfo {author} {\bibfnamefont {C.-F.}\ \bibnamefont
  {Li}},\ and\ \bibinfo {author} {\bibfnamefont {G.-C.}\ \bibnamefont {Guo}},\
  }\bibfield  {title} {\bibinfo {title} {Coherent control of defect spins in
  silicon carbide above 550 {K}},\ }\href
  {https://doi.org/10.1103/PhysRevApplied.10.044042} {\bibfield  {journal}
  {\bibinfo  {journal} {Phys. Rev. Appl.}\ }\textbf {\bibinfo {volume} {10}},\
  \bibinfo {pages} {044042} (\bibinfo {year} {2018})}\BibitemShut {NoStop}%
\bibitem [{\citenamefont {Fan}\ \emph {et~al.}(2024)\citenamefont {Fan},
  \citenamefont {Guo}, \citenamefont {Lin}, \citenamefont {Wang}, \citenamefont
  {Liu}, \citenamefont {Li},\ and\ \citenamefont
  {Liu}}]{10.1021/acs.nanolett.4c04359}%
  \BibitemOpen
  \bibfield  {author} {\bibinfo {author} {\bibfnamefont {J.-W.}\ \bibnamefont
  {Fan}}, \bibinfo {author} {\bibfnamefont {S.-W.}\ \bibnamefont {Guo}},
  \bibinfo {author} {\bibfnamefont {C.}~\bibnamefont {Lin}}, \bibinfo {author}
  {\bibfnamefont {N.}~\bibnamefont {Wang}}, \bibinfo {author} {\bibfnamefont
  {G.-Q.}\ \bibnamefont {Liu}}, \bibinfo {author} {\bibfnamefont
  {Q.}~\bibnamefont {Li}},\ and\ \bibinfo {author} {\bibfnamefont {R.-B.}\
  \bibnamefont {Liu}},\ }\bibfield  {title} {\bibinfo {title} {Quantum
  coherence control at temperatures up to 1400 k},\ }\href
  {https://doi.org/10.1021/acs.nanolett.4c04359} {\bibfield  {journal}
  {\bibinfo  {journal} {Nano Letters}\ }\textbf {\bibinfo {volume} {24}},\
  \bibinfo {pages} {14806} (\bibinfo {year} {2024})}\BibitemShut {NoStop}%
\bibitem [{\citenamefont {Liu}\ \emph {et~al.}(2022)\citenamefont {Liu},
  \citenamefont {Wang}, \citenamefont {Liu}, \citenamefont {Xu}, \citenamefont
  {Cui}, \citenamefont {Li}, \citenamefont {Zhou}, \citenamefont {Lin},
  \citenamefont {He}, \citenamefont {Xu}, \citenamefont {Wei}, \citenamefont
  {Liu}, \citenamefont {Wang}, \citenamefont {Hao}, \citenamefont {Ding},
  \citenamefont {Li}, \citenamefont {Liu}, \citenamefont {Li}, \citenamefont
  {You}, \citenamefont {Xu}, \citenamefont {Gregoryanz}, \citenamefont {Li},\
  and\ \citenamefont {Guo}}]{10.1021/acs.nanolett.2c03378}%
  \BibitemOpen
  \bibfield  {author} {\bibinfo {author} {\bibfnamefont {L.}~\bibnamefont
  {Liu}}, \bibinfo {author} {\bibfnamefont {J.-F.}\ \bibnamefont {Wang}},
  \bibinfo {author} {\bibfnamefont {X.-D.}\ \bibnamefont {Liu}}, \bibinfo
  {author} {\bibfnamefont {H.-A.}\ \bibnamefont {Xu}}, \bibinfo {author}
  {\bibfnamefont {J.-M.}\ \bibnamefont {Cui}}, \bibinfo {author} {\bibfnamefont
  {Q.}~\bibnamefont {Li}}, \bibinfo {author} {\bibfnamefont {J.-Y.}\
  \bibnamefont {Zhou}}, \bibinfo {author} {\bibfnamefont {W.-X.}\ \bibnamefont
  {Lin}}, \bibinfo {author} {\bibfnamefont {Z.-X.}\ \bibnamefont {He}},
  \bibinfo {author} {\bibfnamefont {W.}~\bibnamefont {Xu}}, \bibinfo {author}
  {\bibfnamefont {Y.}~\bibnamefont {Wei}}, \bibinfo {author} {\bibfnamefont
  {Z.-H.}\ \bibnamefont {Liu}}, \bibinfo {author} {\bibfnamefont
  {P.}~\bibnamefont {Wang}}, \bibinfo {author} {\bibfnamefont {Z.-H.}\
  \bibnamefont {Hao}}, \bibinfo {author} {\bibfnamefont {J.-F.}\ \bibnamefont
  {Ding}}, \bibinfo {author} {\bibfnamefont {H.-O.}\ \bibnamefont {Li}},
  \bibinfo {author} {\bibfnamefont {W.}~\bibnamefont {Liu}}, \bibinfo {author}
  {\bibfnamefont {H.}~\bibnamefont {Li}}, \bibinfo {author} {\bibfnamefont
  {L.}~\bibnamefont {You}}, \bibinfo {author} {\bibfnamefont {J.-S.}\
  \bibnamefont {Xu}}, \bibinfo {author} {\bibfnamefont {E.}~\bibnamefont
  {Gregoryanz}}, \bibinfo {author} {\bibfnamefont {C.-F.}\ \bibnamefont {Li}},\
  and\ \bibinfo {author} {\bibfnamefont {G.-C.}\ \bibnamefont {Guo}},\
  }\bibfield  {title} {\bibinfo {title} {Coherent control and magnetic
  detection of divacancy spins in silicon carbide at high pressures},\ }\href
  {https://doi.org/10.1021/acs.nanolett.2c03378} {\bibfield  {journal}
  {\bibinfo  {journal} {Nano Letters}\ }\textbf {\bibinfo {volume} {22}},\
  \bibinfo {pages} {9943} (\bibinfo {year} {2022})}\BibitemShut {NoStop}%
\bibitem [{\citenamefont {Quan}\ \emph {et~al.}(2023)\citenamefont {Quan},
  \citenamefont {Liu}, \citenamefont {Luo}, \citenamefont {Liu},\ and\
  \citenamefont {Wang}}]{Quan:23}%
  \BibitemOpen
  \bibfield  {author} {\bibinfo {author} {\bibfnamefont {W.-K.}\ \bibnamefont
  {Quan}}, \bibinfo {author} {\bibfnamefont {L.}~\bibnamefont {Liu}}, \bibinfo
  {author} {\bibfnamefont {Q.-Y.}\ \bibnamefont {Luo}}, \bibinfo {author}
  {\bibfnamefont {X.-D.}\ \bibnamefont {Liu}},\ and\ \bibinfo {author}
  {\bibfnamefont {J.-F.}\ \bibnamefont {Wang}},\ }\bibfield  {title} {\bibinfo
  {title} {Fiber-coupled silicon carbide divacancy magnetometer and
  thermometer},\ }\href {https://doi.org/10.1364/OE.483411} {\bibfield
  {journal} {\bibinfo  {journal} {Opt. Express}\ }\textbf {\bibinfo {volume}
  {31}},\ \bibinfo {pages} {15592} (\bibinfo {year} {2023})}\BibitemShut
  {NoStop}%
\bibitem [{\citenamefont {Li}\ \emph {et~al.}(2025)\citenamefont {Li},
  \citenamefont {Zhou}, \citenamefont {Li}, \citenamefont {Udvarhelyi},
  \citenamefont {Xu}, \citenamefont {Li}, \citenamefont {Huang}, \citenamefont
  {Guo},\ and\ \citenamefont {Gali}}]{Li2025}%
  \BibitemOpen
  \bibfield  {author} {\bibinfo {author} {\bibfnamefont {P.}~\bibnamefont
  {Li}}, \bibinfo {author} {\bibfnamefont {J.-Y.}\ \bibnamefont {Zhou}},
  \bibinfo {author} {\bibfnamefont {S.}~\bibnamefont {Li}}, \bibinfo {author}
  {\bibfnamefont {P.}~\bibnamefont {Udvarhelyi}}, \bibinfo {author}
  {\bibfnamefont {J.-S.}\ \bibnamefont {Xu}}, \bibinfo {author} {\bibfnamefont
  {C.-F.}\ \bibnamefont {Li}}, \bibinfo {author} {\bibfnamefont
  {B.}~\bibnamefont {Huang}}, \bibinfo {author} {\bibfnamefont {G.-C.}\
  \bibnamefont {Guo}},\ and\ \bibinfo {author} {\bibfnamefont {A.}~\bibnamefont
  {Gali}},\ }\bibfield  {title} {\bibinfo {title} {Non-invasive bioinert
  room-temperature quantum sensor from silicon carbide qubits},\ }\href
  {https://doi.org/10.1038/s41563-025-02382-9} {\bibfield  {journal} {\bibinfo
  {journal} {Nature Materials}\ }\textbf {\bibinfo {volume} {24}},\ \bibinfo
  {pages} {1913} (\bibinfo {year} {2025})}\BibitemShut {NoStop}%
\bibitem [{\citenamefont {Jelezko}\ \emph {et~al.}(2004)\citenamefont
  {Jelezko}, \citenamefont {Gaebel}, \citenamefont {Popa}, \citenamefont
  {Gruber},\ and\ \citenamefont {Wrachtrup}}]{PhysRevLett.92.076401}%
  \BibitemOpen
  \bibfield  {author} {\bibinfo {author} {\bibfnamefont {F.}~\bibnamefont
  {Jelezko}}, \bibinfo {author} {\bibfnamefont {T.}~\bibnamefont {Gaebel}},
  \bibinfo {author} {\bibfnamefont {I.}~\bibnamefont {Popa}}, \bibinfo {author}
  {\bibfnamefont {A.}~\bibnamefont {Gruber}},\ and\ \bibinfo {author}
  {\bibfnamefont {J.}~\bibnamefont {Wrachtrup}},\ }\bibfield  {title} {\bibinfo
  {title} {Observation of coherent oscillations in a single electron spin},\
  }\href {https://doi.org/10.1103/PhysRevLett.92.076401} {\bibfield  {journal}
  {\bibinfo  {journal} {Phys. Rev. Lett.}\ }\textbf {\bibinfo {volume} {92}},\
  \bibinfo {pages} {076401} (\bibinfo {year} {2004})}\BibitemShut {NoStop}%
\bibitem [{\citenamefont {Dutt}\ \emph {et~al.}(2007)\citenamefont {Dutt},
  \citenamefont {Childress}, \citenamefont {Jiang}, \citenamefont {Togan},
  \citenamefont {Maze}, \citenamefont {Jelezko}, \citenamefont {Zibrov},
  \citenamefont {Hemmer},\ and\ \citenamefont
  {Lukin}}]{doi:10.1126/science.1139831}%
  \BibitemOpen
  \bibfield  {author} {\bibinfo {author} {\bibfnamefont {M.~V.~G.}\
  \bibnamefont {Dutt}}, \bibinfo {author} {\bibfnamefont {L.}~\bibnamefont
  {Childress}}, \bibinfo {author} {\bibfnamefont {L.}~\bibnamefont {Jiang}},
  \bibinfo {author} {\bibfnamefont {E.}~\bibnamefont {Togan}}, \bibinfo
  {author} {\bibfnamefont {J.}~\bibnamefont {Maze}}, \bibinfo {author}
  {\bibfnamefont {F.}~\bibnamefont {Jelezko}}, \bibinfo {author} {\bibfnamefont
  {A.~S.}\ \bibnamefont {Zibrov}}, \bibinfo {author} {\bibfnamefont {P.~R.}\
  \bibnamefont {Hemmer}},\ and\ \bibinfo {author} {\bibfnamefont {M.~D.}\
  \bibnamefont {Lukin}},\ }\bibfield  {title} {\bibinfo {title} {Quantum
  register based on individual electronic and nuclear spin qubits in diamond},\
  }\href {https://doi.org/10.1126/science.1139831} {\bibfield  {journal}
  {\bibinfo  {journal} {Science}\ }\textbf {\bibinfo {volume} {316}},\ \bibinfo
  {pages} {1312} (\bibinfo {year} {2007})}\BibitemShut {NoStop}%
\bibitem [{\citenamefont {Thiering}\ and\ \citenamefont
  {Gali}(2018)}]{PhysRevB.98.085207}%
  \BibitemOpen
  \bibfield  {author} {\bibinfo {author} {\bibfnamefont {G.}~\bibnamefont
  {Thiering}}\ and\ \bibinfo {author} {\bibfnamefont {A.}~\bibnamefont
  {Gali}},\ }\bibfield  {title} {\bibinfo {title} {Theory of the optical
  spin-polarization loop of the nitrogen-vacancy center in diamond},\ }\href
  {https://doi.org/10.1103/PhysRevB.98.085207} {\bibfield  {journal} {\bibinfo
  {journal} {Phys. Rev. B}\ }\textbf {\bibinfo {volume} {98}},\ \bibinfo
  {pages} {085207} (\bibinfo {year} {2018})}\BibitemShut {NoStop}%
\bibitem [{\citenamefont {Christle}\ \emph {et~al.}(2017)\citenamefont
  {Christle}, \citenamefont {Klimov}, \citenamefont {de~las Casas},
  \citenamefont {Sz\'asz}, \citenamefont {Iv\'ady}, \citenamefont
  {Jokubavicius}, \citenamefont {Ul~Hassan}, \citenamefont {Syv\"aj\"arvi},
  \citenamefont {Koehl}, \citenamefont {Ohshima}, \citenamefont {Son},
  \citenamefont {Janz\'en}, \citenamefont {Gali},\ and\ \citenamefont
  {Awschalom}}]{PhysRevX.7.021046}%
  \BibitemOpen
  \bibfield  {author} {\bibinfo {author} {\bibfnamefont {D.~J.}\ \bibnamefont
  {Christle}}, \bibinfo {author} {\bibfnamefont {P.~V.}\ \bibnamefont
  {Klimov}}, \bibinfo {author} {\bibfnamefont {C.~F.}\ \bibnamefont {de~las
  Casas}}, \bibinfo {author} {\bibfnamefont {K.}~\bibnamefont {Sz\'asz}},
  \bibinfo {author} {\bibfnamefont {V.}~\bibnamefont {Iv\'ady}}, \bibinfo
  {author} {\bibfnamefont {V.}~\bibnamefont {Jokubavicius}}, \bibinfo {author}
  {\bibfnamefont {J.}~\bibnamefont {Ul~Hassan}}, \bibinfo {author}
  {\bibfnamefont {M.}~\bibnamefont {Syv\"aj\"arvi}}, \bibinfo {author}
  {\bibfnamefont {W.~F.}\ \bibnamefont {Koehl}}, \bibinfo {author}
  {\bibfnamefont {T.}~\bibnamefont {Ohshima}}, \bibinfo {author} {\bibfnamefont
  {N.~T.}\ \bibnamefont {Son}}, \bibinfo {author} {\bibfnamefont
  {E.}~\bibnamefont {Janz\'en}}, \bibinfo {author} {\bibfnamefont
  {A.}~\bibnamefont {Gali}},\ and\ \bibinfo {author} {\bibfnamefont {D.~D.}\
  \bibnamefont {Awschalom}},\ }\bibfield  {title} {\bibinfo {title} {Isolated
  spin qubits in {S}i{C} with a high-fidelity infrared spin-to-photon
  interface},\ }\href {https://doi.org/10.1103/PhysRevX.7.021046} {\bibfield
  {journal} {\bibinfo  {journal} {Phys. Rev. X}\ }\textbf {\bibinfo {volume}
  {7}},\ \bibinfo {pages} {021046} (\bibinfo {year} {2017})}\BibitemShut
  {NoStop}%
\bibitem [{\citenamefont {Bian}\ \emph {et~al.}(2025)\citenamefont {Bian},
  \citenamefont {Thiering},\ and\ \citenamefont
  {Gali}}]{PhysRevResearch.7.013320}%
  \BibitemOpen
  \bibfield  {author} {\bibinfo {author} {\bibfnamefont {G.}~\bibnamefont
  {Bian}}, \bibinfo {author} {\bibfnamefont {G.}~\bibnamefont {Thiering}},\
  and\ \bibinfo {author} {\bibfnamefont {A.}~\bibnamefont {Gali}},\ }\bibfield
  {title} {\bibinfo {title} {Theory of optical spin-polarization of axial
  divacancy and nitrogen-vacancy defects in 4{H}-{S}i{C}},\ }\href
  {https://doi.org/10.1103/PhysRevResearch.7.013320} {\bibfield  {journal}
  {\bibinfo  {journal} {Phys. Rev. Res.}\ }\textbf {\bibinfo {volume} {7}},\
  \bibinfo {pages} {013320} (\bibinfo {year} {2025})}\BibitemShut {NoStop}%
\bibitem [{\citenamefont {Lee}\ \emph {et~al.}(2025)\citenamefont {Lee},
  \citenamefont {Liu}, \citenamefont {Zhang}, \citenamefont {Kim},
  \citenamefont {Gong}, \citenamefont {Du}, \citenamefont {Pham}, \citenamefont
  {Poirier}, \citenamefont {Hao}, \citenamefont {Edgar}, \citenamefont {Kim},
  \citenamefont {Zu}, \citenamefont {Davis},\ and\ \citenamefont
  {Yao}}]{PhysRevLett.134.096202}%
  \BibitemOpen
  \bibfield  {author} {\bibinfo {author} {\bibfnamefont {W.}~\bibnamefont
  {Lee}}, \bibinfo {author} {\bibfnamefont {V.~S.}\ \bibnamefont {Liu}},
  \bibinfo {author} {\bibfnamefont {Z.}~\bibnamefont {Zhang}}, \bibinfo
  {author} {\bibfnamefont {S.}~\bibnamefont {Kim}}, \bibinfo {author}
  {\bibfnamefont {R.}~\bibnamefont {Gong}}, \bibinfo {author} {\bibfnamefont
  {X.}~\bibnamefont {Du}}, \bibinfo {author} {\bibfnamefont {K.}~\bibnamefont
  {Pham}}, \bibinfo {author} {\bibfnamefont {T.}~\bibnamefont {Poirier}},
  \bibinfo {author} {\bibfnamefont {Z.}~\bibnamefont {Hao}}, \bibinfo {author}
  {\bibfnamefont {J.~H.}\ \bibnamefont {Edgar}}, \bibinfo {author}
  {\bibfnamefont {P.}~\bibnamefont {Kim}}, \bibinfo {author} {\bibfnamefont
  {C.}~\bibnamefont {Zu}}, \bibinfo {author} {\bibfnamefont {E.~J.}\
  \bibnamefont {Davis}},\ and\ \bibinfo {author} {\bibfnamefont {N.~Y.}\
  \bibnamefont {Yao}},\ }\bibfield  {title} {\bibinfo {title} {Intrinsic
  high-fidelity spin polarization of charged vacancies in hexagonal boron
  nitride},\ }\href {https://doi.org/10.1103/PhysRevLett.134.096202} {\bibfield
   {journal} {\bibinfo  {journal} {Phys. Rev. Lett.}\ }\textbf {\bibinfo
  {volume} {134}},\ \bibinfo {pages} {096202} (\bibinfo {year}
  {2025})}\BibitemShut {NoStop}%
\bibitem [{\citenamefont {Nagy}\ \emph {et~al.}(2019)\citenamefont {Nagy},
  \citenamefont {Niethammer}, \citenamefont {Widmann}, \citenamefont {Chen},
  \citenamefont {Udvarhelyi}, \citenamefont {Bonato}, \citenamefont {Hassan},
  \citenamefont {Karhu}, \citenamefont {Ivanov}, \citenamefont {Son},
  \citenamefont {Maze}, \citenamefont {Ohshima}, \citenamefont {Soykal},
  \citenamefont {Gali}, \citenamefont {Lee}, \citenamefont {Kaiser},\ and\
  \citenamefont {Wrachtrup}}]{NagyRoland2019Hsao}%
  \BibitemOpen
  \bibfield  {author} {\bibinfo {author} {\bibfnamefont {R.}~\bibnamefont
  {Nagy}}, \bibinfo {author} {\bibfnamefont {M.}~\bibnamefont {Niethammer}},
  \bibinfo {author} {\bibfnamefont {M.}~\bibnamefont {Widmann}}, \bibinfo
  {author} {\bibfnamefont {Y.-C.}\ \bibnamefont {Chen}}, \bibinfo {author}
  {\bibfnamefont {P.}~\bibnamefont {Udvarhelyi}}, \bibinfo {author}
  {\bibfnamefont {C.}~\bibnamefont {Bonato}}, \bibinfo {author} {\bibfnamefont
  {J.~U.}\ \bibnamefont {Hassan}}, \bibinfo {author} {\bibfnamefont
  {R.}~\bibnamefont {Karhu}}, \bibinfo {author} {\bibfnamefont {I.~G.}\
  \bibnamefont {Ivanov}}, \bibinfo {author} {\bibfnamefont {N.~T.}\
  \bibnamefont {Son}}, \bibinfo {author} {\bibfnamefont {J.~R.}\ \bibnamefont
  {Maze}}, \bibinfo {author} {\bibfnamefont {T.}~\bibnamefont {Ohshima}},
  \bibinfo {author} {\bibfnamefont {{\"O}.~O.}\ \bibnamefont {Soykal}},
  \bibinfo {author} {\bibfnamefont {{\'A}.}~\bibnamefont {Gali}}, \bibinfo
  {author} {\bibfnamefont {S.-Y.}\ \bibnamefont {Lee}}, \bibinfo {author}
  {\bibfnamefont {F.}~\bibnamefont {Kaiser}},\ and\ \bibinfo {author}
  {\bibfnamefont {J.}~\bibnamefont {Wrachtrup}},\ }\bibfield  {title} {\bibinfo
  {title} {High-fidelity spin and optical control of single silicon-vacancy
  centres in silicon carbide},\ }\href
  {https://doi.org/10.1038/s41467-019-09873-9} {\bibfield  {journal} {\bibinfo
  {journal} {Nature Communications}\ }\textbf {\bibinfo {volume} {10}},\
  \bibinfo {pages} {1954} (\bibinfo {year} {2019})}\BibitemShut {NoStop}%
\bibitem [{\citenamefont {Park}\ \emph {et~al.}(2024)\citenamefont {Park},
  \citenamefont {Paik}, \citenamefont {Hwang}, \citenamefont {Liu},
  \citenamefont {Soykal}, \citenamefont {Wrachtrup},\ and\ \citenamefont
  {Lee}}]{PhysRevApplied.21.054005}%
  \BibitemOpen
  \bibfield  {author} {\bibinfo {author} {\bibfnamefont {J.}~\bibnamefont
  {Park}}, \bibinfo {author} {\bibfnamefont {S.}~\bibnamefont {Paik}}, \bibinfo
  {author} {\bibfnamefont {S.-J.}\ \bibnamefont {Hwang}}, \bibinfo {author}
  {\bibfnamefont {D.}~\bibnamefont {Liu}}, \bibinfo {author} {\bibfnamefont
  {{\"O}.~O.}\ \bibnamefont {Soykal}}, \bibinfo {author} {\bibfnamefont
  {J.}~\bibnamefont {Wrachtrup}},\ and\ \bibinfo {author} {\bibfnamefont
  {S.-Y.}\ \bibnamefont {Lee}},\ }\bibfield  {title} {\bibinfo {title}
  {Mechanism for selective initialization of silicon-vacancy spin qubits with
  {S} = 3/2 in silicon carbide},\ }\href
  {https://doi.org/10.1103/PhysRevApplied.21.054005} {\bibfield  {journal}
  {\bibinfo  {journal} {Phys. Rev. Appl.}\ }\textbf {\bibinfo {volume} {21}},\
  \bibinfo {pages} {054005} (\bibinfo {year} {2024})}\BibitemShut {NoStop}%
\bibitem [{\citenamefont {Singh}\ \emph {et~al.}(2022)\citenamefont {Singh},
  \citenamefont {Hollberg}, \citenamefont {Anisimov}, \citenamefont {Baranov},\
  and\ \citenamefont {Suter}}]{PhysRevResearch.4.023022}%
  \BibitemOpen
  \bibfield  {author} {\bibinfo {author} {\bibfnamefont {H.}~\bibnamefont
  {Singh}}, \bibinfo {author} {\bibfnamefont {M.~A.}\ \bibnamefont {Hollberg}},
  \bibinfo {author} {\bibfnamefont {A.~N.}\ \bibnamefont {Anisimov}}, \bibinfo
  {author} {\bibfnamefont {P.~G.}\ \bibnamefont {Baranov}},\ and\ \bibinfo
  {author} {\bibfnamefont {D.}~\bibnamefont {Suter}},\ }\bibfield  {title}
  {\bibinfo {title} {Multi-photon multi-quantum transitions in the
  spin-$\frac{3}{2}$ silicon-vacancy centers of {S}i{C}},\ }\href
  {https://doi.org/10.1103/PhysRevResearch.4.023022} {\bibfield  {journal}
  {\bibinfo  {journal} {Phys. Rev. Res.}\ }\textbf {\bibinfo {volume} {4}},\
  \bibinfo {pages} {023022} (\bibinfo {year} {2022})}\BibitemShut {NoStop}%
\bibitem [{\citenamefont {Patel}\ \emph
  {et~al.}(2024{\natexlab{a}})\citenamefont {Patel}, \citenamefont {Chowdhry},
  \citenamefont {Prabhakar}, \citenamefont {Rathi},\ and\ \citenamefont
  {Bhallamudi}}]{Patel2024}%
  \BibitemOpen
  \bibfield  {author} {\bibinfo {author} {\bibfnamefont {A.}~\bibnamefont
  {Patel}}, \bibinfo {author} {\bibfnamefont {Z.}~\bibnamefont {Chowdhry}},
  \bibinfo {author} {\bibfnamefont {A.}~\bibnamefont {Prabhakar}}, \bibinfo
  {author} {\bibfnamefont {A.}~\bibnamefont {Rathi}},\ and\ \bibinfo {author}
  {\bibfnamefont {V.~P.}\ \bibnamefont {Bhallamudi}},\ }\bibfield  {title}
  {\bibinfo {title} {Single and double quantum transitions in spin-mixed states
  under photo-excitation},\ }\href {https://doi.org/10.1038/s41598-024-73118-z}
  {\bibfield  {journal} {\bibinfo  {journal} {Scientific Reports}\ }\textbf
  {\bibinfo {volume} {14}},\ \bibinfo {pages} {22421} (\bibinfo {year}
  {2024}{\natexlab{a}})}\BibitemShut {NoStop}%
\bibitem [{\citenamefont {Fang}\ \emph {et~al.}(2013)\citenamefont {Fang},
  \citenamefont {Acosta}, \citenamefont {Santori}, \citenamefont {Huang},
  \citenamefont {Itoh}, \citenamefont {Watanabe}, \citenamefont {Shikata},\
  and\ \citenamefont {Beausoleil}}]{PhysRevLett.110.130802}%
  \BibitemOpen
  \bibfield  {author} {\bibinfo {author} {\bibfnamefont {K.}~\bibnamefont
  {Fang}}, \bibinfo {author} {\bibfnamefont {V.~M.}\ \bibnamefont {Acosta}},
  \bibinfo {author} {\bibfnamefont {C.}~\bibnamefont {Santori}}, \bibinfo
  {author} {\bibfnamefont {Z.}~\bibnamefont {Huang}}, \bibinfo {author}
  {\bibfnamefont {K.~M.}\ \bibnamefont {Itoh}}, \bibinfo {author}
  {\bibfnamefont {H.}~\bibnamefont {Watanabe}}, \bibinfo {author}
  {\bibfnamefont {S.}~\bibnamefont {Shikata}},\ and\ \bibinfo {author}
  {\bibfnamefont {R.~G.}\ \bibnamefont {Beausoleil}},\ }\bibfield  {title}
  {\bibinfo {title} {High-sensitivity magnetometry based on quantum beats in
  diamond nitrogen-vacancy centers},\ }\href
  {https://doi.org/10.1103/PhysRevLett.110.130802} {\bibfield  {journal}
  {\bibinfo  {journal} {Phys. Rev. Lett.}\ }\textbf {\bibinfo {volume} {110}},\
  \bibinfo {pages} {130802} (\bibinfo {year} {2013})}\BibitemShut {NoStop}%
\bibitem [{\citenamefont {Toyli}\ \emph {et~al.}(2013)\citenamefont {Toyli},
  \citenamefont {de~las Casas}, \citenamefont {Christle}, \citenamefont
  {Dobrovitski},\ and\ \citenamefont
  {Awschalom}}]{doi:10.1073/pnas.1306825110}%
  \BibitemOpen
  \bibfield  {author} {\bibinfo {author} {\bibfnamefont {D.~M.}\ \bibnamefont
  {Toyli}}, \bibinfo {author} {\bibfnamefont {C.~F.}\ \bibnamefont {de~las
  Casas}}, \bibinfo {author} {\bibfnamefont {D.~J.}\ \bibnamefont {Christle}},
  \bibinfo {author} {\bibfnamefont {V.~V.}\ \bibnamefont {Dobrovitski}},\ and\
  \bibinfo {author} {\bibfnamefont {D.~D.}\ \bibnamefont {Awschalom}},\
  }\bibfield  {title} {\bibinfo {title} {Fluorescence thermometry enhanced by
  the quantum coherence of single spins in diamond},\ }\href
  {https://doi.org/10.1073/pnas.1306825110} {\bibfield  {journal} {\bibinfo
  {journal} {Proceedings of the National Academy of Sciences}\ }\textbf
  {\bibinfo {volume} {110}},\ \bibinfo {pages} {8417} (\bibinfo {year}
  {2013})}\BibitemShut {NoStop}%
\bibitem [{\citenamefont {Mamin}\ \emph {et~al.}(2014)\citenamefont {Mamin},
  \citenamefont {Sherwood}, \citenamefont {Kim}, \citenamefont {Rettner},
  \citenamefont {Ohno}, \citenamefont {Awschalom},\ and\ \citenamefont
  {Rugar}}]{PhysRevLett.113.030803}%
  \BibitemOpen
  \bibfield  {author} {\bibinfo {author} {\bibfnamefont {H.~J.}\ \bibnamefont
  {Mamin}}, \bibinfo {author} {\bibfnamefont {M.~H.}\ \bibnamefont {Sherwood}},
  \bibinfo {author} {\bibfnamefont {M.}~\bibnamefont {Kim}}, \bibinfo {author}
  {\bibfnamefont {C.~T.}\ \bibnamefont {Rettner}}, \bibinfo {author}
  {\bibfnamefont {K.}~\bibnamefont {Ohno}}, \bibinfo {author} {\bibfnamefont
  {D.~D.}\ \bibnamefont {Awschalom}},\ and\ \bibinfo {author} {\bibfnamefont
  {D.}~\bibnamefont {Rugar}},\ }\bibfield  {title} {\bibinfo {title}
  {Multipulse double-quantum magnetometry with near-surface nitrogen-vacancy
  centers},\ }\href {https://doi.org/10.1103/PhysRevLett.113.030803} {\bibfield
   {journal} {\bibinfo  {journal} {Phys. Rev. Lett.}\ }\textbf {\bibinfo
  {volume} {113}},\ \bibinfo {pages} {030803} (\bibinfo {year}
  {2014})}\BibitemShut {NoStop}%
\bibitem [{\citenamefont {Bauch}\ \emph {et~al.}(2018)\citenamefont {Bauch},
  \citenamefont {Hart}, \citenamefont {Schloss}, \citenamefont {Turner},
  \citenamefont {Barry}, \citenamefont {Kehayias}, \citenamefont {Singh},\ and\
  \citenamefont {Walsworth}}]{PhysRevX.8.031025}%
  \BibitemOpen
  \bibfield  {author} {\bibinfo {author} {\bibfnamefont {E.}~\bibnamefont
  {Bauch}}, \bibinfo {author} {\bibfnamefont {C.~A.}\ \bibnamefont {Hart}},
  \bibinfo {author} {\bibfnamefont {J.~M.}\ \bibnamefont {Schloss}}, \bibinfo
  {author} {\bibfnamefont {M.~J.}\ \bibnamefont {Turner}}, \bibinfo {author}
  {\bibfnamefont {J.~F.}\ \bibnamefont {Barry}}, \bibinfo {author}
  {\bibfnamefont {P.}~\bibnamefont {Kehayias}}, \bibinfo {author}
  {\bibfnamefont {S.}~\bibnamefont {Singh}},\ and\ \bibinfo {author}
  {\bibfnamefont {R.~L.}\ \bibnamefont {Walsworth}},\ }\bibfield  {title}
  {\bibinfo {title} {Ultralong dephasing times in solid-state spin ensembles
  via quantum control},\ }\href {https://doi.org/10.1103/PhysRevX.8.031025}
  {\bibfield  {journal} {\bibinfo  {journal} {Phys. Rev. X}\ }\textbf {\bibinfo
  {volume} {8}},\ \bibinfo {pages} {031025} (\bibinfo {year}
  {2018})}\BibitemShut {NoStop}%
\bibitem [{\citenamefont {Ru}\ \emph {et~al.}(2026)\citenamefont {Ru},
  \citenamefont {Rasmita}, \citenamefont {Chen}, \citenamefont {Yang},
  \citenamefont {Lyu}, \citenamefont {Cernansky}, \citenamefont {Teo},
  \citenamefont {Z{\'u}{\~n}iga-P{\'e}rez}, \citenamefont {Jelezko},\ and\
  \citenamefont {Gao}}]{hmk5-d2dj}%
  \BibitemOpen
  \bibfield  {author} {\bibinfo {author} {\bibfnamefont {S.}~\bibnamefont
  {Ru}}, \bibinfo {author} {\bibfnamefont {A.}~\bibnamefont {Rasmita}},
  \bibinfo {author} {\bibfnamefont {J.}~\bibnamefont {Chen}}, \bibinfo {author}
  {\bibfnamefont {Y.}~\bibnamefont {Yang}}, \bibinfo {author} {\bibfnamefont
  {X.}~\bibnamefont {Lyu}}, \bibinfo {author} {\bibfnamefont {R.}~\bibnamefont
  {Cernansky}}, \bibinfo {author} {\bibfnamefont {E.~H.~T.}\ \bibnamefont
  {Teo}}, \bibinfo {author} {\bibfnamefont {J.}~\bibnamefont
  {Z{\'u}{\~n}iga-P{\'e}rez}}, \bibinfo {author} {\bibfnamefont
  {F.}~\bibnamefont {Jelezko}},\ and\ \bibinfo {author} {\bibfnamefont
  {W.}~\bibnamefont {Gao}},\ }\bibfield  {title} {\bibinfo {title}
  {Double-quantum-enhanced coherent control and magnetic sensing of spin
  defects in hexagonal boron nitride},\ }\href
  {https://doi.org/10.1103/hmk5-d2dj} {\bibfield  {journal} {\bibinfo
  {journal} {Phys. Rev. Appl.}\ }\textbf {\bibinfo {volume} {26}},\ \bibinfo
  {pages} {054072} (\bibinfo {year} {2026})}\BibitemShut {NoStop}%
\bibitem [{\citenamefont {Dr\'eau}\ \emph {et~al.}(2011)\citenamefont
  {Dr\'eau}, \citenamefont {Lesik}, \citenamefont {Rondin}, \citenamefont
  {Spinicelli}, \citenamefont {Arcizet}, \citenamefont {Roch},\ and\
  \citenamefont {Jacques}}]{PhysRevB.84.195204}%
  \BibitemOpen
  \bibfield  {author} {\bibinfo {author} {\bibfnamefont {A.}~\bibnamefont
  {Dr\'eau}}, \bibinfo {author} {\bibfnamefont {M.}~\bibnamefont {Lesik}},
  \bibinfo {author} {\bibfnamefont {L.}~\bibnamefont {Rondin}}, \bibinfo
  {author} {\bibfnamefont {P.}~\bibnamefont {Spinicelli}}, \bibinfo {author}
  {\bibfnamefont {O.}~\bibnamefont {Arcizet}}, \bibinfo {author} {\bibfnamefont
  {J.-F.}\ \bibnamefont {Roch}},\ and\ \bibinfo {author} {\bibfnamefont
  {V.}~\bibnamefont {Jacques}},\ }\bibfield  {title} {\bibinfo {title}
  {Avoiding power broadening in optically detected magnetic resonance of single
  {NV} defects for enhanced dc magnetic field sensitivity},\ }\href
  {https://doi.org/10.1103/PhysRevB.84.195204} {\bibfield  {journal} {\bibinfo
  {journal} {Phys. Rev. B}\ }\textbf {\bibinfo {volume} {84}},\ \bibinfo
  {pages} {195204} (\bibinfo {year} {2011})}\BibitemShut {NoStop}%
\bibitem [{\citenamefont {Kanai}\ \emph {et~al.}(2022)\citenamefont {Kanai},
  \citenamefont {Heremans}, \citenamefont {Seo}, \citenamefont {Wolfowicz},
  \citenamefont {Anderson}, \citenamefont {Sullivan}, \citenamefont {Onizhuk},
  \citenamefont {Galli}, \citenamefont {Awschalom},\ and\ \citenamefont
  {Ohno}}]{doi:10.1073/pnas.2121808119}%
  \BibitemOpen
  \bibfield  {author} {\bibinfo {author} {\bibfnamefont {S.}~\bibnamefont
  {Kanai}}, \bibinfo {author} {\bibfnamefont {F.~J.}\ \bibnamefont {Heremans}},
  \bibinfo {author} {\bibfnamefont {H.}~\bibnamefont {Seo}}, \bibinfo {author}
  {\bibfnamefont {G.}~\bibnamefont {Wolfowicz}}, \bibinfo {author}
  {\bibfnamefont {C.~P.}\ \bibnamefont {Anderson}}, \bibinfo {author}
  {\bibfnamefont {S.~E.}\ \bibnamefont {Sullivan}}, \bibinfo {author}
  {\bibfnamefont {M.}~\bibnamefont {Onizhuk}}, \bibinfo {author} {\bibfnamefont
  {G.}~\bibnamefont {Galli}}, \bibinfo {author} {\bibfnamefont {D.~D.}\
  \bibnamefont {Awschalom}},\ and\ \bibinfo {author} {\bibfnamefont
  {H.}~\bibnamefont {Ohno}},\ }\bibfield  {title} {\bibinfo {title}
  {Generalized scaling of spin qubit coherence in over 12,000 host materials},\
  }\href {https://doi.org/10.1073/pnas.2121808119} {\bibfield  {journal}
  {\bibinfo  {journal} {Proceedings of the National Academy of Sciences}\
  }\textbf {\bibinfo {volume} {119}},\ \bibinfo {pages} {e2121808119} (\bibinfo
  {year} {2022})}\BibitemShut {NoStop}%
\bibitem [{\citenamefont {Lekavicius}\ \emph {et~al.}(2022)\citenamefont
  {Lekavicius}, \citenamefont {Myers-Ward}, \citenamefont {Pennachio},
  \citenamefont {Hajzus}, \citenamefont {Gaskill}, \citenamefont {Purdy},
  \citenamefont {Yeats}, \citenamefont {Brereton}, \citenamefont {Glaser},
  \citenamefont {Reinecke},\ and\ \citenamefont
  {Carter}}]{PRXQuantum.3.010343}%
  \BibitemOpen
  \bibfield  {author} {\bibinfo {author} {\bibfnamefont {I.}~\bibnamefont
  {Lekavicius}}, \bibinfo {author} {\bibfnamefont {R.}~\bibnamefont
  {Myers-Ward}}, \bibinfo {author} {\bibfnamefont {D.}~\bibnamefont
  {Pennachio}}, \bibinfo {author} {\bibfnamefont {J.}~\bibnamefont {Hajzus}},
  \bibinfo {author} {\bibfnamefont {D.}~\bibnamefont {Gaskill}}, \bibinfo
  {author} {\bibfnamefont {A.}~\bibnamefont {Purdy}}, \bibinfo {author}
  {\bibfnamefont {A.}~\bibnamefont {Yeats}}, \bibinfo {author} {\bibfnamefont
  {P.}~\bibnamefont {Brereton}}, \bibinfo {author} {\bibfnamefont
  {E.}~\bibnamefont {Glaser}}, \bibinfo {author} {\bibfnamefont
  {T.}~\bibnamefont {Reinecke}},\ and\ \bibinfo {author} {\bibfnamefont
  {S.}~\bibnamefont {Carter}},\ }\bibfield  {title} {\bibinfo {title} {Orders
  of magnitude improvement in coherence of silicon-vacancy ensembles in
  isotopically purified $4\mathrm{H}$-$\mathrm{SiC}$},\ }\href
  {https://doi.org/10.1103/PRXQuantum.3.010343} {\bibfield  {journal} {\bibinfo
   {journal} {PRX Quantum}\ }\textbf {\bibinfo {volume} {3}},\ \bibinfo {pages}
  {010343} (\bibinfo {year} {2022})}\BibitemShut {NoStop}%
\bibitem [{\citenamefont {Carter}\ \emph {et~al.}(2025)\citenamefont {Carter},
  \citenamefont {Tathfif}, \citenamefont {Burgess}, \citenamefont {VanMil},
  \citenamefont {Debata},\ and\ \citenamefont {Dev}}]{ld1v-b696}%
  \BibitemOpen
  \bibfield  {author} {\bibinfo {author} {\bibfnamefont {S.~G.}\ \bibnamefont
  {Carter}}, \bibinfo {author} {\bibfnamefont {I.}~\bibnamefont {Tathfif}},
  \bibinfo {author} {\bibfnamefont {C.}~\bibnamefont {Burgess}}, \bibinfo
  {author} {\bibfnamefont {B.}~\bibnamefont {VanMil}}, \bibinfo {author}
  {\bibfnamefont {S.}~\bibnamefont {Debata}},\ and\ \bibinfo {author}
  {\bibfnamefont {P.}~\bibnamefont {Dev}},\ }\bibfield  {title} {\bibinfo
  {title} {Influence of nitrogen doping and annealing on the silicon vacancy in
  4{H}$\text{\ensuremath{-}}${S}i{C}},\ }\href
  {https://doi.org/10.1103/ld1v-b696} {\bibfield  {journal} {\bibinfo
  {journal} {Phys. Rev. B}\ }\textbf {\bibinfo {volume} {112}},\ \bibinfo
  {pages} {085209} (\bibinfo {year} {2025})}\BibitemShut {NoStop}%
\bibitem [{\citenamefont {S\"orman}\ \emph {et~al.}(2000)\citenamefont
  {S\"orman}, \citenamefont {Son}, \citenamefont {Chen}, \citenamefont
  {Kordina}, \citenamefont {Hallin},\ and\ \citenamefont
  {Janz\'en}}]{PhysRevB.61.2613}%
  \BibitemOpen
  \bibfield  {author} {\bibinfo {author} {\bibfnamefont {E.}~\bibnamefont
  {S\"orman}}, \bibinfo {author} {\bibfnamefont {N.~T.}\ \bibnamefont {Son}},
  \bibinfo {author} {\bibfnamefont {W.~M.}\ \bibnamefont {Chen}}, \bibinfo
  {author} {\bibfnamefont {O.}~\bibnamefont {Kordina}}, \bibinfo {author}
  {\bibfnamefont {C.}~\bibnamefont {Hallin}},\ and\ \bibinfo {author}
  {\bibfnamefont {E.}~\bibnamefont {Janz\'en}},\ }\bibfield  {title} {\bibinfo
  {title} {Silicon vacancy related defect in 4{H} and 6{H} {S}i{C}},\ }\href
  {https://doi.org/10.1103/PhysRevB.61.2613} {\bibfield  {journal} {\bibinfo
  {journal} {Phys. Rev. B}\ }\textbf {\bibinfo {volume} {61}},\ \bibinfo
  {pages} {2613} (\bibinfo {year} {2000})}\BibitemShut {NoStop}%
\bibitem [{\citenamefont {von Bardeleben}\ \emph {et~al.}(2000)\citenamefont
  {von Bardeleben}, \citenamefont {Cantin}, \citenamefont {Vickridge},\ and\
  \citenamefont {Battistig}}]{PhysRevB.62.10126}%
  \BibitemOpen
  \bibfield  {author} {\bibinfo {author} {\bibfnamefont {H.~J.}\ \bibnamefont
  {von Bardeleben}}, \bibinfo {author} {\bibfnamefont {J.~L.}\ \bibnamefont
  {Cantin}}, \bibinfo {author} {\bibfnamefont {I.}~\bibnamefont {Vickridge}},\
  and\ \bibinfo {author} {\bibfnamefont {G.}~\bibnamefont {Battistig}},\
  }\bibfield  {title} {\bibinfo {title} {Proton-implantation-induced defects in
  n-type $6{H}$- and 4${H}\text{\ensuremath{-}}${S}i{C}: An electron
  paramagnetic resonance study},\ }\href
  {https://doi.org/10.1103/PhysRevB.62.10126} {\bibfield  {journal} {\bibinfo
  {journal} {Phys. Rev. B}\ }\textbf {\bibinfo {volume} {62}},\ \bibinfo
  {pages} {10126} (\bibinfo {year} {2000})}\BibitemShut {NoStop}%
\bibitem [{\citenamefont {Mizuochi}\ \emph {et~al.}(2002)\citenamefont
  {Mizuochi}, \citenamefont {Yamasaki}, \citenamefont {Takizawa}, \citenamefont
  {Morishita}, \citenamefont {Ohshima}, \citenamefont {Itoh},\ and\
  \citenamefont {Isoya}}]{PhysRevB.66.235202}%
  \BibitemOpen
  \bibfield  {author} {\bibinfo {author} {\bibfnamefont {N.}~\bibnamefont
  {Mizuochi}}, \bibinfo {author} {\bibfnamefont {S.}~\bibnamefont {Yamasaki}},
  \bibinfo {author} {\bibfnamefont {H.}~\bibnamefont {Takizawa}}, \bibinfo
  {author} {\bibfnamefont {N.}~\bibnamefont {Morishita}}, \bibinfo {author}
  {\bibfnamefont {T.}~\bibnamefont {Ohshima}}, \bibinfo {author} {\bibfnamefont
  {H.}~\bibnamefont {Itoh}},\ and\ \bibinfo {author} {\bibfnamefont
  {J.}~\bibnamefont {Isoya}},\ }\bibfield  {title} {\bibinfo {title}
  {Continuous-wave and pulsed {EPR} study of the negatively charged silicon
  vacancy with ${S}=\frac{3}{2}$ and ${C}_{3v}$ symmetry in $n$-type
  $4{H}\ensuremath{-}\mathrm{SiC}$},\ }\href
  {https://doi.org/10.1103/PhysRevB.66.235202} {\bibfield  {journal} {\bibinfo
  {journal} {Phys. Rev. B}\ }\textbf {\bibinfo {volume} {66}},\ \bibinfo
  {pages} {235202} (\bibinfo {year} {2002})}\BibitemShut {NoStop}%
\bibitem [{\citenamefont {Carter}\ \emph {et~al.}(2015)\citenamefont {Carter},
  \citenamefont {Soykal}, \citenamefont {Dev}, \citenamefont {Economou},\ and\
  \citenamefont {Glaser}}]{PhysRevB.92.161202}%
  \BibitemOpen
  \bibfield  {author} {\bibinfo {author} {\bibfnamefont {S.~G.}\ \bibnamefont
  {Carter}}, \bibinfo {author} {\bibfnamefont {{\"O}.~O.}\ \bibnamefont
  {Soykal}}, \bibinfo {author} {\bibfnamefont {P.}~\bibnamefont {Dev}},
  \bibinfo {author} {\bibfnamefont {S.~E.}\ \bibnamefont {Economou}},\ and\
  \bibinfo {author} {\bibfnamefont {E.~R.}\ \bibnamefont {Glaser}},\ }\bibfield
   {title} {\bibinfo {title} {Spin coherence and echo modulation of the silicon
  vacancy in $4{H}\ensuremath{-}\mathrm{SiC}$ at room temperature},\ }\href
  {https://doi.org/10.1103/PhysRevB.92.161202} {\bibfield  {journal} {\bibinfo
  {journal} {Phys. Rev. B}\ }\textbf {\bibinfo {volume} {92}},\ \bibinfo
  {pages} {161202(R)} (\bibinfo {year} {2015})}\BibitemShut {NoStop}%
\bibitem [{\citenamefont {Soykal}\ \emph {et~al.}(2016)\citenamefont {Soykal},
  \citenamefont {Dev},\ and\ \citenamefont {Economou}}]{PhysRevB.93.081207}%
  \BibitemOpen
  \bibfield  {author} {\bibinfo {author} {\bibfnamefont {{\"O}.~O.}\
  \bibnamefont {Soykal}}, \bibinfo {author} {\bibfnamefont {P.}~\bibnamefont
  {Dev}},\ and\ \bibinfo {author} {\bibfnamefont {S.~E.}\ \bibnamefont
  {Economou}},\ }\bibfield  {title} {\bibinfo {title} {Silicon vacancy center
  in $4{H}$-{S}i{C}: Electronic structure and spin-photon interfaces},\ }\href
  {https://doi.org/10.1103/PhysRevB.93.081207} {\bibfield  {journal} {\bibinfo
  {journal} {Phys. Rev. B}\ }\textbf {\bibinfo {volume} {93}},\ \bibinfo
  {pages} {081207} (\bibinfo {year} {2016})}\BibitemShut {NoStop}%
\bibitem [{\citenamefont {Simin}\ \emph {et~al.}(2016)\citenamefont {Simin},
  \citenamefont {Soltamov}, \citenamefont {Poshakinskiy}, \citenamefont
  {Anisimov}, \citenamefont {Babunts}, \citenamefont {Tolmachev}, \citenamefont
  {Mokhov}, \citenamefont {Trupke}, \citenamefont {Tarasenko}, \citenamefont
  {Sperlich}, \citenamefont {Baranov}, \citenamefont {Dyakonov},\ and\
  \citenamefont {Astakhov}}]{PhysRevX.6.031014}%
  \BibitemOpen
  \bibfield  {author} {\bibinfo {author} {\bibfnamefont {D.}~\bibnamefont
  {Simin}}, \bibinfo {author} {\bibfnamefont {V.~A.}\ \bibnamefont {Soltamov}},
  \bibinfo {author} {\bibfnamefont {A.~V.}\ \bibnamefont {Poshakinskiy}},
  \bibinfo {author} {\bibfnamefont {A.~N.}\ \bibnamefont {Anisimov}}, \bibinfo
  {author} {\bibfnamefont {R.~A.}\ \bibnamefont {Babunts}}, \bibinfo {author}
  {\bibfnamefont {D.~O.}\ \bibnamefont {Tolmachev}}, \bibinfo {author}
  {\bibfnamefont {E.~N.}\ \bibnamefont {Mokhov}}, \bibinfo {author}
  {\bibfnamefont {M.}~\bibnamefont {Trupke}}, \bibinfo {author} {\bibfnamefont
  {S.~A.}\ \bibnamefont {Tarasenko}}, \bibinfo {author} {\bibfnamefont
  {A.}~\bibnamefont {Sperlich}}, \bibinfo {author} {\bibfnamefont {P.~G.}\
  \bibnamefont {Baranov}}, \bibinfo {author} {\bibfnamefont {V.}~\bibnamefont
  {Dyakonov}},\ and\ \bibinfo {author} {\bibfnamefont {G.~V.}\ \bibnamefont
  {Astakhov}},\ }\bibfield  {title} {\bibinfo {title} {All-optical dc nanotesla
  magnetometry using silicon vacancy fine structure in isotopically purified
  silicon carbide},\ }\href {https://doi.org/10.1103/PhysRevX.6.031014}
  {\bibfield  {journal} {\bibinfo  {journal} {Phys. Rev. X}\ }\textbf {\bibinfo
  {volume} {6}},\ \bibinfo {pages} {031014} (\bibinfo {year}
  {2016})}\BibitemShut {NoStop}%
\bibitem [{\citenamefont {Sosnovsky}\ and\ \citenamefont
  {Ivanov}(2021)}]{PhysRevB.103.014403}%
  \BibitemOpen
  \bibfield  {author} {\bibinfo {author} {\bibfnamefont {D.~V.}\ \bibnamefont
  {Sosnovsky}}\ and\ \bibinfo {author} {\bibfnamefont {K.~L.}\ \bibnamefont
  {Ivanov}},\ }\bibfield  {title} {\bibinfo {title} {Level-crossing induced
  spin phenomena in {S}i{C}: A theoretical study},\ }\href
  {https://doi.org/10.1103/PhysRevB.103.014403} {\bibfield  {journal} {\bibinfo
   {journal} {Phys. Rev. B}\ }\textbf {\bibinfo {volume} {103}},\ \bibinfo
  {pages} {014403} (\bibinfo {year} {2021})}\BibitemShut {NoStop}%
\bibitem [{\citenamefont {Gorini}\ \emph {et~al.}(1976)\citenamefont {Gorini},
  \citenamefont {Kossakowski},\ and\ \citenamefont
  {Sudarshan}}]{GoriniVittorio1976Cpds}%
  \BibitemOpen
  \bibfield  {author} {\bibinfo {author} {\bibfnamefont {V.}~\bibnamefont
  {Gorini}}, \bibinfo {author} {\bibfnamefont {A.}~\bibnamefont
  {Kossakowski}},\ and\ \bibinfo {author} {\bibfnamefont {E.~C.~G.}\
  \bibnamefont {Sudarshan}},\ }\bibfield  {title} {\bibinfo {title} {Completely
  positive dynamical semigroups of {N}-level systems},\ }\href
  {https://doi.org/10.1063/1.522979} {\bibfield  {journal} {\bibinfo  {journal}
  {Journal of Mathematical Physics}\ }\textbf {\bibinfo {volume} {17}},\
  \bibinfo {pages} {821} (\bibinfo {year} {1976})}\BibitemShut {NoStop}%
\bibitem [{\citenamefont {Lindblad}(1976)}]{LindbladG.1976Otgo}%
  \BibitemOpen
  \bibfield  {author} {\bibinfo {author} {\bibfnamefont {G.}~\bibnamefont
  {Lindblad}},\ }\bibfield  {title} {\bibinfo {title} {On the generators of
  quantum dynamical semigroups},\ }\href
  {https://doi.org/doi.org/10.1007/BF01608499} {\bibfield  {journal} {\bibinfo
  {journal} {Communications in Mathematical Physics}\ }\textbf {\bibinfo
  {volume} {48}},\ \bibinfo {pages} {119} (\bibinfo {year} {1976})}\BibitemShut
  {NoStop}%
\bibitem [{\citenamefont {Breuer}\ and\ \citenamefont
  {Petruccione}(2007)}]{10.1093/acprof:oso/9780199213900.001.0001}%
  \BibitemOpen
  \bibfield  {author} {\bibinfo {author} {\bibfnamefont {H.-P.}\ \bibnamefont
  {Breuer}}\ and\ \bibinfo {author} {\bibfnamefont {F.}~\bibnamefont
  {Petruccione}},\ }\href
  {https://doi.org/10.1093/acprof:oso/9780199213900.001.0001} {\emph {\bibinfo
  {title} {{The Theory of Open Quantum Systems}}}}\ (\bibinfo  {publisher}
  {Oxford University Press},\ \bibinfo {year} {2007})\BibitemShut {NoStop}%
\bibitem [{\citenamefont {Hain}\ \emph {et~al.}(2014)\citenamefont {Hain},
  \citenamefont {Fuchs}, \citenamefont {Soltamov}, \citenamefont {Baranov},
  \citenamefont {Astakhov}, \citenamefont {Hertel},\ and\ \citenamefont
  {Dyakonov}}]{10.1063/1.4870456}%
  \BibitemOpen
  \bibfield  {author} {\bibinfo {author} {\bibfnamefont {T.~C.}\ \bibnamefont
  {Hain}}, \bibinfo {author} {\bibfnamefont {F.}~\bibnamefont {Fuchs}},
  \bibinfo {author} {\bibfnamefont {V.~A.}\ \bibnamefont {Soltamov}}, \bibinfo
  {author} {\bibfnamefont {P.~G.}\ \bibnamefont {Baranov}}, \bibinfo {author}
  {\bibfnamefont {G.~V.}\ \bibnamefont {Astakhov}}, \bibinfo {author}
  {\bibfnamefont {T.}~\bibnamefont {Hertel}},\ and\ \bibinfo {author}
  {\bibfnamefont {V.}~\bibnamefont {Dyakonov}},\ }\bibfield  {title} {\bibinfo
  {title} {Excitation and recombination dynamics of vacancy-related spin
  centers in silicon carbide},\ }\href {https://doi.org/10.1063/1.4870456}
  {\bibfield  {journal} {\bibinfo  {journal} {Journal of Applied Physics}\
  }\textbf {\bibinfo {volume} {115}},\ \bibinfo {pages} {133508} (\bibinfo
  {year} {2014})}\BibitemShut {NoStop}%
\bibitem [{\citenamefont {Fuchs}\ \emph {et~al.}(2015)\citenamefont {Fuchs},
  \citenamefont {Stender}, \citenamefont {Trupke}, \citenamefont {Simin},
  \citenamefont {Pflaum}, \citenamefont {Dyakonov},\ and\ \citenamefont
  {Astakhov}}]{Fuchs2015}%
  \BibitemOpen
  \bibfield  {author} {\bibinfo {author} {\bibfnamefont {F.}~\bibnamefont
  {Fuchs}}, \bibinfo {author} {\bibfnamefont {B.}~\bibnamefont {Stender}},
  \bibinfo {author} {\bibfnamefont {M.}~\bibnamefont {Trupke}}, \bibinfo
  {author} {\bibfnamefont {D.}~\bibnamefont {Simin}}, \bibinfo {author}
  {\bibfnamefont {J.}~\bibnamefont {Pflaum}}, \bibinfo {author} {\bibfnamefont
  {V.}~\bibnamefont {Dyakonov}},\ and\ \bibinfo {author} {\bibfnamefont
  {G.~V.}\ \bibnamefont {Astakhov}},\ }\bibfield  {title} {\bibinfo {title}
  {Engineering near-infrared single-photon emitters with optically active spins
  in ultrapure silicon carbide},\ }\href {https://doi.org/10.1038/ncomms8578}
  {\bibfield  {journal} {\bibinfo  {journal} {Nature Communications}\ }\textbf
  {\bibinfo {volume} {6}},\ \bibinfo {pages} {7578} (\bibinfo {year}
  {2015})}\BibitemShut {NoStop}%
\bibitem [{\citenamefont {Dong}\ \emph {et~al.}(2019)\citenamefont {Dong},
  \citenamefont {Doherty},\ and\ \citenamefont
  {Economou}}]{PhysRevB.99.184102}%
  \BibitemOpen
  \bibfield  {author} {\bibinfo {author} {\bibfnamefont {W.}~\bibnamefont
  {Dong}}, \bibinfo {author} {\bibfnamefont {M.~W.}\ \bibnamefont {Doherty}},\
  and\ \bibinfo {author} {\bibfnamefont {S.~E.}\ \bibnamefont {Economou}},\
  }\bibfield  {title} {\bibinfo {title} {Spin polarization through intersystem
  crossing in the silicon vacancy of silicon carbide},\ }\href
  {https://doi.org/10.1103/PhysRevB.99.184102} {\bibfield  {journal} {\bibinfo
  {journal} {Phys. Rev. B}\ }\textbf {\bibinfo {volume} {99}},\ \bibinfo
  {pages} {184102} (\bibinfo {year} {2019})}\BibitemShut {NoStop}%
\bibitem [{\citenamefont {Liu}\ \emph {et~al.}(2024)\citenamefont {Liu},
  \citenamefont {Kaiser}, \citenamefont {Bushmakin}, \citenamefont
  {Hesselmeier}, \citenamefont {Steidl}, \citenamefont {Ohshima}, \citenamefont
  {Son}, \citenamefont {Ul-Hassan}, \citenamefont {Soykal},\ and\ \citenamefont
  {Wrachtrup}}]{LiuDi2024Tsvc}%
  \BibitemOpen
  \bibfield  {author} {\bibinfo {author} {\bibfnamefont {D.}~\bibnamefont
  {Liu}}, \bibinfo {author} {\bibfnamefont {F.}~\bibnamefont {Kaiser}},
  \bibinfo {author} {\bibfnamefont {V.}~\bibnamefont {Bushmakin}}, \bibinfo
  {author} {\bibfnamefont {E.}~\bibnamefont {Hesselmeier}}, \bibinfo {author}
  {\bibfnamefont {T.}~\bibnamefont {Steidl}}, \bibinfo {author} {\bibfnamefont
  {T.}~\bibnamefont {Ohshima}}, \bibinfo {author} {\bibfnamefont {N.~T.}\
  \bibnamefont {Son}}, \bibinfo {author} {\bibfnamefont {J.}~\bibnamefont
  {Ul-Hassan}}, \bibinfo {author} {\bibfnamefont {{\"O}.~O.}\ \bibnamefont
  {Soykal}},\ and\ \bibinfo {author} {\bibfnamefont {J.}~\bibnamefont
  {Wrachtrup}},\ }\bibfield  {title} {\bibinfo {title} {The silicon vacancy
  centers in {S}i{C}: determination of intrinsic spin dynamics for integrated
  quantum photonics},\ }\href {https://doi.org/10.1038/s41534-024-00861-6}
  {\bibfield  {journal} {\bibinfo  {journal} {npj Quantum Information}\
  }\textbf {\bibinfo {volume} {10}},\ \bibinfo {pages} {72} (\bibinfo {year}
  {2024})}\BibitemShut {NoStop}%
\bibitem [{\citenamefont {Banks}\ \emph {et~al.}(2019)\citenamefont {Banks},
  \citenamefont {Soykal}, \citenamefont {Myers-Ward}, \citenamefont {Gaskill},
  \citenamefont {Reinecke},\ and\ \citenamefont
  {Carter}}]{PhysRevApplied.11.024013}%
  \BibitemOpen
  \bibfield  {author} {\bibinfo {author} {\bibfnamefont {H.~B.}\ \bibnamefont
  {Banks}}, \bibinfo {author} {\bibfnamefont {{\"O}.~O.}\ \bibnamefont
  {Soykal}}, \bibinfo {author} {\bibfnamefont {R.~L.}\ \bibnamefont
  {Myers-Ward}}, \bibinfo {author} {\bibfnamefont {D.~K.}\ \bibnamefont
  {Gaskill}}, \bibinfo {author} {\bibfnamefont {T.}~\bibnamefont {Reinecke}},\
  and\ \bibinfo {author} {\bibfnamefont {S.~G.}\ \bibnamefont {Carter}},\
  }\bibfield  {title} {\bibinfo {title} {Resonant optical spin initialization
  and readout of single silicon vacancies in $4{H}$-$\mathrm{Si}\mathrm{C}$},\
  }\href {https://doi.org/10.1103/PhysRevApplied.11.024013} {\bibfield
  {journal} {\bibinfo  {journal} {Phys. Rev. Appl.}\ }\textbf {\bibinfo
  {volume} {11}},\ \bibinfo {pages} {024013} (\bibinfo {year}
  {2019})}\BibitemShut {NoStop}%
\bibitem [{\citenamefont {Singh}\ \emph {et~al.}(2023)\citenamefont {Singh},
  \citenamefont {Hollberg}, \citenamefont {Ghezellou}, \citenamefont
  {Ul-Hassan}, \citenamefont {Kaiser},\ and\ \citenamefont
  {Suter}}]{PhysRevB.107.134117}%
  \BibitemOpen
  \bibfield  {author} {\bibinfo {author} {\bibfnamefont {H.}~\bibnamefont
  {Singh}}, \bibinfo {author} {\bibfnamefont {M.~A.}\ \bibnamefont {Hollberg}},
  \bibinfo {author} {\bibfnamefont {M.}~\bibnamefont {Ghezellou}}, \bibinfo
  {author} {\bibfnamefont {J.}~\bibnamefont {Ul-Hassan}}, \bibinfo {author}
  {\bibfnamefont {F.}~\bibnamefont {Kaiser}},\ and\ \bibinfo {author}
  {\bibfnamefont {D.}~\bibnamefont {Suter}},\ }\bibfield  {title} {\bibinfo
  {title} {Characterization of single shallow silicon-vacancy centers in
  $4{H}\text{\ensuremath{-}}\mathrm{SiC}$},\ }\href
  {https://doi.org/10.1103/PhysRevB.107.134117} {\bibfield  {journal} {\bibinfo
   {journal} {Phys. Rev. B}\ }\textbf {\bibinfo {volume} {107}},\ \bibinfo
  {pages} {134117} (\bibinfo {year} {2023})}\BibitemShut {NoStop}%
\bibitem [{\citenamefont {Patel}\ \emph
  {et~al.}(2024{\natexlab{b}})\citenamefont {Patel}, \citenamefont {Fishman},
  \citenamefont {Huang}, \citenamefont {Gusdorff}, \citenamefont {Fehr},
  \citenamefont {Hopper}, \citenamefont {Breitweiser}, \citenamefont {Porat},
  \citenamefont {Flatt{\'e}},\ and\ \citenamefont
  {Bassett}}]{10.1021/acs.nanolett.4c01333}%
  \BibitemOpen
  \bibfield  {author} {\bibinfo {author} {\bibfnamefont {R.~N.}\ \bibnamefont
  {Patel}}, \bibinfo {author} {\bibfnamefont {R.~E.~K.}\ \bibnamefont
  {Fishman}}, \bibinfo {author} {\bibfnamefont {T.-Y.}\ \bibnamefont {Huang}},
  \bibinfo {author} {\bibfnamefont {J.~A.}\ \bibnamefont {Gusdorff}}, \bibinfo
  {author} {\bibfnamefont {D.~A.}\ \bibnamefont {Fehr}}, \bibinfo {author}
  {\bibfnamefont {D.~A.}\ \bibnamefont {Hopper}}, \bibinfo {author}
  {\bibfnamefont {S.~A.}\ \bibnamefont {Breitweiser}}, \bibinfo {author}
  {\bibfnamefont {B.}~\bibnamefont {Porat}}, \bibinfo {author} {\bibfnamefont
  {M.~E.}\ \bibnamefont {Flatt{\'e}}},\ and\ \bibinfo {author} {\bibfnamefont
  {L.~C.}\ \bibnamefont {Bassett}},\ }\bibfield  {title} {\bibinfo {title}
  {Room temperature dynamics of an optically addressable single spin in
  hexagonal boron nitride},\ }\href
  {https://doi.org/10.1021/acs.nanolett.4c01333} {\bibfield  {journal}
  {\bibinfo  {journal} {Nano Letters}\ }\textbf {\bibinfo {volume} {24}},\
  \bibinfo {pages} {7623} (\bibinfo {year} {2024}{\natexlab{b}})}\BibitemShut
  {NoStop}%
\bibitem [{\citenamefont {Sadi}\ \emph {et~al.}(2025)\citenamefont {Sadi},
  \citenamefont {Basso}, \citenamefont {Fehr}, \citenamefont {Gao},
  \citenamefont {Vaidya}, \citenamefont {Riendeau}, \citenamefont {Joshi},
  \citenamefont {Li}, \citenamefont {Flatt{\'e}}, \citenamefont {Mounce},\ and\
  \citenamefont {Chen}}]{10.1021/acs.nanolett.5c03056}%
  \BibitemOpen
  \bibfield  {author} {\bibinfo {author} {\bibfnamefont {M.~A.}\ \bibnamefont
  {Sadi}}, \bibinfo {author} {\bibfnamefont {L.}~\bibnamefont {Basso}},
  \bibinfo {author} {\bibfnamefont {D.~A.}\ \bibnamefont {Fehr}}, \bibinfo
  {author} {\bibfnamefont {X.}~\bibnamefont {Gao}}, \bibinfo {author}
  {\bibfnamefont {S.}~\bibnamefont {Vaidya}}, \bibinfo {author} {\bibfnamefont
  {E.~G.}\ \bibnamefont {Riendeau}}, \bibinfo {author} {\bibfnamefont
  {G.}~\bibnamefont {Joshi}}, \bibinfo {author} {\bibfnamefont
  {T.}~\bibnamefont {Li}}, \bibinfo {author} {\bibfnamefont {M.~E.}\
  \bibnamefont {Flatt{\'e}}}, \bibinfo {author} {\bibfnamefont {A.~M.}\
  \bibnamefont {Mounce}},\ and\ \bibinfo {author} {\bibfnamefont {Y.~P.}\
  \bibnamefont {Chen}},\ }\bibfield  {title} {\bibinfo {title}
  {Spin-state-selective excitation in spin defects of hexagonal boron
  nitride},\ }\href {https://doi.org/10.1021/acs.nanolett.5c03056} {\bibfield
  {journal} {\bibinfo  {journal} {Nano Letters}\ }\textbf {\bibinfo {volume}
  {25}},\ \bibinfo {pages} {12067} (\bibinfo {year} {2025})}\BibitemShut
  {NoStop}%
\bibitem [{\citenamefont {Cochrane}\ \emph {et~al.}(2012)\citenamefont
  {Cochrane}, \citenamefont {Lenahan},\ and\ \citenamefont
  {Lelis}}]{CochraneC.J.2012Ioas}%
  \BibitemOpen
  \bibfield  {author} {\bibinfo {author} {\bibfnamefont {C.~J.}\ \bibnamefont
  {Cochrane}}, \bibinfo {author} {\bibfnamefont {P.~M.}\ \bibnamefont
  {Lenahan}},\ and\ \bibinfo {author} {\bibfnamefont {A.~J.}\ \bibnamefont
  {Lelis}},\ }\bibfield  {title} {\bibinfo {title} {Identification of a silicon
  vacancy as an important defect in 4{H} {S}i{C} metal oxide semiconducting
  field effect transistor using spin dependent recombination},\ }\href
  {https://doi.org/10.1063/1.3675857} {\bibfield  {journal} {\bibinfo
  {journal} {Applied Physics Letters}\ }\textbf {\bibinfo {volume} {100}},\
  \bibinfo {pages} {023509} (\bibinfo {year} {2012})}\BibitemShut {NoStop}%
\bibitem [{\citenamefont {Shirley}(1965)}]{PhysRev.138.B979}%
  \BibitemOpen
  \bibfield  {author} {\bibinfo {author} {\bibfnamefont {J.~H.}\ \bibnamefont
  {Shirley}},\ }\bibfield  {title} {\bibinfo {title} {Solution of the
  {S}chr\"odinger equation with a {H}amiltonian periodic in time},\ }\href
  {https://doi.org/10.1103/PhysRev.138.B979} {\bibfield  {journal} {\bibinfo
  {journal} {Phys. Rev.}\ }\textbf {\bibinfo {volume} {138}},\ \bibinfo {pages}
  {B979} (\bibinfo {year} {1965})}\BibitemShut {NoStop}%
\bibitem [{\citenamefont {Sambe}(1973)}]{PhysRevA.7.2203}%
  \BibitemOpen
  \bibfield  {author} {\bibinfo {author} {\bibfnamefont {H.}~\bibnamefont
  {Sambe}},\ }\bibfield  {title} {\bibinfo {title} {Steady states and
  quasienergies of a quantum-mechanical system in an oscillating field},\
  }\href {https://doi.org/10.1103/PhysRevA.7.2203} {\bibfield  {journal}
  {\bibinfo  {journal} {Phys. Rev. A}\ }\textbf {\bibinfo {volume} {7}},\
  \bibinfo {pages} {2203} (\bibinfo {year} {1973})}\BibitemShut {NoStop}%
\bibitem [{\citenamefont {Schrieffer}\ and\ \citenamefont
  {Wolff}(1966)}]{PhysRev.149.491}%
  \BibitemOpen
  \bibfield  {author} {\bibinfo {author} {\bibfnamefont {J.~R.}\ \bibnamefont
  {Schrieffer}}\ and\ \bibinfo {author} {\bibfnamefont {P.~A.}\ \bibnamefont
  {Wolff}},\ }\bibfield  {title} {\bibinfo {title} {Relation between the
  anderson and kondo hamiltonians},\ }\href
  {https://doi.org/10.1103/PhysRev.149.491} {\bibfield  {journal} {\bibinfo
  {journal} {Phys. Rev.}\ }\textbf {\bibinfo {volume} {149}},\ \bibinfo {pages}
  {491} (\bibinfo {year} {1966})}\BibitemShut {NoStop}%
\bibitem [{\citenamefont {Candido}\ and\ \citenamefont
  {Flatt\'e}(2024)}]{PhysRevB.110.024419}%
  \BibitemOpen
  \bibfield  {author} {\bibinfo {author} {\bibfnamefont {D.~R.}\ \bibnamefont
  {Candido}}\ and\ \bibinfo {author} {\bibfnamefont {M.~E.}\ \bibnamefont
  {Flatt\'e}},\ }\bibfield  {title} {\bibinfo {title} {Interplay between charge
  and spin noise in the near-surface theory of decoherence and relaxation of
  ${C}_{3v}$ symmetry qutrit spin-1 centers},\ }\href
  {https://doi.org/10.1103/PhysRevB.110.024419} {\bibfield  {journal} {\bibinfo
   {journal} {Phys. Rev. B}\ }\textbf {\bibinfo {volume} {110}},\ \bibinfo
  {pages} {024419} (\bibinfo {year} {2024})}\BibitemShut {NoStop}%
\bibitem [{\citenamefont {{Van Oort}}\ and\ \citenamefont
  {Glasbeek}(1990)}]{VANOORT1990529}%
  \BibitemOpen
  \bibfield  {author} {\bibinfo {author} {\bibfnamefont {E.}~\bibnamefont {{Van
  Oort}}}\ and\ \bibinfo {author} {\bibfnamefont {M.}~\bibnamefont
  {Glasbeek}},\ }\bibfield  {title} {\bibinfo {title} {Electric-field-induced
  modulation of spin echoes of {N}-{V} centers in diamond},\ }\href
  {https://doi.org/https://doi.org/10.1016/0009-2614(90)85665-Y} {\bibfield
  {journal} {\bibinfo  {journal} {Chemical Physics Letters}\ }\textbf {\bibinfo
  {volume} {168}},\ \bibinfo {pages} {529} (\bibinfo {year}
  {1990})}\BibitemShut {NoStop}%
\bibitem [{\citenamefont {Abraham}\ \emph {et~al.}(2021)\citenamefont
  {Abraham}, \citenamefont {Gutgsell}, \citenamefont {Todorovski},
  \citenamefont {Sperling}, \citenamefont {Epstein}, \citenamefont
  {Tien-Street}, \citenamefont {Sweeney}, \citenamefont {Wathen}, \citenamefont
  {Pogue}, \citenamefont {Brereton}, \citenamefont {McQueen}, \citenamefont
  {Frey}, \citenamefont {Clader},\ and\ \citenamefont
  {Osiander}}]{PhysRevApplied.15.064022}%
  \BibitemOpen
  \bibfield  {author} {\bibinfo {author} {\bibfnamefont {J.~B.~S.}\
  \bibnamefont {Abraham}}, \bibinfo {author} {\bibfnamefont {C.}~\bibnamefont
  {Gutgsell}}, \bibinfo {author} {\bibfnamefont {D.}~\bibnamefont
  {Todorovski}}, \bibinfo {author} {\bibfnamefont {S.}~\bibnamefont
  {Sperling}}, \bibinfo {author} {\bibfnamefont {J.~E.}\ \bibnamefont
  {Epstein}}, \bibinfo {author} {\bibfnamefont {B.~S.}\ \bibnamefont
  {Tien-Street}}, \bibinfo {author} {\bibfnamefont {T.~M.}\ \bibnamefont
  {Sweeney}}, \bibinfo {author} {\bibfnamefont {J.~J.}\ \bibnamefont {Wathen}},
  \bibinfo {author} {\bibfnamefont {E.~A.}\ \bibnamefont {Pogue}}, \bibinfo
  {author} {\bibfnamefont {P.~G.}\ \bibnamefont {Brereton}}, \bibinfo {author}
  {\bibfnamefont {T.~M.}\ \bibnamefont {McQueen}}, \bibinfo {author}
  {\bibfnamefont {W.}~\bibnamefont {Frey}}, \bibinfo {author} {\bibfnamefont
  {B.~D.}\ \bibnamefont {Clader}},\ and\ \bibinfo {author} {\bibfnamefont
  {R.}~\bibnamefont {Osiander}},\ }\bibfield  {title} {\bibinfo {title}
  {Nanotesla magnetometry with the silicon vacancy in silicon carbide},\ }\href
  {https://doi.org/10.1103/PhysRevApplied.15.064022} {\bibfield  {journal}
  {\bibinfo  {journal} {Phys. Rev. Appl.}\ }\textbf {\bibinfo {volume} {15}},\
  \bibinfo {pages} {064022} (\bibinfo {year} {2021})}\BibitemShut {NoStop}%
\bibitem [{\citenamefont {Kraus}\ \emph
  {et~al.}(2014{\natexlab{b}})\citenamefont {Kraus}, \citenamefont {Soltamov},
  \citenamefont {Riedel}, \citenamefont {V{\"a}th}, \citenamefont {Fuchs},
  \citenamefont {Sperlich}, \citenamefont {Baranov}, \citenamefont {Dyakonov},\
  and\ \citenamefont {Astakhov}}]{KrausH.2014Rqme}%
  \BibitemOpen
  \bibfield  {author} {\bibinfo {author} {\bibfnamefont {H.}~\bibnamefont
  {Kraus}}, \bibinfo {author} {\bibfnamefont {V.}~\bibnamefont {Soltamov}},
  \bibinfo {author} {\bibfnamefont {D.}~\bibnamefont {Riedel}}, \bibinfo
  {author} {\bibfnamefont {S.}~\bibnamefont {V{\"a}th}}, \bibinfo {author}
  {\bibfnamefont {F.}~\bibnamefont {Fuchs}}, \bibinfo {author} {\bibfnamefont
  {A.}~\bibnamefont {Sperlich}}, \bibinfo {author} {\bibfnamefont
  {P.}~\bibnamefont {Baranov}}, \bibinfo {author} {\bibfnamefont
  {V.}~\bibnamefont {Dyakonov}},\ and\ \bibinfo {author} {\bibfnamefont
  {G.}~\bibnamefont {Astakhov}},\ }\bibfield  {title} {\bibinfo {title}
  {Room-temperature quantum microwave emitters based on spin defects in silicon
  carbide},\ }\href {https://doi.org/10.1038/nphys2826} {\bibfield  {journal}
  {\bibinfo  {journal} {Nature Physics}\ }\textbf {\bibinfo {volume} {10}},\
  \bibinfo {pages} {157} (\bibinfo {year} {2014}{\natexlab{b}})}\BibitemShut
  {NoStop}%
\bibitem [{\citenamefont {Soltamov}\ \emph {et~al.}(2021)\citenamefont
  {Soltamov}, \citenamefont {Yavkin}, \citenamefont {Anisimov}, \citenamefont
  {Singh}, \citenamefont {Bundakova}, \citenamefont {Mamin}, \citenamefont
  {Orlinskii}, \citenamefont {Mokhov}, \citenamefont {Suter},\ and\
  \citenamefont {Baranov}}]{PhysRevB.103.195201}%
  \BibitemOpen
  \bibfield  {author} {\bibinfo {author} {\bibfnamefont {V.~A.}\ \bibnamefont
  {Soltamov}}, \bibinfo {author} {\bibfnamefont {B.~V.}\ \bibnamefont
  {Yavkin}}, \bibinfo {author} {\bibfnamefont {A.~N.}\ \bibnamefont
  {Anisimov}}, \bibinfo {author} {\bibfnamefont {H.}~\bibnamefont {Singh}},
  \bibinfo {author} {\bibfnamefont {A.~P.}\ \bibnamefont {Bundakova}}, \bibinfo
  {author} {\bibfnamefont {G.~V.}\ \bibnamefont {Mamin}}, \bibinfo {author}
  {\bibfnamefont {S.~B.}\ \bibnamefont {Orlinskii}}, \bibinfo {author}
  {\bibfnamefont {E.~N.}\ \bibnamefont {Mokhov}}, \bibinfo {author}
  {\bibfnamefont {D.}~\bibnamefont {Suter}},\ and\ \bibinfo {author}
  {\bibfnamefont {P.~G.}\ \bibnamefont {Baranov}},\ }\bibfield  {title}
  {\bibinfo {title} {Relaxation processes and high-field coherent spin
  manipulation in color center ensembles in 6{H}-{S}i{C}},\ }\href
  {https://doi.org/10.1103/PhysRevB.103.195201} {\bibfield  {journal} {\bibinfo
   {journal} {Phys. Rev. B}\ }\textbf {\bibinfo {volume} {103}},\ \bibinfo
  {pages} {195201} (\bibinfo {year} {2021})}\BibitemShut {NoStop}%
\bibitem [{\citenamefont {Randall}\ \emph {et~al.}(2015)\citenamefont
  {Randall}, \citenamefont {Weidt}, \citenamefont {Standing}, \citenamefont
  {Lake}, \citenamefont {Webster}, \citenamefont {Murgia}, \citenamefont
  {Navickas}, \citenamefont {Roth},\ and\ \citenamefont
  {Hensinger}}]{PhysRevA.91.012322}%
  \BibitemOpen
  \bibfield  {author} {\bibinfo {author} {\bibfnamefont {J.}~\bibnamefont
  {Randall}}, \bibinfo {author} {\bibfnamefont {S.}~\bibnamefont {Weidt}},
  \bibinfo {author} {\bibfnamefont {E.~D.}\ \bibnamefont {Standing}}, \bibinfo
  {author} {\bibfnamefont {K.}~\bibnamefont {Lake}}, \bibinfo {author}
  {\bibfnamefont {S.~C.}\ \bibnamefont {Webster}}, \bibinfo {author}
  {\bibfnamefont {D.~F.}\ \bibnamefont {Murgia}}, \bibinfo {author}
  {\bibfnamefont {T.}~\bibnamefont {Navickas}}, \bibinfo {author}
  {\bibfnamefont {K.}~\bibnamefont {Roth}},\ and\ \bibinfo {author}
  {\bibfnamefont {W.~K.}\ \bibnamefont {Hensinger}},\ }\bibfield  {title}
  {\bibinfo {title} {Efficient preparation and detection of microwave
  dressed-state qubits and qutrits with trapped ions},\ }\href
  {https://doi.org/10.1103/PhysRevA.91.012322} {\bibfield  {journal} {\bibinfo
  {journal} {Phys. Rev. A}\ }\textbf {\bibinfo {volume} {91}},\ \bibinfo
  {pages} {012322} (\bibinfo {year} {2015})}\BibitemShut {NoStop}%
\bibitem [{\citenamefont {K{\"o}lbl}\ \emph {et~al.}(2019)\citenamefont
  {K{\"o}lbl}, \citenamefont {Barfuss}, \citenamefont {Kasperczyk},
  \citenamefont {Thiel}, \citenamefont {Clerk}, \citenamefont {Ribeiro},\ and\
  \citenamefont {Maletinsky}}]{PhysRevLett.122.090502}%
  \BibitemOpen
  \bibfield  {author} {\bibinfo {author} {\bibfnamefont {J.}~\bibnamefont
  {K{\"o}lbl}}, \bibinfo {author} {\bibfnamefont {A.}~\bibnamefont {Barfuss}},
  \bibinfo {author} {\bibfnamefont {M.~S.}\ \bibnamefont {Kasperczyk}},
  \bibinfo {author} {\bibfnamefont {L.}~\bibnamefont {Thiel}}, \bibinfo
  {author} {\bibfnamefont {A.~A.}\ \bibnamefont {Clerk}}, \bibinfo {author}
  {\bibfnamefont {H.}~\bibnamefont {Ribeiro}},\ and\ \bibinfo {author}
  {\bibfnamefont {P.}~\bibnamefont {Maletinsky}},\ }\bibfield  {title}
  {\bibinfo {title} {Initialization of single spin dressed states using
  shortcuts to adiabaticity},\ }\href
  {https://doi.org/10.1103/PhysRevLett.122.090502} {\bibfield  {journal}
  {\bibinfo  {journal} {Phys. Rev. Lett.}\ }\textbf {\bibinfo {volume} {122}},\
  \bibinfo {pages} {090502} (\bibinfo {year} {2019})}\BibitemShut {NoStop}%
\bibitem [{\citenamefont {Morishita}\ \emph {et~al.}(2019)\citenamefont
  {Morishita}, \citenamefont {Tashima}, \citenamefont {Mima}, \citenamefont
  {Kato}, \citenamefont {Makino}, \citenamefont {Yamasaki}, \citenamefont
  {Fujiwara},\ and\ \citenamefont {Mizuochi}}]{Morishita2019}%
  \BibitemOpen
  \bibfield  {author} {\bibinfo {author} {\bibfnamefont {H.}~\bibnamefont
  {Morishita}}, \bibinfo {author} {\bibfnamefont {T.}~\bibnamefont {Tashima}},
  \bibinfo {author} {\bibfnamefont {D.}~\bibnamefont {Mima}}, \bibinfo {author}
  {\bibfnamefont {H.}~\bibnamefont {Kato}}, \bibinfo {author} {\bibfnamefont
  {T.}~\bibnamefont {Makino}}, \bibinfo {author} {\bibfnamefont
  {S.}~\bibnamefont {Yamasaki}}, \bibinfo {author} {\bibfnamefont
  {M.}~\bibnamefont {Fujiwara}},\ and\ \bibinfo {author} {\bibfnamefont
  {N.}~\bibnamefont {Mizuochi}},\ }\bibfield  {title} {\bibinfo {title}
  {Extension of the coherence time by generating mw dressed states in a single
  {NV} centre in diamond},\ }\href {https://doi.org/10.1038/s41598-019-49683-z}
  {\bibfield  {journal} {\bibinfo  {journal} {Scientific Reports}\ }\textbf
  {\bibinfo {volume} {9}},\ \bibinfo {pages} {13318} (\bibinfo {year}
  {2019})}\BibitemShut {NoStop}%
\bibitem [{\citenamefont {Kim}\ \emph {et~al.}(2025)\citenamefont {Kim},
  \citenamefont {Na}, \citenamefont {Yoon}, \citenamefont {Lee}, \citenamefont
  {Kang}, \citenamefont {Lee}, \citenamefont {Kim},\ and\ \citenamefont
  {Lee}}]{PhysRevApplied.23.064004}%
  \BibitemOpen
  \bibfield  {author} {\bibinfo {author} {\bibfnamefont {K.}~\bibnamefont
  {Kim}}, \bibinfo {author} {\bibfnamefont {Y.}~\bibnamefont {Na}}, \bibinfo
  {author} {\bibfnamefont {J.}~\bibnamefont {Yoon}}, \bibinfo {author}
  {\bibfnamefont {D.}~\bibnamefont {Lee}}, \bibinfo {author} {\bibfnamefont
  {H.~S.}\ \bibnamefont {Kang}}, \bibinfo {author} {\bibfnamefont {C.-H.}\
  \bibnamefont {Lee}}, \bibinfo {author} {\bibfnamefont {C.}~\bibnamefont
  {Kim}},\ and\ \bibinfo {author} {\bibfnamefont {D.}~\bibnamefont {Lee}},\
  }\bibfield  {title} {\bibinfo {title} {Suppression of spin-bath and
  low-frequency noise for submegahertz ac magnetometry based on a doubly
  dressed spin qubit in diamond},\ }\href
  {https://doi.org/10.1103/PhysRevApplied.23.064004} {\bibfield  {journal}
  {\bibinfo  {journal} {Phys. Rev. Appl.}\ }\textbf {\bibinfo {volume} {23}},\
  \bibinfo {pages} {064004} (\bibinfo {year} {2025})}\BibitemShut {NoStop}%
\bibitem [{\citenamefont {Zanelli}\ \emph {et~al.}(2025)\citenamefont
  {Zanelli}, \citenamefont {Moreva}, \citenamefont {Bernardi}, \citenamefont
  {Losero}, \citenamefont {Ditalia~Tchernij}, \citenamefont {Forneris},
  \citenamefont {Pastuovi{\ifmmode \acute{c}\else \'{c}\fi{}}}, \citenamefont
  {Traina}, \citenamefont {Degiovanni},\ and\ \citenamefont
  {Genovese}}]{3mlm-jjqq}%
  \BibitemOpen
  \bibfield  {author} {\bibinfo {author} {\bibfnamefont {G.}~\bibnamefont
  {Zanelli}}, \bibinfo {author} {\bibfnamefont {E.}~\bibnamefont {Moreva}},
  \bibinfo {author} {\bibfnamefont {E.}~\bibnamefont {Bernardi}}, \bibinfo
  {author} {\bibfnamefont {E.}~\bibnamefont {Losero}}, \bibinfo {author}
  {\bibfnamefont {S.}~\bibnamefont {Ditalia~Tchernij}}, \bibinfo {author}
  {\bibfnamefont {J.}~\bibnamefont {Forneris}}, \bibinfo {author}
  {\bibfnamefont {{\ifmmode \check{Z}\else \v{Z}\fi{}}.}~\bibnamefont
  {Pastuovi{\ifmmode \acute{c}\else \'{c}\fi{}}}}, \bibinfo {author}
  {\bibfnamefont {P.}~\bibnamefont {Traina}}, \bibinfo {author} {\bibfnamefont
  {I.~P.}\ \bibnamefont {Degiovanni}},\ and\ \bibinfo {author} {\bibfnamefont
  {M.}~\bibnamefont {Genovese}},\ }\bibfield  {title} {\bibinfo {title}
  {Interplay between dressed and strong-axial-field states in nitrogen vacancy
  centers for quantum sensing and computation},\ }\href
  {https://doi.org/10.1103/3mlm-jjqq} {\bibfield  {journal} {\bibinfo
  {journal} {Phys. Rev. B}\ }\textbf {\bibinfo {volume} {112}},\ \bibinfo
  {pages} {235201} (\bibinfo {year} {2025})}\BibitemShut {NoStop}%
\bibitem [{\citenamefont {Soykal}\ and\ \citenamefont
  {Reinecke}(2017)}]{PhysRevB.95.081405}%
  \BibitemOpen
  \bibfield  {author} {\bibinfo {author} {\bibfnamefont {{\"O}.~O.}\
  \bibnamefont {Soykal}}\ and\ \bibinfo {author} {\bibfnamefont {T.~L.}\
  \bibnamefont {Reinecke}},\ }\bibfield  {title} {\bibinfo {title} {Quantum
  metrology with a single spin-$\frac{3}{2}$ defect in silicon carbide},\
  }\href {https://doi.org/10.1103/PhysRevB.95.081405} {\bibfield  {journal}
  {\bibinfo  {journal} {Phys. Rev. B}\ }\textbf {\bibinfo {volume} {95}},\
  \bibinfo {pages} {081405(R)} (\bibinfo {year} {2017})}\BibitemShut {NoStop}%
\bibitem [{\citenamefont {Tibi\'assy}\ \emph {et~al.}(2026)\citenamefont
  {Tibi\'assy}, \citenamefont {Weiszm\"uller}, \citenamefont {Oroszl\'any},\
  and\ \citenamefont {Iv\'ady}}]{tibiassy}%
  \BibitemOpen
  \bibfield  {author} {\bibinfo {author} {\bibfnamefont {A.}~\bibnamefont
  {Tibi\'assy}}, \bibinfo {author} {\bibfnamefont {R.}~\bibnamefont
  {Weiszm\"uller}}, \bibinfo {author} {\bibfnamefont {L.}~\bibnamefont
  {Oroszl\'any}},\ and\ \bibinfo {author} {\bibfnamefont {V.}~\bibnamefont
  {Iv\'ady}},\ }\bibfield  {title} {\bibinfo {title} {Advanced microwave
  control of the ${\rm {v}}_{\rm 2}$ center in 4{H}-{S}i{C}: multiphoton
  ladders, floquet resonances and dark states}} (\bibinfo {year} {2026}),\
  \bibinfo {note} {unpublished}\BibitemShut {NoStop}%
\end{thebibliography}
\end{document}